\documentclass[11pt,a4paper]{article}
\usepackage[a4paper,margin=27mm]{geometry}
\usepackage{iftex}
\ifPDFTeX
  \usepackage[T1]{fontenc}
  \usepackage[utf8]{inputenc}
  \IfFileExists{lmodern.sty}{\usepackage{lmodern}}{}
\else
  \usepackage{lmodern}
\fi
\usepackage{amsmath,amssymb,mathtools,bm,amsthm}
\usepackage{booktabs,array,longtable,tabularx}
\usepackage{enumitem}
\usepackage{microtype}
\usepackage{xcolor}
\usepackage{graphicx,tikz}
\usetikzlibrary{arrows.meta}
\usepackage{caption}
\definecolor{quiverfermi}{HTML}{AA4242}
\tikzset{
  qnode/.style={circle,draw=black,line width=.65pt,fill=white,
    minimum size=7.7mm,inner sep=1pt,font=\normalsize},
  qchiral/.style={draw=black,line width=.8pt,-{Stealth[length=2.2mm,width=1.65mm]}},
  qmiddle/.style={draw=quiverfermi,line width=.85pt,dash pattern=on 3pt off 2.2pt},
  qlabel/.style={fill=white,inner sep=1.7pt,font=\small},
  qpanel/.style={font=\small,align=center},
  qdim/.style={font=\scriptsize,text=black!65}
}

\usepackage{hyperref}
\hypersetup{colorlinks=true,linkcolor=blue!55!black,citecolor=blue!55!black,urlcolor=blue!55!black,pdftitle={Differential K-Theory and SymTFTs in Type IIB Orbifolds (v1031)},pdfauthor={}}
\usepackage[nameinlink,noabbrev]{cleveref}
\usepackage{titlesec}
\titleformat{\paragraph}[runin]{\bfseries}{}{0pt}{}[.]
\setlist[itemize]{leftmargin=2em,itemsep=0.1em,topsep=0.25em}
\setlist[enumerate]{leftmargin=2.2em,itemsep=0.1em,topsep=0.25em}
\newtheorem{lemma}{Lemma}[section]
\newtheorem{proposition}[lemma]{Proposition}

\newcommand{\Z}{\mathbb Z}
\newcommand{\R}{\mathbb R}
\newcommand{\Q}{\mathbb Q}
\newcommand{\C}{\mathbb C}

\newcommand{\Tor}{\operatorname{Tor}}

\newcommand{\ch}{\operatorname{ch}}

\newcommand{\Tr}{\operatorname{Tr}}
\newcommand{\coker}{\operatorname{coker}}
\newcommand{\im}{\operatorname{im}}

\newcommand{\CSfin}{\operatorname{CS}_{\mathrm{fin}}}

\newcommand{\eK}{\widetilde K}
\newcommand{\Khat}{\widehat K}
\newcommand{\Hhat}{\widehat H}
\newcommand{\Ahat}{\widehat A}
\newcommand{\etabar}{\bar\eta}

\newcommand{\Tsymm}[1]{\mathcal T_{\mathrm{symm}}^{#1}}
\allowdisplaybreaks
\numberwithin{equation}{section}
\titlespacing*{\section}{0pt}{2.4ex plus .6ex minus .2ex}{1.0ex}
\titlespacing*{\subsection}{0pt}{1.8ex plus .4ex minus .2ex}{0.7ex}
\titlespacing*{\subsubsection}{0pt}{1.5ex plus .3ex minus .2ex}{0.5ex}

\title{\Large\bfseries Differential K-Theory and SymTFTs in Type IIB Orbifolds}
\author{Saghar S. Hosseini$^{1,2}$\thanks{\texttt{saghar.hosseini@math.uu.se}} \ and Hao Y. Zhang$^{1,3}$\thanks{\texttt{zhanghao@bimsa.cn}}\\[2ex]
\small $^1$Kavli Institute for the Physics and Mathematics of the Universe (WPI),\\
\small UTIAS, The University of Tokyo, Kashiwa, Chiba 277-8583, Japan\\[1ex]
\small $^2$Department of Mathematics, Uppsala University,\\
\small Box 480, SE-751 06 Uppsala, Sweden\\[1ex]
\small $^3$Beijing Institute of Mathematical Sciences and Applications (BIMSA),\\
\small Huairou District, Beijing 101408, China}
\date{}

\usepackage[normalem]{ulem}
\newcommand{\new}[1]{#1}

\begin{document}
\maketitle

\begin{abstract}
We derive the SymTFT of theories geometrically engineered at Type IIB orbifold singularities. Our starting point is the eleven-dimensional anomaly theory of Type IIB string theory, whose action is a quadratic refinement in differential K-theory. Ordinary differential cohomology separates the RR fields by form degree, while complex differential K-theory keeps the extensions between their torsion charges. We show that this changes the group structure of the defect group, and hence the fusion rules of the defects. We compare the two descriptions on $S^3/\Gamma_{\mathrm{ADE}}$, $L^7(2;1,1,1,1)$ and $L^7(4;1,1,1,1)$. For the ADE links the defect groups agree, while the seven-dimensional links give $\Z_8$ and $\Z_{16}\oplus\Z_2^2$ in K-theory, instead of $\Z_n^3$ in cohomology. The linking form, which fixes the braiding of the lines, is computed by the K-theory pushforward as a reduced $\eta$-invariant. Reducing the action on the orbifold gives the SymTFT as a spin Chern--Simons theory of the integral Euler lattice, for even and odd lattices, including $\C^4/Q_8$ with charge group $\Z_4^2\oplus\Z_8$. Finally, we show that the probe-brane quiver computes the same data, since its Euler operator is multiplication by the K-theory Euler class.
\end{abstract}

\newpage
\tableofcontents
\newpage

\section{Introduction}

\subsection{Motivation}
The local dynamics of a quantum field theory does not determine it completely. Theories with the same
local degrees of freedom can have different generalized symmetries~\cite{GKSW15}. A convenient way to organise this, as for the global forms of four-dimensional gauge theories \cite{AST13}, is to package the choices into a
topological field theory in one dimension higher, the symmetry TFT
$\Tsymm{d+1}$ \cite{ABGE23,FT14,GaiottoKulp20,FMT22,KOZ22,DZGE22}. The symmetry TFT can be pictured on a slab. The QFT with its local and typically gapless dynamics sits at one end. And a topological boundary condition, choosing which extended operators are genuine, sits at the other end. Shrinking the slab gives an absolute theory. Without this choice the QFT is only relative \cite{FT14}, as for the six-dimensional $(2,0)$ theories \cite{Witten98,Tachikawa13}.

We consider geometric engineering as a way to construct the SymTFT of the effective theory. Placing Type IIB at an isolated
conical singularity $C(Y)$ leaves a $d$-dimensional theory at the tip which may be strongly coupled. It was argued in
\cite{ABGE23} that its symmetry TFT can nevertheless be extracted by reducing the
topological sector of string theory on the link $Y$, so that a question about
inaccessible dynamics becomes a computation in algebraic topology. Geometric engineering gives the SymTFT but not its topological boundary condition. That choice corresponds to choosing boundary conditions for the RR fields at infinity \cite{GHR19,FMS07}. We follow this strategy, though not by reducing in ten dimensions.

We reduce on an eleven-dimensional sector, even though Type IIB is a ten-dimensional
theory. The reason is self-duality of the RR field: to write an action, the RR field is
defined as an edge mode of a theory in one dimension higher. For Type IIB this is the
eleven-dimensional Chern--Simons theory of Belov and Moore written in differential
K-theory \cite{BM06,MW00}, given more explicitly in \cite{HTY22}. The quantized eleven-dimensional RR theory is invertible even though its action integrates over a field, just like level-one quadratic Chern--Simons theory \cite[Sec.~3.1]{HTZ25}.

The SymTFT, by contrast, is usually not invertible, even without an anomaly: a two-dimensional $\Z_N$ symmetry gives three-dimensional $\Z_N$ gauge theory, with $N^2$ states on a torus.
Ordinary reduction of the complete invertible theory on the closed link remains
invertible. The SymTFT comes from a boundary
condition that keeps gauge parameters with non-trivial boundary values. Here we carry out this descent for the eleven-dimensional anomaly theory of the RR field, written in differential K-theory, and compute the defect group and its linking pairing. This descent is how the non-invertible BF-type terms of the SymTFT arise from an invertible theory in geometric engineering \cite{GEH24}.

Differential K-theory is the right formulation here. The Ramond--Ramond field of Type IIB string theory is globally classified by complex differential K-theory \cite{MM97,Wit98,MW00,FH00}. This was found by Minasian and Moore from the anomalous couplings of D-branes \cite{MM97}, and by Witten from tachyon condensation between branes and antibranes \cite{Wit98}. A decomposition into the individual potentials $C_0,C_2,C_4,\ldots$ is adequate for local form calculations, but decomposes the torsional classes into several components. Recovering the K-theoretic torsional classes from those components requires the extension data. These data are precisely what enter the finite symmetry TFT associated with a local orbifold singularity. In brane language, a bound state of branes of one dimension can carry the charge of a single brane of another dimension. Cohomology, graded by degree, cannot record this; K-theory does. The simplest place where this matters is $\C^4/\Z_2$. In cohomology its torsion charges look like three independent $\Z_2$'s. In K-theory they form a single $\Z_8$. Two copies of the basic charge carry, up to sign, the charge of a brane of another dimension, and one gets back to zero charge only after eight steps.

That the RR charges are K-theoretic is of course well known, and earlier work has checked it where it matters. For the geometries that engineer Argyres--Douglas theories, for example, the K-theory and cohomology defect groups were compared explicitly and agree \cite{DGEH20}. In Type II compactifications more generally, \cite{Zhang24} showed that higher-form symmetries are assembled by the K-theory extension data rather than by the cohomological layers separately. What we add here is the linking pairing and the spins of the lines, obtained by reducing the K-theoretic action itself, in examples where K-theory and cohomology differ, together with an independent check from the probe quiver.

To see what the degree-split description misses when the extensions are non-trivial, we compare two ways of reducing the same eleven-dimensional action: ordinary differential cohomology and complex differential K-theory. In K-theory, the action is
\begin{equation}
Q(\check a)=\chi_{\R}(\check a\,\check a^{*}),
\label{eq:intro-Q}
\end{equation}
and the reduction gives the linking form, which fixes how the lines braid, and the quadratic refinement, which fixes their spins, the phase a line picks up under a full twist.
This is the description appropriate to the Type IIB RR field. We test both descriptions on a family of examples where everything can be computed by hand: generalized lens spaces. There the K-groups come from representation rings, and
the pushforwards we need are $\eta$-invariants of Dirac operators coupled to flat
bundles.

There is a second, independent way to find the same data, from the worldvolume theory of a probe D-brane at the singularity. Its quiver has one node for each fractional brane, and the fields between the nodes record which brane charges can be screened. This method has been used to compute higher-form symmetries of orbifold theories, including non-supersymmetric ones \cite{DHMMZ22,BCHH24,BCHH25}\new{, and recently to symmetry theories of five-dimensional SCFTs \cite{CCHM26}}.  The same idea was used earlier for Argyres--Douglas theories \cite{CC19,DGEH20}. We show that it agrees with the K-theory computation, because the matrix the quiver uses is multiplication by the K-theory Euler class. In particular, the quiver also sees the extensions that cohomology misses.

\subsection{Results}
For Type IIB on $\C^2/\Gamma_{\mathrm{ADE}}$, the link is $Y_\Gamma=S^3/\Gamma$, and here
the two descriptions agree. The ordinary-cohomology calculation gives the defect
group $D_\Gamma=\Lambda_w/\Lambda_r$ \cite{DZHP15} and the linking form induced by the negative Cartan
matrix of the ALE resolution. The K-theory calculation gives
$\Tor\eK^0(Y_\Gamma)\cong D_\Gamma$, this time from the representation ring of $\Gamma$.
The Gilkey $\eta$-pairing then reproduces the corresponding finite bilinear
form, with the common orientation reversal explained in \cref{sec:ADE-example}. The two routes appear to have almost nothing in common, so this may look like an
accident.
It is not. The Atiyah--Hirzebruch spectral sequence (AHSS) assembles K-theory out of ordinary cohomology groups, but leaves the extensions between them to be determined separately. In general the two descriptions differ exactly by these extensions. For quotients of $S^3$ they are trivial.

For Type IIB on $\C^4/\Z_n$, with $n=2,4$ and weights $(1,1,1,1)$, the link is
$Y_n=L^7(n;1,1,1,1)$, and the two cases start to disagree:
\begin{equation}
A_H^{(n)}\cong\Z_n^3,\qquad A_K^{(2)}\cong\Z_8,\qquad A_K^{(4)}\cong\Z_{16}\oplus\Z_2\oplus\Z_2.
\label{eq:intro-groups}
\end{equation}
The orders agree, but the AHSS extension problems give different fusion rules. At $n=2$ the K-theory line spins have denominator $16$. No quadratic refinement on $\Z_2^3$ can produce this, since there every line has order two and every spin is a multiple of $1/4$.

To get the spins we reduce the eleven-dimensional action itself, not only its pairing. This needs three physical inputs, listed in \cref{sec:K-quadratic-reduction}. With these inputs the reduced theory is a spin Chern--Simons theory whose level matrix is the Euler matrix, the signed count of open-string states between pairs of fractional branes. The spin of each line is fixed up to attaching a local fermion, which shifts it by $1/2$. The worldvolume fermions of the brane decide which of the two it is. For $\C^4/\Z_2$ and $\C^4/\Z_4$ the spins are minus half the exact $\eta$-invariants of the round link, a formula that refers only to the link. The Euler lattices of all finite abelian subgroups of $SU(4)$ are even. To see the odd case we use $Q_8\subset SU(2)$ acting on $V=S\oplus S$. Its Euler lattice is odd and its charge group is $\Z_4^2\oplus\Z_8$. Here no bosonic factor carries the full central charge: every section gives $c_{\rm bos}=-1$, with an invertible factor contributing $5$ modulo $8$.

Section~5 reaches the same groups and pairings from the worldvolume theory of a probe brane. The quiver gives the same Euler matrix, whose cokernel is the group of brane charges that cannot be screened. It is multiplication by the K-theory Euler class $\lambda_{-1}(V^*)$ on the representation ring. Its cokernel is therefore $K^0_\Gamma(S(V))$ \cite{Segal68}, which is $K^0(Y)$ for free actions, and its discriminant form is the $\eta$-pairing $\lambda_K$.

\subsection{Outline}
Section 2 reviews finite quadratic groups, the distinction between bosonic and
spin line data, and relative field theories. Section 3 reviews
the differential-cohomology calculation. Section 4 performs the differential K-theory
computation: the pairing, the reduction that gives the spins, and the examples $\C^2/\Gamma$, $\C^4/\Z_2$, $\C^4/\Z_4$ and $\C^4/Q_8$. It then compares the resulting finite
theories with the cohomological ones, and discusses their topological boundary conditions. \Cref{sec:quiver} shows that the probe-quiver method computes the same K-group and pairing, and that the quadratic refinement of its Euler lattice reproduces the $(2,0)$ refinement in six dimensions. Section 6 contains the discussion. Appendix A derives the Gilkey formula. Appendix B collects the finite refinement and condensation counts used in \cref{sec:K-comparison}. Appendix C contains the details of the quadratic reduction, Appendix D the screening argument in the quiver theory, and Appendix E the expression of the spins through exact $\eta$-invariants of the link.

\section{Quadratic refinement for self-dual fields}

\subsection{Finite quadratic groups}
Let $A$ be a finite abelian group. A nondegenerate bilinear pairing is a map
\[
\lambda:A\times A\longrightarrow \Q/\Z
\]
for which $a\mapsto\lambda(a,-)$ gives an isomorphism $A\cong\operatorname{Hom}(A,\Q/\Z)$. To describe a self-dual field, we need the following quadratic refinement for the bulk fields:
\begin{equation}
q:A\longrightarrow\Q/\Z,
\qquad
q(a+b)-q(a)-q(b)+q(0)=\lambda(a,b).
\label{eq:quadratic-refinement}
\end{equation}
Two refinements of a fixed pairing differ by an additive character and a constant. We normalize by $q(0)=0$ and require $q(-a)=q(a)$ for the finite metric groups below. The remaining characters take values in $\tfrac12\Z/\Z$. The metric group $(A,q)$, meaning the group together with its refinement, determines the finite data of a three-dimensional abelian Chern--Simons theory, denoted $\CSfin(A,q)$, up to stacking with an invertible gravitational theory. Its lines are labeled by $A$, the \emph{defect group} of the boundary theory, with braiding and topological spin
\[
B(a,b)=e^{2\pi i\lambda(a,b)},
\qquad
\theta_a=e^{2\pi i q(a)}.
\]
The line operators are one-dimensional defects in the three-dimensional
spacetime, each labelled by an element of $A$. $B(a,b)$ is the phase the amplitude acquires
when the line $a$ is carried once around the line $b$ and returned to where it started, and
$\theta_a$ is the phase acquired when a single line $a$ is rotated by $2\pi$ about its own
axis, equivalently when its framing is twisted by one unit. The normalisation $q(0)=0$ says
that the trivial line has trivial spin. The spin is strictly more information. Two bosonic theories can have the same
braiding and different spins. The simplest example is $A=\Z_2$ with $\lambda(1,1)=1/2$. The refinements $q(1)=1/4$ and $q(1)=-1/4$ are the semion and the anti-semion theories. They braid in the same way and have opposite spins. We will meet the same pair of values on $\C^4/\Z_2$ in \cref{sec:K-comparison}. That is why the $\eta$-invariant computation of \cref{sec:gilkey-main},
which produces $\lambda$, does not by itself fix the theory. For spin theories the same statement requires keeping track of the local fermion, as explained next.

Braiding and spin are three-dimensional concepts, but the two formulas hold in every $d$.
In the $(d+1)$-dimensional SymTFT the defects labelled by $A$ have dimension $d/2$, and $B$
and $\theta$ are their linking and self-linking phases. 

\subsection{Bosonic and spin theories in three dimensions}
\label{sec:spin-conventions}
The reduced theory is a spin TQFT. Type IIB has fermions, and so does the theory at the singularity, for instance the open-string fermions on branes. The SymTFT keeps track of them through a local fermion $\psi$, the line traced out by a local fermionic particle. In our examples $\psi$ also appears through screening. A line from a brane stretched along the radial direction is screened when it can end on a brane wrapped on a compact cycle at the tip, which is a local particle of the theory at the singularity. Whether this particle is a boson or a fermion is decided by its fermion zero modes, which come from open strings stretching from the brane to itself. When their number is odd, the compact brane is a fermion, and the screened line is $\psi$ rather than the trivial line (\cref{sec:K-quadratic-reduction,sec:quiver-flux-screening}). Whether the lines admit a bosonic description, without $\psi$, depends on the Euler lattice: they do when the lattice is even (\cref{sec:K-quadratic-reduction}). The local fermion $\psi$ changes what the line data mean in three ways.

First, $\psi$ braids trivially with every line, but has spin $1/2$ and $\psi^2=\mathbf 1$. It is \emph{transparent}, not the identity. The simplest example is $U(1)_1$ Chern--Simons theory, whose only non-trivial line is $\psi$.

Second, $\psi$ is itself a line, the worldline of the local fermion, and attaching it to a line $W$ means fusing the two, $W\mapsto W\psi$, which binds a fermion to the defect. This does not change the charge of $W$, but it shifts its spin by $1/2$. All lines, including $\psi$, form a group $\widehat A_{\mathrm f}$ under fusion, with a quadratic function $\widehat q$ giving their spins, and $\widehat q(\psi)=1/2$. Forgetting whether $\psi$ is attached, that is, identifying each line with the same line with $\psi$ attached, gives the group of charges, $A=\widehat A_{\mathrm f}/\langle\psi\rangle$, where $\langle\psi\rangle=\{\mathbf 1,\psi\}$. \new{In other words, the lines form an extension
\[
0\longrightarrow\Z_2\longrightarrow\widehat A_{\mathrm f}\longrightarrow A\longrightarrow0,
\]
with $\Z_2$ generated by $\psi$. The spins are defined on $\widehat A_{\mathrm f}$, not on $A$.} For $\C^4/\Z_2$, for example, there are $16$ lines and $8$ charges. The braiding $\lambda$ is defined on $A$ and is nondegenerate. Each charge is carried by two lines, which differ by $\psi$. Their spins differ by $1/2$, so a charge alone fixes the spin of the line carrying it only modulo $1/2$.
To get a value modulo one, we choose one line for each charge, compatibly with fusion. We call such a choice a \emph{section} $s:A\to\widehat A_{\mathrm f}$, since it splits the projection $\widehat A_{\mathrm f}\to A$, and set $q_s=\widehat q\circ s$. Another section $s(a)\psi^{2\mu(a)}$, with $\mu\in\operatorname{Hom}(A,\tfrac12\Z/\Z)$, gives $q_s+\mu$ and the same braiding. This is a relabelling of lines within one fermionic theory \cite{HsinShao20}, \cite[Appendix~C]{ChengEtAl25}, even though $(A,q_s)$ and $(A,q_s+\mu)$ need not be equivalent as bosonic theories. \Cref{sec:K-quadratic-reduction} shows how this arises for the Euler lattice.

Third, a section writes the spin theory as a bosonic factor $(A,q_s)$ times an invertible spin theory, and this split depends on the section \cite[Appendix~G]{GHP21}. The Gauss sum of $q_s$ gives the central charge of the bosonic factor only. The full central charge also includes the invertible factor. The Gauss sum over $\widehat A_{\mathrm f}$ is no shortcut, since the terms for $a$ and $a\psi$ cancel.

\subsection{Relative field theory and boundary conditions}
\label{sec:relative-boundaries}
 Before a topological boundary condition is chosen, the local theory assigns to a closed spacetime
$M_d$ a vector in the bulk Hilbert space,
\[
Z_{\mathrm{rel}}(M_d)\in\mathcal H_{\Tsymm{d+1}}(M_d),
\]
which is the Freed--Teleman description of a relative field theory \cite{FT14}.
In the finite abelian sector, such a boundary allows a compatible set of defects
to end or condense. The basic charge-level candidates are described by subgroups
$L\subset A$ (mathematically, Lagrangian subgroups) satisfying
\begin{equation}
L=L^\perp,
\qquad
L^\perp=\{a\in A\mid \lambda(a,b)=0\ \text{for all }b\in L\},
\qquad |L|^2=|A|.
\label{eq:lagrangian-subgroup}
\end{equation}
The condition $L=L^\perp$, and with it $|L|^2=|A|$, applies in any $d$. The conditions below are specific to three dimensions. For a bosonic boundary in three dimensions one also requires $q|_L=0$: a topological boundary defined without a spin structure can only absorb lines of integer spin. A spin boundary is defined using a spin structure, and the local fermion $\psi$ can end on it. A charge $a\in L$ with $q(a)=1/2$ can then still be absorbed, through the line $a\psi$, whose spin is an integer. So a spin boundary only needs $q|_L\in\{0,\tfrac12\}$.
We distinguish these tests in \cref{sec:polarizations}.

The Gauss sum of the chosen metric group defines the chiral central
charge $c_-$ of its three-dimensional finite Chern--Simons sector modulo $8$, by the
Gauss--Milgram formula \cite{Nik80}:\footnote{For a fixed finite quadratic form, the higher central charges of \cite{Kaidi21} are phases of Gauss sums formed from higher powers of the line spins; the first is the usual Gauss--Milgram phase.}
\begin{equation}
\frac{1}{\sqrt{|A|}}\sum_{a\in A}e^{2\pi iq(a)}=e^{2\pi i c_-/8}.
\label{eq:gauss-sum}
\end{equation}
A bosonic topological boundary of this type requires $c_-\equiv0\pmod8$. The reason is that $c_-$ measures a residual dependence on geometry. The partition function of a three-dimensional topological theory is defined only after a framing of the three-manifold is chosen, and a unit change of framing multiplies it by $e^{2\pi i c_-/24}$ \cite{Witten89}. This dependence is the framing anomaly of the finite sector. A topological boundary condition would make the theory independent of this choice, so it can exist only when $c_-$ vanishes. The line data fix $c_-$ only modulo eight, since stacking with an invertible bosonic $E_8$ theory shifts $c_-$ by eight without changing the lines. This framing is a choice for the whole three-manifold. The framing of an individual line is a different choice, and twisting it by one unit measures that line's spin. A trivial phase is necessary, but the subgroup conditions must still be checked.

 A topological boundary can absorb the lines, but not the invertible factor of \cref{sec:spin-conventions}. If its central charge is non-zero, the QFT keeps a framing anomaly.

\section{Differential cohomology}
Our physical starting point is ten-dimensional Type IIB theory on a spacetime whose
transverse geometry is the cone $C(Y)$. For
$Y=S^3/\Gamma_{\mathrm{ADE}}$ the theory at the tip is six-dimensional, while
$Y=L^7(n;1,1,1,1)$ gives a two-dimensional theory. In either case the ten-dimensional
RR degrees of freedom can be represented as edge modes of an auxiliary
eleven-dimensional topological theory on $W_{11}=N_{d+2}\times Y$, with
$\partial N_{d+2}=M_{d+1}$ \cite{BM06,HTY22,GEH24}. Section 4 uses the differential
K-theory form of that theory. Here we first retain its separate differential-cohomology
components to see what the degree-split approximation captures.

Let the local cone be $X=C(Y)$ and suppose its tip engineers a $d$-dimensional local theory. The SymTFT is $(d+1)$-dimensional. Write $\mathcal A_{11}$ for the complete eleven-dimensional invertible theory on $N_{d+2}\times Y$, and $\mathcal A_{d+2}^{\mathrm{bg}}$ for its fixed-background response on $N_{d+2}$. The boundary theory lives on $M_{d+1}=\partial N_{d+2}$. Their relation is
\begin{equation}
\mathcal A_{11}
\xrightarrow{ \quad\qquad \int_Y\qquad\quad}
\mathcal A_{d+2}^{\mathrm{bg}}
\xrightarrow{\substack{\text{boundary condition,}\\
\text{gauge-parameter descent,}\\
\text{edge-field quantization}}}
\Tsymm{d+1}(Y).
\label{eq:reduction-chain}
\end{equation}
 The first arrow is integration over the link. The second arrow
uses a boundary condition and sums over the resulting edge fields. When $Y$ is
seven-dimensional, the intermediate response is four-dimensional and the
boundary SymTFT is three-dimensional.

  When computing the bulk finite metric group, we retain flat torsion modes on $Y$. The purely gravitational phase and possible modes localized at the singularity are separate from the finite RR calculation performed here.

\subsection{Differential cohomology classes}
To combine topological classes with curvature and holonomy, we use differential
cohomology\new{ \cite{CS85,HS05,Freed00}}. Its role in SymTFT reductions is discussed in \cite{ABGE23,GEH24}.
A degree-$p$ differential cohomology class $\check C\in\Hhat^p(X)$ contains the following data: an integral topological class $I(\check C)\in H^p(X;\Z)$, a closed curvature form with integral periods $R(\check C)\in\Omega^p_{\mathrm{cl},\Z}(X)$, and flat holonomy data not determined by the curvature. They are organized by two short exact sequences:
\begin{align}
0&\longrightarrow H^{p-1}(X;\R/\Z)
\longrightarrow \Hhat^p(X)
\xrightarrow{R}\Omega^p_{\mathrm{cl},\Z}(X)
\longrightarrow0,
\label{eq:diffcoh-flat}\\
0&\longrightarrow
\Omega^{p-1}(X)/\Omega^{p-1}_{\mathrm{cl},\Z}(X)
\longrightarrow\Hhat^p(X)
\xrightarrow{I}H^p(X;\Z)
\longrightarrow0.
\label{eq:diffcoh-top}
\end{align}
When $R(\check C)=0$, the class is flat and assigns an $\R/\Z$-valued holonomy to every closed $(p-1)$-cycle. Torsion topological classes survive precisely in this flat layer. They vanish in de Rham cohomology but may have non-trivial finite holonomy.

Differential cohomology has a product
\[
\star:\Hhat^p(X)\otimes\Hhat^q(X)\longrightarrow\Hhat^{p+q}(X)
\]
compatible with the wedge product of curvatures and the integral cup product. When $p+q=\dim X+1$, multiplying and integrating over $X$ gives
\begin{equation}
(\check A,\check B)_X:=\int_X\check A\star\check B\in\R/\Z.
\label{eq:diffcoh-pairing}
\end{equation}
This pairing is perfect. A self-dual field instead requires a quadratic refinement of the pairing. For Type IIB, this latter structure belongs naturally to differential K-theory and will be treated in Section 4.

\subsection{Torsional linking form via reduction}
\label{sec:coh-descent}
Let $Y$ be a closed oriented manifold. Represent an order-$n$ class
$t\in\Tor H^p(Y;\Z)$ by an integral cocycle $T$ and choose an integral
$(p-1)$-cochain $U$ with $\delta U=nT$. In a Hopkins--Singer convention\new{ \cite{HS05}} a flat
representative is $\check t=(T,-U/n,0)$. Its characteristic class is $t$, its
curvature vanishes, and the real cochain remembers the torsion holonomy. For
$t_i\in\Tor H^p(Y;\Z)$ and $t_j\in\Tor H^q(Y;\Z)$ with $p+q=\dim Y+1$, the
linking form can be evaluated as
\begin{equation}
\lambda_Y(t_i,t_j)=\frac{1}{n_i}\langle U_i\smile T_j,[Y]\rangle\pmod1,
\qquad
\int_Y\check t_i\star\check t_j=-\lambda_Y(t_i,t_j).
\label{eq:diffcoh-linking}
\end{equation}
The relative minus sign in \eqref{eq:diffcoh-linking} follows from the
differential-cochain product convention used here. Reversing the orientation
of $Y$ changes the signs of both quantities.\footnote{In particular, reversing
the orientation of the link sends $(A,q)$ to $(A,-q)$.}
Changing $U_i$ or the flat representative changes the result by an integer, so the
coefficient does not depend on those choices.

Choose free generators $v_a$ and torsion generators $t_i$ on $Y$, with differential
lifts $\check v_a$ and $\check t_i$. The eleven-dimensional degree-split field is
expanded in components of the form
\begin{equation}
\check G=\sum_a\check f_a\star\check v_a+
\sum_i\check B_i\star\check t_i+\check G_{\mathrm{rest}}.
\label{eq:coh-expansion}
\end{equation}
The order-$n_i$ relation reduces the external coefficients to finite fields,
including Bockstein data when a differential lift is not of exact order $n_i$.

To see the boundary action rather than just its coefficient, write $h$ for differential-cohomology holonomy and $\check\Omega_H$ for the differential-cochain density of the eleven-dimensional bilinear action. On a closed eleven-manifold, $h$ of the fully integrated degree-twelve differential class is an element of $\R/\Z$, and $\exp(2\pi i h)$ is the corresponding $U(1)$ phase. Let $\check a_p$ and
$\check a_q$ be two eleven-dimensional differential cocycles with $p+q=12$.
The ordinary-cohomology approximation contains a bilinear term
$2\pi i\,h(\int_{W_{11}}\check a_p\star\check a_q)$. Under
$\check a_p\mapsto\check a_p+\check d\check b_{p-1}$ and similarly for
$\check a_q$, the product changes by $\check d\check\Lambda$, where
\begin{equation}
\check\Lambda=(-1)^p\check a_p\star\check b_{q-1}
+\check b_{p-1}\star\check a_q
+(-1)^p\check d\check b_{p-1}\star\check b_{q-1}.
\label{eq:coh-descent-cochain}
\end{equation}
This is the differential-cochain descent used in \cite[Sec.~4]{GEH24}.
Near $\partial W_{11}=M_{d+1}\times Y$, the boundary condition makes the bulk
cocycles pure gauge. Expanding the gauge parameters as
$\check b=\sum_i\check\beta_i\star\check t_i$ and integrating over the closed
link gives
\begin{equation}
h\!\left(\int_Y\Delta\check\Omega_H\right)
=\delta\mathcal L_H(\check\beta),\qquad
\mathcal L_H\supset
2\pi i\sum_{i,j}\kappa_{ij}\,
\langle\check\beta_i,\check d\check\beta_j\rangle_{M},
\quad \kappa_{ij}:=\int_Y\check t_i\star\check t_j=-\lambda_Y(t_i,t_j).
\label{eq:coh-reduced-descent}
\end{equation}

The external pairing has the degrees inherited from $p,q$. Its precise cochain
representative also carries the graded signs in \eqref{eq:coh-descent-cochain}.
For an off-diagonal pair this is a finite BF term. A self-pairing requires the
quadratic refinement and its Pontryagin-square correction. The path integral sums
over the boundary gauge parameters $\check\beta_i$, which is why the resulting
finite fields are dynamical in $\Tsymm{d+1}$. A fixed background field in the
associated $(d+2)$-dimensional invertible theory serves a different role.

\subsection{ADE singularity and bulk of the six-dimensional theory}
We first review the ADE case, which is discussed in detail in \cite{GHR19}.
Let $\Gamma\subset SU(2)$ be a finite ADE subgroup and let $Y_\Gamma=S^3/\Gamma$.
 The McKay correspondence \cite{McKay80} associates to it a simply-laced Lie algebra $\mathfrak g_\Gamma$. The exceptional spheres of the minimal ALE resolution generate the root lattice $\Lambda_r$, and their intersection matrix is the negative Cartan matrix $-C$. The long exact sequence of the boundary gives
\[
H_1(Y_\Gamma;\Z)\cong H^2(Y_\Gamma;\Z)
\cong D_\Gamma:=\Lambda_w/\Lambda_r,
\]
with $\Lambda_w$ the weight lattice of $\mathfrak g_\Gamma$, so that $D_\Gamma$ is the centre
of the corresponding simply connected group.
If $\bar\lambda,\bar\mu\in D_\Gamma$ are represented by weights $\lambda,\mu\in\Lambda_w$, then with our orientation convention
\begin{equation}
\lambda_\Gamma(\bar\lambda,\bar\mu)
=-(\lambda,\mu)_{\mathfrak g}\pmod1,
\qquad
q_\Gamma(\bar\lambda)=-\frac{1}{2}(\lambda,\lambda)_{\mathfrak g}\pmod1.
\label{eq:ADE-metric}
\end{equation}
For $A_{N-1}$, with $D_\Gamma\cong\Z_N$, this becomes
\[
\lambda(k,l)=\frac{kl}{N},
\qquad
q(k)=-\frac{k(N-k)}{2N}\pmod1.
\]
After expanding the self-dual five-form in the torsion classes of $Y_\Gamma$,
the finite three-form sector of the seven-dimensional SymTFT has defect data
$(D_\Gamma,\lambda_\Gamma,q_\Gamma)$. Its action is a higher-dimensional
Wu--Chern--Simons theory.

\subsection{$\C^4$ orbifold and bulk of the two-dimensional theory}\label{sec:coh-C4}
The ADE case above used the resolution and its intersection form. For $\C^4/\Z_n$ the
same data follow from the toric resolution, but they can be read off the cohomology ring of
the lens space directly, which is what we do here.
Let
\[
Y_n=L^7(n;1,1,1,1)=S^7/\Z_n,
\qquad n=2,4,
\]
and let $x\in H^2(Y_n;\Z)\cong\Z_n$ be a generator. Then $x^2$ and $x^3$ generate the torsion subgroups of $H^4$ and $H^6$. If the RR field is separated into the form-degree sectors associated with $C_2,C_4,C_6$, ordinary cohomology sees
\begin{equation}
A_H^{(n)}=H^2_{\mathrm{tor}}(Y_n;\Z)
\oplus H^4_{\mathrm{tor}}(Y_n;\Z)
\oplus H^6_{\mathrm{tor}}(Y_n;\Z)
\cong\Z_n^3.
\label{eq:AH-group}
\end{equation}
Write an element as $v=ax+bx^2+cx^3$. The group $A_H^{(n)}$ is the
degree-split cohomological benchmark used in \cite[Sec.~5.2]{Zhang24}.
The diagonal form used there to discuss polarizations is a pairing on the
abstract group. The cup-product calculation below specifies the geometric
linking form in the basis $(x,x^2,x^3)$.
Its ordinary torsion linking form $\lambda_Y$ is defined by
\eqref{eq:diffcoh-linking}. If $\delta U=nX$ represents $x=[X]$, then
$U\smile X$ is the cochain used for the Bockstein lift of $x^2$. Both
linking entries are therefore the same cup-product evaluation:
\begin{equation}
\lambda_Y(x,x^3)
=\frac{1}n\langle U\smile X^3,[Y_n]\rangle
=\lambda_Y(x^2,x^2)=-\frac{1}n.
\label{eq:raw-lens-linking}
\end{equation}
The final sign fixes our orientation and generator. By
\eqref{eq:diffcoh-linking}, the corresponding differential-cohomology
products are both $+1/n$, in agreement with the explicit $n=4$
calculation of \cite[Eq.~(5.26)]{FrancoYu24}.

The pairing relevant to the IIB RR comparison has a further ingredient.
The eleven-dimensional K-theory pairing takes the product of one RR class
with the complex conjugate of the other, as reviewed in Section~4 and in
\cite[Sec.~4.5]{HTY22}. On the associated-graded cohomology group, this
conjugation is represented by the degree involution
$\tau(x^j)=(-1)^j x^j$. It follows from
$\ch_j(E^*)=(-1)^j\ch_j(E)$ on the form components. For torsion classes
the exact K-theory involution contains extension terms. For example, take the flat
line-bundle class $\eta=t-1$ on $Y_n$, with $t$ the flat line bundle of holonomy $e^{2\pi i/n}$. Then
$\eta^*=(1+\eta)^{-1}-1=-\eta+\eta^2-\eta^3$ because $\eta^4=0$.
Extend $\lambda_Y$ by zero between non-complementary degrees in $A_H^{(n)}$.
We then define the RR-compatible degree-split pairing by
\begin{equation}
\begin{aligned}
\lambda_H^{(n)}(u,v)&:=\lambda_Y(u,\tau v),\\
\lambda_H^{(n)}(x,x^3)&=-\lambda_Y(x,x^3)=\frac{1}n,\\
\lambda_H^{(n)}(x^2,x^2)&=\lambda_Y(x^2,x^2)=-\frac{1}n.
\end{aligned}
\label{eq:RR-compatible-H-linking}
\end{equation}
 For the ADE links this conjugation acts on a single degree-two layer, so
it contributes an overall sign that is absorbed in the orientation convention. A relative
sign appears only when layers of different degree pair. One quadratic refinement of this RR-compatible comparator is
\begin{equation}
q_H^{(n)}(a,b,c)=\frac{ac}{n}-\frac{b^2}{2n}\pmod1.
\label{eq:qH}
\end{equation}
The half in the middle term comes from the self-dual quadratic refinement. Its polarization gives
$\lambda_H(x^2,x^2)=-1/n$. For even $n$ the expression is well-defined on
$b\in\Z_n$, since replacing $b$ by $b+n$ changes it by the integer
$-b-n/2$.
The resulting bosonic degree-split comparator is
\begin{equation}
\mathcal T_{H,\mathrm{bos}}^{3}(Y_n)
=\CSfin\left(\Z_n^3,q_H^{(n)}\right).
\label{eq:H-SymTFT-lens7}
\end{equation}

Mathematically, the defect group $A_H^{(n)}$ is the associated graded of the complex K-theory AHSS \cite{Zhang24}. The displayed $q_H^{(n)}$ is an additional RR-compatible refinement of that degree-split group. It treats the three layers (at cohomological degrees $2$, $4$, and $6$, respectively) as if they had nothing to do with
one another, which is incorrect for the Type IIB RR field and is what we address with
K-theory.

\section{Differential K-theory}
Our starting point is that the ten-dimensional RR field is globally represented by
complex differential K-theory. It is also self-dual, so we describe it as the edge
mode of an eleven-dimensional invertible bulk theory. That bulk theory is the
anomaly theory of the boundary field \cite{BM06,HTY22}.

\subsection{Eleven-dimensional quadratic refinement via differential K-theory}
\label{sec:11d-quadratic-framework}
A self-dual RR field needs a bulk anomaly theory whose phase retains both its
pairing and its quadratic refinement. In Type IIB, this is made possible by using the
real structure in the pairing.

\subsubsection{Differential K-theory and pushforward}
\label{sec:diffK-classes}
The RR field carries quantized flux and global holonomy as well as local curvature.
To write an action we must integrate a differential K-theory class over a manifold to get a number. This integration is the \emph{pushforward}.
Complex differential K-theory $\Khat^p(X)$ is the differential refinement of complex K-theory. Its curvature is a Bott-periodic version of closed differential forms (an even total form $\sum_j\omega_{2j}$ rather than a form of a single degree, since complex K-theory is $2$-periodic and only the parity of the degree is meaningful). Its topological class is $I(\check A)\in K^p(X)$, and its flat layer is $K^{p-1}(X;\R/\Z)$. As in ordinary differential cohomology, it fits into two short exact sequences. The difference is that both the topological layer and the product belong to K-theory rather than to mutually independent ordinary cohomology groups in separate form degrees.

In a Hopkins--Singer-type cocycle model, a class $\check A\in\Khat^0(X)$
may be represented by a triple $(V,\nabla,C)$, where $V$ is a virtual
complex vector bundle, $\nabla$ is a connection, and $C$ is an odd total
form. We use the same check letter for a differential cocycle and for its class. On a closed manifold the functionals below depend only on the class. On a manifold with boundary they also depend on the cocycle, and we say so where it matters. With a
fixed connection on $TX$, write $\Ahat(TX)$ for its closed Chern--Weil
representative. The ordinary differential K-theory curvature $R$ and the
form $C$ are related by
\begin{equation}
\sqrt{\Ahat(TX)}\,R(\check A)
=\sqrt{\Ahat(TX)}\,\ch(\nabla)+dC.
\label{eq:HS-cocycle}
\end{equation}
Thus $R$ itself is the differential Chern character.\footnote{\label{fn:form-normalization}
In the unrescaled differential K-theory model of Freed--Lott
\cite{FreedLott10}, the form coordinate $\underline C$ enters the curvature
as $R(\check A)=\ch(\nabla)+d\underline C$. The convention of
\cite[Sec.~2.2.2]{HTZ25} uses
$C=\sqrt{\Ahat(TX)}\,\underline C$.
Consequently the local pushforward term is equivalently
$\int_X\sqrt{\Ahat(TX)}\wedge C
=\int_X\Ahat(TX)\wedge\underline C$.
The equivalence uses $d\sqrt{\Ahat(TX)}=0$; products and changes of
representative are transformed with the same dictionary.}
For comparison with the physical RR normalization we write
$G(\check A)=\sqrt{\Ahat(TX)}R(\check A)$, with the overall $2\pi$
normalization absorbed in $G$. The corresponding cohomological RR flux
formula is given in \cite[Eq.~(2.17)]{MW00}.

Let $Y$ be a closed odd-dimensional spin manifold, as in our examples, and let $p:Y\to\mathrm{pt}$. The spin structure determines a K-orientation. In differential K-theory this map has the form
\[
p_!:\Khat^0(Y)\longrightarrow\Khat^{-\dim Y}(\mathrm{pt})\cong\R/\Z,
\]
the last isomorphism being the odd-degree differential K-group of a point.

On an even-dimensional spin manifold, the pushforward gives an integer index. For a closed odd-dimensional spin manifold $X$, it takes values in $\R/\Z$ and defines the holonomy functional
\begin{equation}
\chi_{\C,X}(\check A)
=\etabar(D_X\otimes V)+
\int_X\sqrt{\Ahat(TX)}\wedge C
\pmod1.
\label{eq:chiC}
\end{equation}
Here $\etabar=(\eta(0)+\dim\ker D)/2$, where
$\eta(D,s)=\sum_{\lambda\ne0}\operatorname{sign}(\lambda)|\lambda|^{-s}$, continued to
$s=0$, measures the asymmetry between the positive and the negative part of the spectrum
of $D$. The APS index theorem \cite{APS75} guarantees that, under a change of cocycle representative, the variation of the eta term is canceled by that of the local Chern--Simons term. If $\check A$ is flat and one may take $C=0$, then $\chi_\C$ is simply the reduced $\eta$-invariant of the twisted Dirac operator.
For the virtual flat representation bundles used below we take the canonical
connection and $C=0$. The spectral and linking
orientations are compared in Section~\ref{sec:K-C4-examples}.

Using complex conjugation $\check B\mapsto\check B^*$, define the perfect pairing
\begin{equation}
(\check A,\check B)_X
:=\chi_{\C,X}(\check A\cdot\check B^*)\in\R/\Z.
\label{eq:K-pairing}
\end{equation}
On its torsion layer, this pairing nondegenerately pairs flat differential K-classes with $\Tor K^0(X)$. This is the differential origin of the K-theory linking form.

The reduced group
\begin{equation}
\eK^0(Y)=\ker\bigl(K^0(Y)\to K^0(\mathrm{pt})=\Z\bigr),
\qquad
K^0(Y)=\eK^0(Y)\oplus\Z,
\label{eq:reduced-K}
\end{equation}
consists of the classes of zero virtual rank. We work in it throughout and write
$A_K=\Tor\eK^0(Y)$ for its torsion subgroup.

\subsubsection{The eleven-dimensional quadratic action}
\label{sec:11d-action}
On an eleven-dimensional spin manifold $W_{11}$ with boundary,
the self-dual Type IIB RR field can be regarded as a boundary mode of an
eleven-dimensional invertible theory. On a closed $W_{11}$, the action $Q(\check a)$ defined below depends only on the class of $\check a$ in $\Khat^0(W_{11})$, by the APS argument quoted
below \eqref{eq:chiC}. The complex K-theory pairing \eqref{eq:K-pairing} requires a quadratic refinement
\begin{equation}
Q(\check A+\check B)-Q(\check A)-Q(\check B)+Q(0)
=(\check A,\check B)_{W_{11}}.
\label{eq:Q-axiom}
\end{equation}
For complex K-theory, the real structure on $\check A\check A^*$ allows one to define
\begin{equation}
Q(\check A)=\chi_{\R,W_{11}}(\check A\cdot\check A^*),
\label{eq:Q-definition}
\end{equation}
where $\chi_\R$ is the corresponding KO-theory holonomy functional \cite{Gilkey87}. For
$\dim W_{11}=8k+3$, its real normalization satisfies
$2\chi_\R(\check v)=\chi_\C(c(\check v))$ in $\R/\Z$, with $c$ the
complexification map \cite[Secs.~2.2.3, 4.1]{HTZ25}. Note that $\chi_\R$ is half of a complex value known modulo two, not modulo one.

The action has a simple physical meaning \cite[Sec.~4.1]{HTZ25}. For a class given by a Chan--Paton bundle $E$, $\check a\check a^{*}=\operatorname{End}(E)$ is the adjoint bundle, and the $\eta$-invariant in $Q$ is the anomaly of the adjoint fermion, the gaugino, on the corresponding branes. In \eqref{eq:IIB-11d-action} the background $\check A$ is given by the Chan--Paton bundle of the D9 and anti-D9 branes, and the subtraction of $Q(\check A)$ cancels their gaugino anomaly. The same happens in M-theory, where the $C$-field phase is half the $\eta$-invariant of the $E_8$ gaugino \cite{Witten96}. The bilinear pairing is the polarization of $Q$, and picks out the bifundamental fermions between two different branes. In the probe quiver of \cref{sec:quiver} the gauginos are counted on the diagonal of the Euler matrix, and the bifundamental fermions off the diagonal.

Since
$(-\check A)(-\check A)^*=\check A\check A^*$, this canonical refinement is even.
Combining $Q(-\check A)=Q(\check A)$ with \eqref{eq:Q-axiom} yields
\begin{equation}
2\bigl(Q(\check A)-Q(0)\bigr)=(\check A,\check A)_{W_{11}}.
\label{eq:Q-even}
\end{equation}
For comparison, a general quadratic refinement obeys
\begin{equation}
2Q(\check A)=(\check A,\check A)-(\check A,\check\nu)+2Q(0),
\label{eq:Q-linear-shift}
\end{equation}
so the characteristic element of the canonical IIB action is $\check\nu=0$
when the pairing is perfect. In the standard
IIB construction, the spin structure enters \eqref{eq:Q-definition} directly;
other spin lifts and localized data at an orbifold tip may select different
finite refinements \cite{HTY22,HTZ25}.

Equation \eqref{eq:Q-even} fixes twice the quadratic function. An order-two
linear character $\mu$ gives $Q+\mu$ the same polarization and evenness,
so the complete real K-theory action selects the refinement. Expanding
around a nonzero background $\check A_0$ also gives
\begin{equation}
Q(\check A_0+\check b)-Q(\check A_0)
=Q(\check b)-Q(0)+(\check A_0,\check b)_{W_{11}}.
\label{eq:Q-background-linear}
\end{equation}
The finite linear character used for the ADE example below is compatible
with the canonical eleven-dimensional $\check\nu=0$.

The eleven-dimensional bulk action is
\begin{equation}
S_{11}=2\pi i\bigl(Q(\check a)-Q(\check A)\bigr),
\qquad
\check a|_{\partial W}=\check A|_{\partial W},
\label{eq:IIB-11d-action}
\end{equation}
where $\check a$ is integrated over and $\check A$ is a background, and the boundary condition is an equality of differential K-theory classes. This subtraction enforces that, once the boundary condition is imposed throughout the bulk, the bulk phase is trivial, so that the boundary carries no degrees of freedom beyond the edge modes we are after \cite{HTZ25}. In the topologically trivial sector, this reduces to the democratic-form expression $\frac{1}{2}\int C\,dC+\cdots$, with $C$ the rescaled form of \eqref{eq:HS-cocycle}. In the flat torsion sector, all curvature terms vanish and the remaining fractional phase is determined by $\eta$-invariants.

\subsection{Link reduction}
\label{sec:K-reduction}
Let $W_{11}=N_{d+2}\times Y$, where $Y$ is a closed odd-dimensional spin link and $\partial N_{d+2}=M_{d+1}$. To derive a SymTFT action on $M_{d+1}$ from the eleven-dimensional theory, its gauge variation must be integrated over $Y$ and transgressed to the boundary \cite{GEH24}. Under $\check a\mapsto\check a+\check d\check b$, the quadratic identity \eqref{eq:Q-axiom} and \eqref{eq:Q-linear-shift} formally give
\begin{equation}
\Delta_{\check b}Q:=Q(\check a+\check d\check b)-Q(\check a)
=(\check a,\check d\check b)+\bigl[Q(\check d\check b)-Q(0)\bigr].
\label{eq:gauge-variation}
\end{equation}
A relative representative of $Q$ is needed to transgress \eqref{eq:gauge-variation} into a boundary action, including the $\eta$-dependent part of the eleven-dimensional gauge variation.

\subsubsection{Mathematical preliminaries: bundles and K-theory on lens spaces}
\label{sec:flat-bundles}
To compute the finite RR couplings from the internal geometry, we need concrete
representatives of the torsion K-classes. On generalized lens spaces these are
obtained from flat bundles associated with virtual representations of $\Gamma$.
Their characters provide the input for the $\eta$-invariant calculation.

Torsion classes are invisible to Chern--Weil theory. For the flat rank-zero representatives used here, every Chern--Weil
form built from the class vanishes identically, and we are only left with holonomies.
A bundle can be flat and still globally non-trivial, because parallel transport around
a noncontractible loop gives a phase that cannot be undone.

Such bundles are easy to list on $Y=S^{2k-1}/\Gamma$. The sphere is simply connected,
so $\pi_1(Y)=\Gamma$. A unitary representation $\rho:\Gamma\to U(r)$ makes $\Gamma$ act
diagonally on the trivial bundle $S^{2k-1}\times\C^r$, and the quotient is a bundle
$E_\rho$ over $Y$:
\begin{equation}
\gamma\cdot(x,w)=(\gamma x,\rho(\gamma)w),
\qquad
E_\rho=(S^{2k-1}\times\C^r)/\Gamma,
\label{eq:flat-from-rep}
\end{equation}
where $x\in S^{2k-1}$ is a point of the sphere and $w\in\C^r$ a vector in the fibre.
The trivial connection is invariant under the constant action of $\rho$, so it
descends to $E_\rho$, which is flat. We label a loop by the inverse deck transformation, so its holonomy is $\rho(\gamma)$ in this convention. For $\Gamma=\Z_n$ a
one-dimensional $\rho$ is fixed by where the generator goes,

\begin{equation}
\rho_l(a)=e^{2\pi il/n},
\qquad
\rho_l(a^m)=e^{2\pi ilm/n},
\qquad l=0,1,\ldots,n-1,
\label{eq:rho-l}
\end{equation}
which gives $n$ flat line bundles $L_l$, with $L_0$ trivial. We write $t=L_1$ for the basic one, so that $L_l=t^l$. Throughout, we use the same symbol for a virtual representation and the K-theory class of its flat bundle. In one dimension a
representation and its character coincide. Physically, this phase is the holonomy acquired
by a unit charge around a generator of $\pi_1(Y)$.

The converse is what we need. For generalized lens spaces the reduced K-group is a
quotient of the representation ring $R(\Gamma)$, the ring of virtual representations of
$\Gamma$ with direct sum as addition and tensor product as multiplication, so every class
in $\Tor\eK^0(Y)$ is the
image of a virtual representation, and a representation in the kernel gives a bundle that is
K-theoretically trivial. \Cref{sec:ADE-example} derives this, and it is what lets us compute
with characters rather than with bundles.

A lift of the $\Gamma$ action to the spin bundle is also needed to define the
Dirac operator on such generalized lens spaces. A twisted
spinor on $Y$ is a spinor $f$ on the sphere for which moving the point by $\gamma$ has the
same effect as acting on the value of $f$,
\begin{equation}
f(\gamma x)=\varepsilon(\gamma)\,\rho(\gamma)\,f(x),
\label{eq:spin-lift-cond}
\end{equation}
where the value of $f$ carries two indices: $\rho(\gamma)$ acts on the $\C^r$ fibre of
$E_\rho$ and $\varepsilon(\gamma)$ on the spinor index. The second factor is not determined
by $\gamma$. Spinors transform under $\mathrm{Spin}(2k)$, the double cover of $SO(2k)$,
while $\Gamma\subset U(k)\subset SO(2k)$ acts by rotations, so each $\gamma$ has two lifts
to $\mathrm{Spin}(2k)$ differing by a sign. The consistent choices of $\varepsilon$ are the
spin structures on $Y$. For the seven-dimensional examples we use the lift
induced by $\Z_n\subset SU(4)\to\operatorname{Spin}(8)$. For $n=2,4$ the
other lift also preserves invariant spinors, but gives a different equivariant
Dirac projection \cite{BobevBomans22}; \cref{app:RP3} illustrates the effect
of changing the lift.

\subsubsection{Reduction of differential K-theory classes}
\label{sec:K-field-reduction}

The K\"unneth theorem for complex K-theory \cite{Atiyah62} gives the short exact sequence
\begin{equation}
0\longrightarrow
\bigl[K^*(N)\otimes K^*(Y)\bigr]^0
\longrightarrow K^0(N\times Y)
\longrightarrow
\Tor_1^{\Z}\bigl(K^*(N),K^*(Y)\bigr)^1
\longrightarrow0.
\label{eq:Kunneth}
\end{equation}
The superscripts are the total $\Z_2$ degree:
\[
\bigl[K^*(N)\otimes K^*(Y)\bigr]^0
=\bigl(K^0(N)\otimes K^0(Y)\bigr)\oplus\bigl(K^1(N)\otimes K^1(Y)\bigr),
\]
\[
\Tor\bigl(K^*(N),K^*(Y)\bigr)^1
=\Tor\bigl(K^0(N),K^1(Y)\bigr)\oplus\Tor\bigl(K^1(N),K^0(Y)\bigr).
\]
The topological sequence
motivates the expansion below, which we take at the level of differential cocycles.

For the generalized lens spaces used in this article, $K^1(Y)\cong\Z$ is torsion-free.
Rationally $K^0\otimes\Q=H^{\mathrm{even}}(Y;\Q)$ and $K^1\otimes\Q=H^{\mathrm{odd}}(Y;\Q)$,
and in the AHSS $K^1$ only receives contributions from odd-degree cohomology. For $Y=S^3/\Gamma$ one has
$H^*(Y;\Z)=(\Z,0,\Gamma^{\mathrm{ab}},\Z)$, and for $Y=L^7(n;1,1,1,1)$ one has
$H^*(Y;\Z)=(\Z,0,\Z_n,0,\Z_n,0,\Z_n,\Z)$. In both cases the only odd-degree contribution is
the top class $H^{2k-1}(Y;\Z)=\Z$, so $K^1(Y)\cong\Z$ \cite{GilkeyBook}. Because it is
torsion-free, the degree-one $\Tor$ term in \eqref{eq:Kunneth} collapses to
$\Tor(K^1(N),A_K)$, so $A_K$ is the only finite internal input.
Choose torsion generators $e_i\in A_K$ of orders $n_i$. They admit flat differential K-theory lifts
\begin{equation}
\check e_i\in\Khat^0(Y),
\qquad
I(\check e_i)=e_i,
\qquad
R(\check e_i)=0.
\label{eq:flat-K-lift}
\end{equation}
We use the canonical flat lifts defined by representations in the spectral calculation. A topological relation $n_i e_i=0$ may leave a nonzero topologically trivial flat class $n_i\check e_i$. The torsion bilinear pairing is independent of them.

In the flat torsion sector, the eleven-dimensional field and the gauge parameter are
expanded as
\begin{equation}
\check a=
\sum_i\pi_N^*\check\alpha_i\cdot\pi_Y^*\check e_i
+\check a_{\mathrm{free}},
\qquad
\check b=\sum_i\pi_N^*\check\beta_i\cdot\pi_Y^*\check e_i,
\label{eq:K-expansion}
\end{equation}
with $\check\alpha_i$ the bulk field coefficients on $N_{d+2}$ and
$\check\beta_i$ their gauge parameters, one cochain degree lower. For a seven-dimensional link, the lines of the
three-dimensional theory couple to a one-form field. In the integral external-product sector, the first Chern class of $\check\alpha_i$ modulo $n_i$ represents the bulk background $B_i$ of \cref{sec:gilkey-main}. The three-dimensional gauge fields are introduced in \cref{sec:K-quadratic-reduction}.

The main difference from ordinary cohomology is the multiplicative structure of this expansion. Additive relations among the $e_i$ identify equivalent coefficient presentations, while their products determine the couplings. The separate AHSS degree layers are not independent. For $L^7(n;1,1,1,1)$, for example, $e_1=\eta$, $e_2=\eta^2$, and $e_3=\eta^3$ project in the associated graded to $H^2,H^4,H^6$, respectively. For $n=2$, however, $\eta^2=-2\eta$ and $\eta^3=4\eta$. In brane language, one unit of the degree-four charge is the same as minus two units of the degree-two charge. The three ordinary-cohomology backgrounds are therefore different filtration components of one finite K-theory field.

\subsubsection{Reduction of the bilinear form}
\label{sec:gilkey-main}
We separate the eleven-dimensional pairing into coefficients
determined by the internal geometry and a pairing of the external K-theory
classes. The internal coefficients will be denoted by $\lambda_K$; their
evaluation by Dirac $\eta$-invariants is derived below and in Appendix~\ref{app:gysin}.
For the external-product representatives in \eqref{eq:K-expansion}, we take
$\check\alpha_i\in\Khat^0(N)$ and retain these complete differential K-classes.

Write $d_Y=\dim Y$, and let $p_Y := \pi_N: N\times Y\to N$, $r_Y:Y\to\mathrm{pt}$,
and $p_N:N\to\mathrm{pt}$. We use compatible product spin structures and
differential K-orientations.

For $e_i,e_j\in A_K$, define the K-theory linking pairing by
\begin{equation}
\lambda_K(e_i,e_j)
:=\chi_{\C,Y}(\check e_i\cdot\check e_j^*)
\in\Q/\Z.
\label{eq:K-linking-def}
\end{equation}
Changing the flat lifts changes the right-hand side only by an integer, so $\lambda_K$ depends only on the topological torsion classes. Perfectness implies that it is nondegenerate. If the dimension of $Y$ introduces an additional grading sign under conjugation, that sign is absorbed in the convention for $*$.

Physically, $\chi_{\C}(\check e_i\check e_j^*)$ is the $\eta$-invariant of the fermions stretched between branes carrying the charges $e_i$ and $e_j$, the off-diagonal part of the gaugino of \cref{sec:11d-action}. The diagonal part, which needs the real structure, enters only in the quadratic reduction of \cref{sec:K-quadratic-reduction}.

Before identifying this coefficient with a number, its pushforward is the point
class $\check\lambda_{ij}:=(r_Y)_*(\check e_i\check e_j^*)\in
\Khat^{-d_Y}(\mathrm{pt})$. For the odd-dimensional links considered here,
Bott periodicity identifies this group with $\R/\Z$, and the value of
$\check\lambda_{ij}$ is $\lambda_K(e_i,e_j)$.

The factorization we seek uses the projection formula. For external and internal
classes $\check x\in\Khat^0(N)$ and $\check y\in\Khat^0(Y)$, respectively,
\cite{FreedLott10}
\begin{equation}
(p_Y)_*\bigl(\pi_N^*\check x\cdot\pi_Y^*\check y\bigr)
=\check x\cdot p_N^*(r_Y)_*(\check y).
\label{eq:projection-formula}
\end{equation}
The $\check x$ factors on the two sides agree trivially. The $\check y$ factors agree because, on a product, pushing forward along $N\times Y\to N$ is the same as pushing forward along $Y\to\mathrm{pt}$.
Let $\check a_{\mathrm{fin}}$ denote the sum of the terms containing
$\check e_i$ in \eqref{eq:K-expansion}, and take a second field
$\check a'_{\mathrm{fin}}$ with external coefficients $\check\alpha'_j$.
For this external-product sector, \eqref{eq:projection-formula} gives the
K-theory pairing integrated over the internal fibre $Y$:
\begin{equation}
\begin{aligned}
\bigl\langle\check a_{\mathrm{fin}},\check a'_{\mathrm{fin}}\bigr\rangle_{K,Y}
&:=(p_Y)_*\bigl(\check a_{\mathrm{fin}}
                   (\check a'_{\mathrm{fin}})^*\bigr)\\
&=\sum_{i,j}\check\alpha_i(\check\alpha'_j)^*
                 \cdot p_N^*\check\lambda_{ij}
\quad\in{\Khat^{-d_Y}(N)}.
\end{aligned}
\label{eq:pairing-collapse}
\end{equation}

On a closed even-dimensional spin $N$, a further pushforward gives a scalar.
Writing $\alpha_i=I(\check\alpha_i)$ and
$\alpha'_j=I(\check\alpha'_j)$, define the external K-theory pairing by
\begin{equation}
\begin{aligned}
\langle\alpha_i,\alpha'_j\rangle_{K,N}
&:=\operatorname{ind}\bigl(D_N\otimes\alpha_i(\alpha'_j)^*\bigr)
\in\Z,\\
\bigl\langle\check a_{\mathrm{fin}},\check a'_{\mathrm{fin}}\bigr\rangle_{K,N\times Y}
&:=(p_N)_*\bigl\langle\check a_{\mathrm{fin}},\check a'_{\mathrm{fin}}\bigr\rangle_{K,Y}\\
&=\sum_{i,j}\lambda_K(e_i,e_j)\langle\alpha_i,\alpha'_j\rangle_{K,N}
\quad\in\R/\Z.
\end{aligned}
\label{eq:bilinear-reduced-action}
\end{equation}
The flat point class $\check\lambda_{ij}$ makes the external factor depend only
on this integer K-theory index. This scalar pairing is the
polarization of the reduced quadratic action. In a basis of generators, the
matrix $\Lambda_{ij}=\lambda_K(e_i,e_j)$ must respect the relations of $A_K$:
if $\sum_i r_i e_i=0$, then $\sum_i r_i\Lambda_{ij}\in\Z$. These relations
remain part of the external field description.

On $N_4$ we restrict to the rank-zero sector, whose boundary fields are one-forms on $M_3$. For integrally liftable classes the external coefficients give finite two-form backgrounds $B=\sum_i(c_1(\alpha_i)\bmod n_i)e_i\in H^2(N_4;A_K)$. The $(-1)$-form and one-form symmetry sectors of the two-dimensional theory studied in \cite{FrancoYu24} are set aside.

The reduction above leaves the internal coefficients $\lambda_K(v,w)$ to be
evaluated on the closed link.
We write $v,w$ rather than the generators $e_i$ of \cref{sec:K-field-reduction} because the classes need not be generators. The $\eta$ formula below holds for arbitrary rank-zero virtual representations, and we use it for arbitrary elements of $A_K$. In the basis
$\{e_i\}$ it gives $\Lambda_{ij}=\lambda_K(e_i,e_j)$.

Suppose that the product $vw^*$ is represented by a rank-zero virtual flat bundle $V_{v,w}$, built from a representation of $\Gamma$ as in \cref{sec:flat-bundles}. Its curvature and local Chern--Weil terms vanish, and the odd-dimensional differential K-theory pushforward of \cref{sec:diffK-classes} is represented by the reduced $\eta$-invariant\new{ \cite{FreedLott10,SS00}}:
\begin{equation}
\lambda_K(v,w)=\etabar(D_Y\otimes V_{v,w})\pmod1.
\label{eq:eta-target}
\end{equation}
The rank-zero condition removes the universal contribution proportional to the ordinary untwisted spectrum.

Let $\Gamma\subset U(k)$ act freely on $S^{2k-1}\subset\C^k$, and equip the
quotient with the spin$^c$ orientation induced by this unitary action. For
$\Gamma\subset SU(k)$ this specifies the induced spin lift. If $v,w$ are
rank-zero virtual representations with characters $\chi_v,\chi_w$, the
Gilkey--Donnelly formula for this choice is
\begin{equation}
\boxed{
\lambda_K(v,w)=
\frac{1}{|\Gamma|}
\sum_{\substack{\gamma\in\Gamma\\\gamma\ne1}}
\frac{\chi_v(\gamma)\chi_w(\gamma^{-1})}{\det_{\C^k}(1-\gamma^{-1})}
\pmod1.
}
\label{eq:Gilkey-general}
\end{equation}
First, the $\eta$-invariant on the quotient is the finite-group average of equivariant $\eta$-invariants on the sphere. The averaging projector contributes $|\Gamma|^{-1}\sum_\gamma$, while the flat twisting bundle contributes its character. Second, the equivariant APS theorem replaces each nonidentity equivariant $\eta$-invariant by the fixed-point contribution of the corresponding group element on the bounding disk, up to the equivariant index whose twisted group average is integral. Equivariant K-theory localization divides by the K-theory Euler class of the fixed-point normal representation; after evaluating its character, that Euler class is $\det_{\C^k}(1-\gamma^{-1})$. The identity sector is removed by the rank-zero virtual representation. The character at the identity is the rank, $\chi_v(1)=\operatorname{rank}v$. Our classes are reduced, so $\chi_v(1)=0$. That is what kills the $\gamma=1$ term, the one whose denominator vanishes. Two inverses appear in \eqref{eq:Gilkey-general} and they have nothing to do with each other. The one in the second character is the complex conjugation in $\lambda_K(v,w)=\chi_{\C,Y}(\check v\check w^*)$: for unitary $\rho$ one has $\chi_{w^*}(\gamma)=\chi_w(\gamma^{-1})$. The one in the denominator comes instead from the dual normal bundle in the localisation formula, as explained in \cref{app:gysin}. Appendix A derives these statements in this order. In particular it explains why the two chiralities survive the quotient to different extents, which is the whole source of the $\eta$-invariant.

The fixed-point formula for $\eta$-invariants of quotients is due to Donnelly \cite{Donnelly78}. Gilkey used it to determine the K-theory of spherical space forms \cite{Gil76}. As a quick check, take $\Gamma=\Z_2$ acting on $\C^2$ by $-1$, so that $Y=\mathbb{RP}^3$. Let $v=w=t-1$, with $t$ the sign representation. Then $\chi_v(-1)=-2$ and $\det_{\C^2}(1+1)=4$, and the formula gives $\tfrac12\cdot\tfrac{(-2)(-2)}{4}=\tfrac12$. This is the linking form of $\mathbb{RP}^3$. On $\C^4$ the only change is $\det_{\C^4}(1+1)=16$, which gives $\tfrac18$. That is the pairing on $\Z_8$ for $\C^4/\Z_2$.

For the lens space
\[
L^{2k-1}(n;a_1,\ldots,a_k),
\qquad
(z_1,\ldots,z_k)\mapsto
(\zeta^{a_1}z_1,\ldots,\zeta^{a_k}z_k),
\quad \zeta=e^{2\pi i/n},
\]
write $a$ for a chosen generator of $\Z_n$. Every element is then $a^m$, and the sum over $\gamma\in\Gamma$ becomes a sum over $m$. The basic flat line bundle $t$ has character $\chi_t(a^m)=\zeta^m$. Writing a class as
a polynomial $v=f_v(t)$ therefore gives $\chi_v(a^m)=f_v(\zeta^m)$.
 Then
\begin{equation}
\boxed{
\lambda_K(v,w)=
\frac{1}n\sum_{m=1}^{n-1}
\frac{f_v(\zeta^m)f_w(\zeta^{-m})}{\prod_{j=1}^k(1-\zeta^{-ma_j})}
\pmod1.
}
\label{eq:Gilkey-lens}
\end{equation}
The displayed $Y_2$ and $Y_4$ calculations use the $SU(4)$-induced lift.
The other lift multiplies the $m$th summand by $(-1)^m$ and can change the
bilinear pairing itself.

 The holonomy of a flat torsion class changes which spinors are allowed on $Y$, and so shifts the Dirac spectrum. The $\eta$-invariant measures the resulting regularized imbalance between positive and negative eigenvalues. On seven-dimensional lens spaces, this produces phases that cannot be reconstructed from three independent form-degree sectors, only from their non-trivial extension.

\subsubsection{Reduction of the quadratic refinement and mod $2$ periodicity}
\label{sec:K-quadratic-reduction}
The linking pairing fixes mutual braiding, but not the spins of the lines. Indeed, setting $b=-a$ in \eqref{eq:quadratic-refinement} gives $\lambda(a,a)=2q(a)$, so the pairing fixes each spin only up to adding $1/2$. \new{This is as it should be. The defect group $A_K=\Tor\eK^0(Y)$ is the group $A$ of charges of \cref{sec:spin-conventions}, not the group $\widehat A_{\mathrm f}$ of lines: the lines come from branes wrapped on K-theory classes of $Y$, and the local fermion $\psi$ is not one of these. The quadratic refinement is defined only on $\widehat A_{\mathrm f}$. Correspondingly, the link alone gives only the linking pairing. The real K-theory refinement of \eqref{eq:Q-definition} is available on a link of dimension $8k+3$, such as $S^3/\Gamma$, but not on one of dimension $8k-1$, such as $S^7/\Gamma$.} To \new{find $\widehat A_{\mathrm f}$ and its spins} we reduce the eleven-dimensional action itself, not only its pairing. The SymTFT is a Chern--Simons theory whose gauge fields are labelled by the fractional branes, the branes supported on a compact subspace of $X$, here the tip of the cone. Its level matrix is the matrix of pairings between these branes. Its lines are the branes that extend to infinity. Seen from infinity, a fractional brane carries the charge given by its pairings, so it screens these lines. This is the K-theory version of the construction of the defect group from compact and non-compact cycles \cite{DZHP15,MSW20,ADGH20}. The new feature is that a brane at the tip can be a fermion.

\label{ass:RR-reduction}
For the CY$_4$ orbifolds considered below, put
$X=[\C^4/\Gamma]$ and $Y=S^7/\Gamma$, where $\Gamma\subset SU(4)$
acts freely on $S^7$. Let $M_3$ be the three-dimensional spacetime of the SymTFT and $N_4$ a spin four-manifold with $\partial N_4=M_3$. We make the following physical assumptions.
\begin{enumerate}[label=(\roman*)]
\item There is no NS flux and no $B$-field, including discrete torsion, which is absent for cyclic $\Gamma$ and $Q_8$. We use the spin structure induced by $\Gamma\subset SU(4)$, and the differential Thom orientation it defines.\footnote{A differential Thom orientation
refines the topological spin Thom class and includes the geometric and
transgression data used to define the differential pushforward. The
smooth K-orientation framework is described in
\cite[Sec.~3.1]{BunkeSchick07}; see also \cite{FreedLott10} for the
index and pushforward. We choose the real KO and complex K orientations
compatibly under complexification, together with the product
geometry. } The background RR field is zero, and the only topological term is \eqref{eq:Q-definition}. Otherwise the action would gain a linear term, as in \eqref{eq:Q-background-linear}, which changes the spins.
\item The SymTFT on $M_3$ is obtained by descent on $N_4\times Y$ \cite{GEH24}. Its pairing needs the $\eta$-invariants of $Y$ modulo one, which Gilkey's formula gives. Its spins need them modulo two, and the integer part is fixed using a filling of $Y$. We use the cone $X$, with $\check a$ trivialized at infinity, which is the computation on $M_3\times X$ below. Since $X=[\C^4/\Gamma]$ has an orbifold point, the eleven-dimensional action and the differential KO pushforward are used here on a stack, with compact supports, and this is part of the assumption. For $\C^4/\Z_2$ and $\C^4/\Z_4$ the result can be stated without reference to the filling: the spins equal minus half the exact $\eta$-invariant of the round metric on $Y$ (\cref{app:spectral-check}).
\item A brane extending to infinity couples to the RR field through its Chan--Paton bundle and the Thom class, together with the determinant of its worldvolume fermions \cite{FH00}. After the reduction it is the Wilson line of the $\check a_i$ with the charge given by its K-theory class, with no extra fields or local terms on the line.
\end{enumerate}

The fields trivialized at infinity are sourced by branes sitting at the tip of the cone. These are the fractional branes\new{ \cite{DM96,DGM97,DDG97}}, one for each irreducible representation $\rho_i$ of $\Gamma$. In K-theory\new{, where D-brane charges on orbifolds are classified by equivariant K-theory \cite{Wit98,GC99,SV10},} the brane for $\rho_i$ is the class
$v_i=\iota_!(\rho_i)\in K_c^0(X)$, where $\iota:[\{0\}/\Gamma]\hookrightarrow X=[V/\Gamma]$ is the inclusion
of the orbifold origin, $V=\C^4$ carries the $\Gamma$-action, and $K_c$ denotes K-theory with compact support. The inclusion has real codimension eight, so $\iota_!$ raises the degree by eight, and Bott periodicity identifies the result with a degree-zero class. We write $\check v_i$ for its differential version, the pushforward of $\rho_i$ with the differential Thom orientation of input (i). Equivariant Thom and K\"unneth isomorphisms
identify $K_c^0(M_3\times X)$ with $K^0(M_3)\otimes R(\Gamma)$, so every field in this sector can be expanded in the $v_i$,
$\check a=\sum_i\check a_i\boxtimes\check v_i$, with one field $\check a_i$ on $M_3$ for each fractional brane.

Two fractional branes have an integer pairing, which counts the open strings between them with signs. Write $p_X:X\to\mathrm{pt}$, let $\beta_\R$ and $\beta_\C$ be the Bott generators of $KO^{-8}(\mathrm{pt})$ and $K^{-8}(\mathrm{pt})$, and write $N(x)=\|x\|_{KO}^2$ for the real structure in \eqref{eq:Q-definition}, so that $Q(\check a)=\chi_{\R}(N(\check a))$ and $cN(x)=xx^*$, where $c:KO\to K$ is complexification (\cref{app:quad-norm}). The self-intersection formula gives
\begin{equation}
 \begin{aligned}
 E_{ij}&=\sum_{p=0}^{4}(-1)^p
 \dim\operatorname{Hom}_\Gamma
       (\rho_i,\rho_j\otimes\Lambda^p V^*),\\
 (p_X)^K_!(v_iv_j^*)&=E_{ij}\beta_{\C},\qquad
 (p_X)^{KO}_!N(v_i)=E_{ii}\beta_{\R}.
 \end{aligned}
 \label{eq:cap-indices}
\end{equation}
We call $E$ the Euler matrix. Its entry $E_{ij}$ is the Euler characteristic of the open-string spectrum between the fractional branes $i$ and $j$, and $E$ is the matrix of multiplication by the K-theory Euler class $\lambda_{-1}(V^*)$ on $R(\Gamma)$, in the basis of irreducible representations (\cref{sec:5.2}). The matrix $E$ is the K-theory analogue of the intersection form of compact cycles. For $\C^2/\Gamma$ it is the affine Cartan matrix. The second line contains the one fact that the whole reduction rests on. In real degree eight, $c(\beta_{\R})=\beta_{\C}$, so the real
pushforward gives the full diagonal integer $E_{ii}$, with no extra
factor of two. The half in the quadratic action therefore does not disappear into the internal space. It lands on the three-dimensional factor, where the spin Chern--Simons functional defines it.

One combination of fractional branes pairs to zero with everything: the regular representation, in which each $\rho_i$ appears $\dim\rho_i$ times. It is an ordinary brane that can move away from the tip, and it carries no charge on the link. Removing it
gives an integral lattice $L\cong\Z^s$, where $s$ is the number of irreducible representations minus one, with nondegenerate symmetric form
$G:L\to L^*$. We do not assume that $G$ is even.

Inserting the expansion $\check a=\sum_i\check a_i\boxtimes\check v_i$ into the action and pushing forward over $X$ with \eqref{eq:cap-indices} gives (\cref{app:quad-proof})
\begin{equation}
 \boxed{\displaystyle
 Q_X(\check a)=\sum_i E_{ii}Q_3(\check a_i)
 +\sum_{i<j}E_{ij}(\check a_i,\check a_j)_3,}
 \label{eq:cap-quadratic}
\end{equation}
where $Q_3(a)=\chi_{\R,M_3}N(a)$ and $(a,b)_3=\chi_{\C,M_3}(ab^*)$. The first sum pairs each field with itself, with the three-dimensional quadratic refinement. The second sum pairs different fields, and needs no refinement. In the rank-zero one-form sector, where $\check a_i$ has a $U(1)$ connection $A_i$, this is the spin Chern--Simons functional with level matrix $G$ \cite[Sec.~4.5]{HTY22},
$S_G=(4\pi)^{-1}\int_{M_3}G_{ij}A_i\,dA_j$. A diagonal entry of $G$ can be odd, and this is why the theory is in general defined only with a spin structure.

The lines of this theory are Wilson lines with integer charges $\ell\in L^*$. In the geometry they are branes that extend to infinity along the cone, the analogue of non-compact cycles, while $L$ is the charge lattice of the branes at the tip, the analogue of compact cycles. A line can end on a brane at the tip. Such a brane, with charge vector $v\in L$, carries charge $Gv$ at infinity, so $\ell$ and $\ell+Gv$ are the same charge. The charges that cannot be screened form $L^*/GL$, exactly as the defect group of \cite{DZHP15} is the quotient of non-compact by compact cycles. The braiding of two lines is given by the inverse form, $\ell^{\mathsf T}G^{-1}\ell'$, and the spin of a line is half its self-pairing, $\tfrac12\ell^{\mathsf T}G^{-1}\ell$.

A brane at the tip is a local particle, and it can be a boson or a fermion. Seen from infinity it is the line of charge $Gv$, so its spin is $\tfrac12(Gv)^{\mathsf T}G^{-1}(Gv)=\tfrac12v^{\mathsf T}Gv$. It is a fermion when
\[
 p(v)=v^{\mathsf T}Gv\pmod2
\]
is odd. Screening by such a brane removes the charge of a line but leaves the local fermion $\psi$ of \cref{sec:spin-conventions} behind. To keep track of this, we label a line by its charge $\ell$ and by $\epsilon\in\Z_2$, which says whether $\psi$ is attached, and screening by $v$ acts as $(\ell,\epsilon)\mapsto(\ell+Gv,\epsilon+p(v))$. When $G$ is even, $p(v)=0$ for every $v$ and screening never produces $\psi$.

So the SymTFT is the spin Chern--Simons theory with level matrix $G$. Its charges and braiding agree with the defect group and the $\eta$-pairing of \cref{sec:gilkey-main}: by \cref{prop:euler,prop:iso},
\[
 A_K\cong L^*/GL,\qquad
 \lambda_K([\ell],[\ell'])=\ell^{\mathsf T}G^{-1}\ell'\pmod1,
\]
where $[\ell]$ is the class of $\ell$ modulo $\ell\sim\ell+Gv$. This is a check: the pairing computed on the link agrees with the one computed on $X$. With the local fermion kept, the lines form the group
\begin{equation}
 \widehat A_{\mathrm f}
 =\frac{L^*\oplus\Z_2}{\langle(Gv,p(v)):v\in L\rangle},
 \label{eq:fermion-complete-group}
\end{equation}
with $\mathbf1=[0,0]$ and $\psi=[0,1]$. Their spins and braiding are
\begin{equation}
 \begin{aligned}
 \widehat q([\ell,\epsilon])
 &=\frac{1}{2}\ell^{\mathsf T}G^{-1}\ell+\frac{\epsilon}{2}\pmod1,\\
 \widehat\lambda([\ell,\epsilon],[\ell',\epsilon'])
 &=\ell^{\mathsf T}G^{-1}\ell'\pmod1.
 \end{aligned}
 \label{eq:fermion-complete-q}
\end{equation}
The fermion $\psi$ has spin $1/2$ and braids trivially with every line, and removing it gives back $A_K$. When $G$ is even, screening never produces $\psi$, and the spins of the charges are
\begin{equation}
 q_K([\ell])=q_E([\ell])
 =\frac{1}{2}\ell^{\mathsf T}G^{-1}\ell\pmod1.
 \label{eq:cap-discriminant}
\end{equation}
The derivation is in \cref{app:quad-proof}.

Each charge in $A_K$ is carried by two lines, with and without $\psi$, and their spins differ by $1/2$. To assign a spin to every charge we choose one of the two for each charge, a section in the sense of \cref{sec:spin-conventions}. When $G$ is even the natural choice is to attach $\psi$ to no line, which gives $q_E$. When $G$ is odd this choice is not consistent, because screening can produce $\psi$. A consistent choice is given by a vector $w\in L$ with
$Gw\equiv\operatorname{diag}G\pmod2$, called characteristic, which always exists (\cref{app:quad-char}). The rule is to attach $\psi$ to the charge $\ell$ when $\ell^{\mathsf T}w$ is odd:
\begin{equation}
 \begin{aligned}
 s_w([\ell])&=[\ell,\ell^{\mathsf T}w\bmod2],\\
 q_w([\ell])=\widehat q(s_w([\ell]))
 &=\frac{1}{2}\bigl(\ell^{\mathsf T}G^{-1}\ell-\ell^{\mathsf T}w\bigr)
 \pmod1.
 \end{aligned}
 \label{eq:characteristic-section}
\end{equation}
For another characteristic choice $w'=w+z$, one has $Gz=0\pmod2$ and
$q_{w'}-q_w=-\ell^{\mathsf T}z/2$. These differences are the order-two
characters of $A_K$. They describe all ways of binding a local fermion to the chosen lines, and they do not change the theory. For even $G$, $w=0$ recovers $q_E$.

A section splits the spin theory into the bosonic theory $(A_K,q_w)$ of the chosen lines and an invertible spin theory, as in \cref{sec:spin-conventions}. Write $\mathcal G(A,q)$ for the normalized Gauss sum on the left of \eqref{eq:gauss-sum}. For $q_w$ it is
\begin{equation}
 \mathcal G(A_K,q_w)
 =\exp\!\left[\frac{2\pi i}{8}
 \bigl(\operatorname{sig}G-w^{\mathsf T}Gw\bigr)\right],
 \label{eq:spin-gauss}
\end{equation}
where $\operatorname{sig}G$ is the signature of $G$. The full spin theory has chiral central charge
$\operatorname{sig}G$, and the invertible factor contributes $w^{\mathsf T}Gw$ modulo
eight \cite{BM05,GHP21,HsinShao20}:
\[
 c_{\rm bos}(w)=\operatorname{sig}G-w^{\mathsf T}Gw,\quad
 c_{\rm inv}(w)=w^{\mathsf T}Gw\pmod8, \quad c_{\rm bos} + c_{\rm inv} = \operatorname{sig}G \pmod8.
\]
The total central charge does not depend on the choice of section.

After choosing a section we write $q_K=q_w$. For
$\C^4/\Z_n$ with $n=2,4$ and weights $(1,1,1,1)$ the lattice is even, and we use $q_K=q_E$. The other choices are
\begin{equation}
 q'_K=q_K+\mu_Y,\qquad
 \mu_Y\in\operatorname{Hom}(A_K,\tfrac12\Z/\Z),
 \label{eq:qK-two-torsion}
\end{equation}
which attach $\psi$ to some of the lines. Which of the two lines a given wrapped brane is, with or without $\psi$, is fixed by input (iii). We call a line with this identification a marked source, and the resulting choice of $q_K$ the standard-source prescription. On closed backgrounds $N_4\times Y$ the choices \eqref{eq:qK-two-torsion} cannot be told apart, by the spin Wu formula (\cref{app:quad-closed}).

\label{sec:K-gauge-parameter-descent}
In the SymTFT the fields $\check a_i$ are summed over. The reason is the descent of the gauge parameter \cite[Secs.~3.2 and 4]{GEH24}, shown for cohomology in \cref{sec:coh-descent}: gauge transformations that do not vanish at the boundary are not redundancies, and their parameters become the fields of the SymTFT. For the even lattices of the $n=2,4$ CY$_4$ quotients, its bosonic charged factor is
\begin{equation}
 \boxed{\mathcal T_{K,\mathrm{bos}}^3(Y_7)
 =\CSfin(A_K,q_E),\qquad A_K=\Tor\eK^0(Y_7).}
 \label{eq:general-K-SymTFT}
\end{equation}

\subsection{Examples}
\label{sec:K-examples}

\subsubsection{ADE singularities}
\label{sec:ADE-example}
For the ADE links the answer is already known from ordinary cohomology. The defect
group is $D_\Gamma$, with the linking form of the Cartan matrix. The K-theory computation
is completely different. It uses the representation ring instead of the ALE intersection
form, and an $\eta$-invariant instead of an intersection number. The answers agree.

Recall the defect group is defined in terms of $K^0(S^3/\Gamma)$. The corresponding classes come from the representations of $\Gamma$.
\cref{sec:flat-bundles} built a bundle $E_\rho$ on $Y$ out of each one. The question is
whether these are all of them, and when two representations give the same class. For a finite subgroup $\Gamma\subset SU(2)$, the equivariant
K-theory long exact sequence together with the equivariant Bott--Thom isomorphism gives
\begin{equation}
R(\Gamma)\xrightarrow{\cdot e(V)}R(\Gamma)
\longrightarrow K^0(S^3/\Gamma)
\longrightarrow0,
\label{eq:ADE-rep-ring}
\end{equation}
where $V$ is the defining representation of $\Gamma$ on $\C^2$ and the K-theory Euler class is
\begin{equation}
e(V)=\lambda_{-1}(V^*)=1-V^*+\Lambda^2V^*=2-V.
\label{eq:ADE-Euler}
\end{equation}
The second map is that construction, $\rho\mapsto E_\rho$. Exactness says it is onto,
so every bundle on $S^3/\Gamma$ arises this way, and that the representations giving the
trivial class are exactly the multiples of $e(V)$. These do vanish on the sphere: at each
point of $S^3\subset\C^2$ the vector $x$ is a nonzero element of the $\C^2$ it sits in, so
$V$ has a nowhere-vanishing equivariant section there and its Euler class dies. Hence
\begin{equation}
K^0(S^3/\Gamma)\cong R(\Gamma)\big/e(V)R(\Gamma),
\label{eq:ADE-K-quotient}
\end{equation}
and the defect group is linear algebra in $R(\Gamma)$.
In the basis of irreducible representations, multiplication by $2-V$ is the affine ADE Cartan matrix, by McKay's correspondence \cite{McKay80,IN98}. After removing the free rank associated with the trivial representation, the torsion part of the reduced K-group is the cokernel of the finite Cartan matrix:
\begin{equation}
\Tor\eK^0(S^3/\Gamma)
\cong\coker C_\Gamma
\cong\Lambda_w/\Lambda_r=D_\Gamma.
\label{eq:ADE-K-group}
\end{equation}

For the cyclic case $\Gamma=\Z_N$, take weights $(1,-1)$. Let $t$ be the basic flat line bundle and define $u_k=t^k-1$. Equation \eqref{eq:Gilkey-lens} gives
\begin{equation}
\lambda_K(u_k,u_l)=
\frac{1}N\sum_{m=1}^{N-1}
\frac{(\zeta^{km}-1)(\zeta^{-lm}-1)}{(1-\zeta^{-m})(1-\zeta^{m})}
\pmod1.
\label{eq:S3-lens-pairing}
\end{equation}
The finite sum reduces to
\begin{equation}
\lambda_K(k,l)=-\frac{kl}{N}\pmod1.
\label{eq:AN-linking-K}
\end{equation}
For
$N=3$ and $k=l=1$ every summand equals $1$ and the sum is $(N-1)/N$. The sign is that
of the $SU(2)$-induced spin lift and the orientation built into \eqref{eq:Gilkey-general},
and is not a convention left open. It agrees with the RR-compatible comparator
$\lambda_H=-\lambda_Y$ of \cref{sec:coh-C4}, where $\tau$ acts as $-1$ on the single
degree-two layer. Relative to \eqref{eq:ADE-metric}, both the pairing and its compatible quadratic refinement are reversed. This is the linking form induced on the defect group by the inverse positive $A_{N-1}$ Cartan matrix. For the other ADE groups, the Gilkey pairing likewise agrees with the defect pairing.

The compatible Cartan refinement in this orientation is
\begin{equation}
q_K(\bar u)=\frac{1}{2}u^{\mathsf T}C_\Gamma^{-1}u\pmod1,
\qquad q_K(k)=\frac{k(N-k)}{2N}\quad(A_{N-1}).
\label{eq:ADE-Euler-q}
\end{equation}
Its polarization is $-kl/N$. The negative-intersection convention of \eqref{eq:ADE-metric} reverses both quantities: $(\lambda_\Gamma,q_\Gamma)=(-\lambda_K,-q_K)$. The higher-form lattice theory therefore has finite data $(D_\Gamma,\lambda_K,q_K)$ in the Gilkey orientation, consistently with the known $(2,0)$ refinement after the common orientation reversal. In particular,
\begin{equation}
\bigl(A_K(S^3/\Gamma),\lambda_K\bigr)
\cong\bigl(D_\Gamma,-\lambda_\Gamma\bigr).
\label{eq:ADE-K-equals-H}
\end{equation}
The AHSS has a single torsion layer in dimension three, so no extension between distinct torsion degrees is involved.

\subsubsection{$\C^4$ quotient singularities}
\label{sec:K-C4-examples}

Let
\[
Y_n=L^7(n;1,1,1,1),
\qquad W_{11}=N_4\times Y_n,
\qquad \partial N_4=M_3.
\]

Let $t$ be the flat complex line bundle on $Y_n$ corresponding to the basic character of $\Z_n$, and set $\eta=t-1$. Apply the same equivariant construction underlying \eqref{eq:ADE-K-quotient} to $\Z_n$ acting on
$\C^4$. The representation ring is
$R(\Z_n)=\Z[t]/(t^n-1)=\Z[\eta]/\bigl((1+\eta)^n-1\bigr)$, and the defining
representation $V=t^{\oplus4}$ has Euler class
$e(V)=\lambda_{-1}(V^*)=(1-t^{-1})^4=t^{-4}\eta^4$, which generates the same ideal
as $\eta^4$. Quotienting by it and passing to the augmentation ideal, the reduced K-ring of the seven-dimensional lens space has the presentation
\begin{equation}
\eK^0(Y_n)
\cong (\eta)\big/\bigl(\eta^4,(1+\eta)^n-1\bigr).
\label{eq:K-lens-presentation}
\end{equation}

Take $e_m=\eta^m$ for $m=1,2,3$, and equip them with the flat differential lifts $\check e_m$. The bulk field is
\begin{equation}
\check a=\sum_{m=1}^3\check\alpha_m\cdot\check e_m+
\check a_{\mathrm{free}}.
\label{eq:lens7-expansion}
\end{equation}
Since all $\check e_m$ are flat, the pushforward along $Y_n$ requires only
\begin{equation}
\lambda_K^{(n)}(v,w)=
\frac{1}n\sum_{m=1}^{n-1}
\frac{f_v(\zeta^{m})f_w(\zeta^{-m})}{(1-\zeta^{-m})^4}
\pmod1.
\label{eq:lens7-Gilkey}
\end{equation}

\textbf{The case $n = 2$.} Expanding $(1+\eta)^2-1$ and multiplying successively by $1,\eta,\eta^2$ gives
\begin{equation}
2\eta+\eta^2=0,
\qquad
2\eta^2+\eta^3=0,
\qquad
2\eta^3=0.
\label{eq:n2-relations}
\end{equation}
Hence
\[
\eta^2=-2\eta,
\qquad
\eta^3=4\eta,
\qquad
8\eta=0,
\]
and therefore
\begin{equation}
A_K^{(2)}=\Tor\eK^0(Y_2)\cong\Z_8.
\label{eq:AK2}
\end{equation}

Only $m=1$ contributes and $\zeta=-1$. Taking $v=w=\eta$ and $f_\eta(t)=t-1$ gives
\begin{equation}
\lambda_K^{(2)}(\eta,\eta)
=\frac{1}{2}\frac{(-2)(-2)}{2^4}
=\frac{1}{8}.
\label{eq:n2-lambda}
\end{equation}
Since $A_K^{(2)}$ is generated by $\eta$,
\[
\lambda_K^{(2)}(m\eta,m'\eta)=\frac{mm'}{8}\pmod1.
\]

The reduced Euler lattice is $G_2=(8)$. The quadratic pushforward and standard-source prescription of \cref{sec:K-quadratic-reduction} therefore give
\begin{equation}
q_K^{(2)}(m\eta)=\frac{m^2}{16}\pmod1,
\qquad m\in\Z_8.
\label{eq:qK2}
\end{equation}
The natural bosonic factor is therefore
\begin{equation}
\mathcal T_{K,\mathrm{bos}}^{3}(Y_2)
=\CSfin\left(\Z_8,q(m)=\frac{m^2}{16}\right).
\label{eq:SymTFT-K2}
\end{equation}
Its line operators contain an element of order $8$, and the topological spins have denominator $16$. The other section, $q_K^{(2)}(m\eta)+m/2$, attaches the local fermion to the odd lines and describes the same spin theory. The chiral central charge of the full spin theory is $\operatorname{sig}G_2=1$.

\textbf{The case $n = 4$.} The relations are
\begin{equation}
4\eta+6\eta^2+4\eta^3=0,
\qquad
4\eta^2+6\eta^3=0,
\qquad
4\eta^3=0.
\label{eq:n4-relations}
\end{equation}
In the basis $(\eta,\eta^2,\eta^3)$, the relation matrix is
\begin{equation}
R_4=
\begin{pmatrix}
4&6&4\\
0&4&6\\
0&0&4
\end{pmatrix}.
\label{eq:R4}
\end{equation}
Its Smith normal form is $\operatorname{diag}(2,2,16)$, so
\begin{equation}
A_K^{(4)}=\Tor\eK^0(Y_4)
\cong\Z_{16}\oplus\Z_2\oplus\Z_2.
\label{eq:AK4}
\end{equation}
The order $64$ equals that of $\Z_4^3$, but $\Z_{16}\oplus\Z_2\oplus\Z_2$ has a different fusion law.

Here $\zeta=i$ and the sectors are $m=1,2,3$. Term-by-term summation yields the matrix
\begin{equation}
\Lambda_K^{(4)}=
\begin{pmatrix}
-\frac{3}{16}&\frac{1}{8}&\frac{1}{4}\\[0.25em]
\frac{1}{8}&-\frac{1}{4}&0\\[0.25em]
\frac{1}{4}&0&0
\end{pmatrix},
\qquad
\lambda_K^{(4)}(v,v')=(a,b,c)\Lambda_K^{(4)}
\begin{pmatrix}a'\\b'\\c'\end{pmatrix}
\pmod1,
\label{eq:Lambda4}
\end{equation}
where $v=a\eta+b\eta^2+c\eta^3$. Appendix~\ref{app:arithmetic} gives the arithmetic in each twisted sector. The matrix is compatible with the relations \eqref{eq:n4-relations}, so it descends to \eqref{eq:AK4}.

The Euler form reduced by its regular radical is $G_4=\left(\begin{smallmatrix}2&-4&6\\-4&2&-4\\6&-4&2\end{smallmatrix}\right)$. Let $T$ be the integral change of basis from $(t-1,t^2-1,t^3-1)$ to $(\eta,\eta^2,\eta^3)$. Then
$T^{\mathsf T}G_4^{-1}T$ is the rational matrix \eqref{eq:Lambda4}. The quadratic pushforward therefore gives
\begin{equation}
q_K^{(4)}(a,b,c)
=-\frac{3a^2}{32}+\frac{ab}{8}+\frac{ac}{4}-\frac{b^2}{8}
\pmod1.
\label{eq:qK4}
\end{equation}
Descent requires two things. Shifting $v$ by a relation changes the refinement by
$\lambda_K^{(4)}(v,r)+q_K^{(4)}(r)$, so both terms must be integers, and bilinearity
reduces the first to the three basis classes.

Writing the relations as the rows $r_i$ of \eqref{eq:R4},
one checks directly that $\lambda_K^{(4)}(r_i,\eta^j)\in\Z$
and $q_K^{(4)}(r_i)\in\Z$. Hence \eqref{eq:qK4} takes the same value on all integer
triples representing a given class, so it is a function on $A_K^{(4)}$. The even Euler lattice and the standard Wilson representatives fix this
displayed refinement. Its natural bosonic factor is
\begin{equation}
\mathcal T_{K,\mathrm{bos}}^{3}(Y_4)
=\CSfin\left(\Z_{16}\oplus\Z_2\oplus\Z_2,q_K^{(4)}\right).
\label{eq:SymTFT-K4}
\end{equation}
As for $n=2$, the other sections attach the local fermion to some lines and describe the same spin theory, whose chiral central charge is $\operatorname{sig}G_4=-1$.
For the reduced refinement, the order-$16$ line has a spin with denominator $32$, a phase that cannot be reconstructed from three independent $C_2,C_4,C_6$ torsion backgrounds.

These values of $q_K$ are minus half the exact real-valued $\eta$-invariants of the round link \cite[Appendix~D.2]{HTY22}, as shown in \cref{app:spectral-check}. This is not an independent computation, since the exact values are themselves fixed by the cone, but it expresses the spins through data of the link alone.

\textbf{Non-Abelian example: $\boldsymbol{Q_8}$ quotient} \ \ The cyclic examples all have even lattices. To see the local fermion of \cref{sec:K-quadratic-reduction} we need an odd one, and the simplest comes from the quaternion group. Let $S$ be the two-dimensional irreducible representation of $Q_8\subset SU(2)$, and let $Q_8$ act on $V=S\oplus S$, with image in $SU(4)$. Every nonidentity element acts on $S$ with eigenvalues $(-1,-1)$ or $(i,-i)$, so the action on $S^7$ is free. The irreducible representations are $1$, the three non-trivial characters $\chi_1,\chi_2,\chi_3$, and $S$, with
\[
 S\otimes S=1+\chi_1+\chi_2+\chi_3,\qquad \chi_a\otimes S=S .
\]

By \eqref{eq:cap-indices}, $E_{ij}$ is the multiplicity of $\rho_i$ in $\rho_j\otimes e$, where $e=\sum_p(-1)^p\Lambda^pV^*$. Here
\[
 e=(2-S)^2=5\cdot1+\chi_1+\chi_2+\chi_3-4S ,
\]
and multiplying $e$ by each irreducible representation gives, in the basis $(1,\chi_1,\chi_2,\chi_3,S)$,
\begin{equation}
 E_{Q_8}=\begin{pmatrix}
 5&1&1&1&-4\\
 1&5&1&1&-4\\
 1&1&5&1&-4\\
 1&1&1&5&-4\\
 -4&-4&-4&-4&8
 \end{pmatrix},\qquad
 \ker E_{Q_8}=\Z(1,1,1,1,2).
 \label{eq:q8-euler}
\end{equation}
The kernel is the regular representation. Deleting the trivial node gives the integral form and its inverse
\begin{equation}
 G_{Q_8}=\begin{pmatrix}
 5&1&1&-4\\1&5&1&-4\\1&1&5&-4\\-4&-4&-4&8
 \end{pmatrix},\qquad
 G_{Q_8}^{-1}=\begin{pmatrix}
 \frac{1}{2}&\frac{1}{4}&\frac{1}{4}&\frac{1}{2}\\
 \frac{1}{4}&\frac{1}{2}&\frac{1}{4}&\frac{1}{2}\\
 \frac{1}{4}&\frac{1}{4}&\frac{1}{2}&\frac{1}{2}\\
 \frac{1}{2}&\frac{1}{2}&\frac{1}{2}&\frac{7}{8}
 \end{pmatrix}.
 \label{eq:q8-inverse}
\end{equation}
The diagonal entries $5$ are odd, so the lattice is odd. Its determinant is $128$, its signature is $4$, and its Smith form is
$\mathrm{diag}(1,4,4,8)$. Thus
\begin{equation}
 A_{Q_8}=\Tor K^0(S^7/Q_8)
   \cong\Z_4\oplus\Z_4\oplus\Z_8,\qquad
 \lambda_{Q_8}([\ell],[\ell'])
   =\ell^{\top}G_{Q_8}^{-1}\ell'\bmod\Z.
 \label{eq:q8-discriminant}
\end{equation}
As a check, Gilkey's formula \eqref{eq:Gilkey-general} gives the same pairing. The Euler character $\det_V(1-g^{-1})$ is $16$ at $-1$ and $4$ at the six elements of order four. For example, $\chi_1-1$ is $-2$ on four of these six elements and zero elsewhere, giving self-pairing $1/2$, and $S-2$ is $-4$ at $-1$ and $-2$ at the other six, giving $\tfrac18(1+6)=7/8$. These are entries of $G_{Q_8}^{-1}$.

Because the lattice is odd, some fractional branes are fermions. Their parity is
\begin{equation}
 p(v)=v^{\top}G_{Q_8}v\bmod2=v_1+v_2+v_3\bmod2.
 \label{eq:q8-parity}
\end{equation}
The screened charge $G_{Q_8}v$ is a local fermion when $p(v)=1$.
Keeping this fermion, as in \eqref{eq:fermion-complete-group}, the lines form
\begin{equation}
 \widehat A_{Q_8}
 =\Z^4/G_{Q_8}L_{\mathrm{even}}
 \cong\Z_2\oplus\Z_4\oplus\Z_4\oplus\Z_8,
 \qquad
 L_{\mathrm{even}}=\{v\in\Z^4:v_1+v_2+v_3\equiv0\pmod2\}.
 \label{eq:q8-fermi-group}
\end{equation}
For example, a basis of $L_{\mathrm{even}}$ consists of
$(1,-1,0,0)$, $(0,1,-1,0)$, $(0,0,2,0)$ and $(0,0,0,1)$;
the Smith form of $G_{Q_8}$ times this basis matrix is
$\mathrm{diag}(2,4,4,8)$. In this presentation the transparent fermion is
\[
 \psi=[G_{Q_8}\boldsymbol e_1]=[(5,1,1,-4)],\qquad
 \widehat q(\psi)=\frac{5}{2}=\frac{1}{2}\bmod\Z,\qquad
 \widehat\lambda(\psi,[\ell])=\ell_1=0\bmod\Z.
\]
Here $\boldsymbol e_i$ denotes the $i$th coordinate vector. The
$256$ lines include the local fermion. Their quotient by
$\langle\psi\rangle$ has the $128$ K-theory charges of
\eqref{eq:q8-discriminant}.

To give each charge a spin, choose the
characteristic section \eqref{eq:characteristic-section}. Its condition is
\[
 w_1+w_2+w_3\equiv1\pmod2,\qquad w_4\in\Z/2\Z.
\]
There are eight sections modulo two. Taking $w=\boldsymbol e_1$ gives
$q_w(\boldsymbol e_1)=-1/4$,
$q_w(\boldsymbol e_2)=q_w(\boldsymbol e_3)=1/4$, and
$q_w(\boldsymbol e_4)=7/16$. The classes
$\boldsymbol e_1,\boldsymbol e_2,\boldsymbol e_4$ are independent
of orders $4,4,8$ and generate $A_{Q_8}$; in their coordinates,
\begin{equation}
 q_w(x,y,z)=-\frac{x^2}{4}+\frac{y^2}{4}
       +\frac{7z^2}{16}+\frac{xy}{4}+\frac{(x+y)z}{2}
       \bmod\Z,
 \quad (x,y,z)\in\Z_4\oplus\Z_4\oplus\Z_8.
 \label{eq:q8-section-q}
\end{equation}
All eight characteristic choices satisfy
$w^{\top}G_{Q_8}w\equiv5\pmod8$. Equation~\eqref{eq:spin-gauss}
therefore gives
\begin{equation}
 |A_{Q_8}|^{-1/2}\sum_{a\in A_{Q_8}}e^{2\pi i q_w(a)}
       =e^{-\pi i/4}.
 \label{eq:q8-gauss}
\end{equation}
The bosonic theory selected by a section has $c_-=-1\bmod8$, whereas
the lattice spin Chern--Simons theory has
$c_-=\mathrm{sig}(G_{Q_8})=4$. The invertible spin factor contributes $5\bmod8$, restoring the same total.

\subsection{Comparing K-theory analysis with cohomology analysis}
\label{sec:K-comparison}

\subsubsection{AHSS extensions and defect fusion}
Ordinary cohomology gives the associated graded group of the complex K-theory Atiyah--Hirzebruch spectral sequence: the layers of a filtration of the K-group, taken separately, with the gluing between them forgotten. For the seven-dimensional links $Y_n=L^7(n;1,1,1,1)$ the filtration is
\begin{equation}
0\subset F^6\subset F^4\subset F^2=
\Tor\eK^0(Y_n),
\qquad
\mbox{}\mbox{$F^{2j}/F^{2j+2}\cong H^{2j}(Y_n;\Z)_{\mathrm{tor}}$},
\label{eq:AHSS-filtration}
\end{equation}
so that
\[
\operatorname{gr}\Tor\eK^0(Y_n)
\cong H^2_{\mathrm{tor}}\oplus H^4_{\mathrm{tor}}\oplus H^6_{\mathrm{tor}}
\cong\Z_n^3.
\]
In the examples considered here the AHSS differentials do not change the group order. The difference is entirely in how the layers are glued. For $n=2$, three $\Z_2$ layers assemble into $\Z_8$. For $n=4$, three $\Z_4$ layers assemble into $\Z_{16}\oplus\Z_2\oplus\Z_2$.

Most such gluings are forbidden. At an odd prime $p$, Adams operations split $p$-local complex K-theory into $p-1$ summands, each periodic in degree with period $2(p-1)$ \cite{Adams69}. Torsion classes whose degrees differ by something other than a multiple of $2(p-1)$ lie in different summands, so they cannot extend each other. At $p=2$ there is no such splitting. This only says which extensions are possible. Whether one actually occurs must be computed.
\begin{enumerate}
\item[(i)] \emph{Complex dimension two.} For the ADE link
$Y=S^3/\Gamma$, the only torsion layer relevant to $K^0$ is
$H^2(Y;\Z)_{\mathrm{tor}}$. There is no second layer with which to form
an extension. The quiver cokernel, the K-theory torsion group and this
cohomology group therefore agree.

\item[(ii)] \emph{Complex dimension three.} For free actions on $S^5$ that admit a spin lift, $|\Gamma|$ is odd, and the Adams splitting separates the two torsion layers $H^2_{\rm tor}$ and $H^4_{\rm tor}$. The K-theory and cohomology groups then agree, which explains the cohomological identification in \cite[footnote~15]{BCHH24}.

\item[(iii)] \emph{Complex dimension four.} The torsion layers sit in degrees $2$, $4$
and $6$. Primes $p\ge5$ cannot connect them, $p=3$ can connect degrees $2$ and $6$, and $p=2$ can connect all three. So for $\Z_n$ there are no extensions when $\gcd(n,6)=1$.
\end{enumerate}

The bilinear pairing is compatible with the filtration, and its leading associated-graded terms reproduce the RR-compatible degree-split pairing defined in \cref{sec:coh-C4}. For example, the pairing of $\eta$ with $\eta^3$ projects to the pairing of $x$ with $x^3$, while the self-pairing of $\eta^2$ projects to the middle $H^4_{\mathrm{tor}}$ layer. A quadratic refinement contains additional information. Lower-filtration representatives can pair with higher-filtration representatives, and the value of $q$ on a quotient layer depends on how that layer is embedded in the full extension. For $n=4$, the induced value on the middle layer agrees with the degree-split choice. For $n=2$, the K-theory class $\eta^2=-2\eta$ has
\[
q_K^{(2)}(\eta^2)=\frac{1}{4},
\]
whereas the degree-split cohomology theory assigns
\[
q_H^{(2)}(0,1,0)=-\frac{1}{4}.
\]
The two values have the same polarization on the middle $\Z_2$ layer, because $1/4$ and $-1/4$ differ by a linear refinement there, but they give different topological spins, $e^{2\pi i/4}=i$ against $e^{-2\pi i/4}=-i$.

Physically, one torsion cycle can be wrapped by branes of several different dimensions, and a bound state of two branes of one kind carries the same charge as a brane of another kind. So $A_K^{(2)}=\Z_8$ is not three independent $\Z_2$ symmetries. It is a single cyclic symmetry whose generator has order eight. The instability of a brane wrapping a torsion cycle, and the identification of the
Atiyah--Hirzebruch differentials with D-brane instanton effects, is the older half of this
story \cite{MMS01}.

\subsubsection{Quadratic refinements and framing anomalies}
\label{sec:central-charge-comparison}
The reduction gives a spin theory, so the physically meaningful central charge is that of the full theory, $\operatorname{sig}G$. It is $+1$ at $n=2$ and $-1$ at $n=4$, whichever section is chosen. The Gauss phases below belong to bosonic factors and can depend on the section. For a nondegenerate finite quadratic
group $(A,q)$, the Gauss--Milgram sum \eqref{eq:gauss-sum} determines the
chiral central charge of the corresponding \emph{bosonic factor} modulo
eight.

The degree-split quadratic function factorizes as
\[
q_H^{(n)}(a,b,c)=\frac{ac}{n}+q_{\mathrm{mid}}^{(n)}(b),
\qquad
q_{\mathrm{mid}}^{(n)}(b)=-\frac{b^2}{2n}.
\]
The $(a,c)$ sector is hyperbolic and has normalized Gauss sum one:
\[
\frac{1}n\sum_{a,c\in\Z_n}e^{2\pi iac/n}=1.
\]
Hence the central charge of this cohomological bosonic factor is entirely
determined by the middle layer. Direct evaluation gives
\[
\mathcal G(A_H^{(2)},q_H^{(2)})
=\frac{1-i}{\sqrt2}=e^{-\pi i/4},
\qquad
\mathcal G(A_H^{(4)},q_H^{(4)})=e^{-\pi i/4},
\]
so $c_{-,H}=-1\pmod8$ in both cases.

For $n=2$, the unified K-theory charge group and the displayed quadratic
function give
\[
\mathcal G(A_K^{(2)},q_K^{(2)})
=\frac{1}{\sqrt8}\sum_{m=0}^{7}e^{2\pi i m^2/16}
=e^{\pi i/4},
\]
so $c_{-,K}=+1\pmod8$ for this bosonic factor. For the two displayed
refinements, the ratio of the K-theory and cohomology Gauss sums is
$i=e^{2\pi i(2)/8}$, a shift by two units. For $n=4$, the displayed K-theory
quadratic function restricts to the same middle-layer value $-1/8$ and
its Gauss sum is $e^{-\pi i/4}$. The degree-split cohomology group has
exponent four, whereas its K-theory extension has an order-sixteen
line.

For the $SU(4)$-induced spin lift and the displayed refinements, the
comparison is therefore
\begin{center}
\begin{tabular}{l|cc}
\toprule
Bosonic factor&$n=2$&$n=4$\\
\midrule
$c_{-,H}$, displayed $q_H$&$-1$&$-1$\\
$c_{-,K}$, displayed $q_K$&$+1$&$-1$\\
\bottomrule
\end{tabular}
\end{center}
All entries are modulo eight. The K-theory row is the choice made by the branes, the standard-source convention of \cref{sec:K-quadratic-reduction}. For even $G$ this choice has no invertible factor, so its central charge equals $\operatorname{sig}G$, the central charge of the full spin theory. At $n=2$ every other section gives the same value. At $n=4$ the others give $3$ or $5$, which describe the same spin theory with the local fermion attached to different lines. The cohomology row is one of several refinements of the degree-split pairing, and at $n=2$ another choice gives $+1$ (\cref{app:refinement-enumeration}). What distinguishes K-theory from cohomology at $n=2$ independently of these choices is the group, $\Z_8$ against $\Z_2^3$, and the spins with denominator $16$. Changing the internal spin structure is different from attaching a fermion, since it can change the pairing itself.

\subsubsection{Topological boundary conditions and absolute completions}
\label{sec:polarizations}

A topological boundary of the SymTFT turns the relative two-dimensional theory into an absolute one. The tests are those of \cref{sec:relative-boundaries}: a subgroup $L=L^\perp$ of the charges, with $q|_L=0$ for a bosonic boundary and $q|_L\in\{0,\tfrac12\}$ for a spin boundary. In our examples the answer is as follows. None of them has a bosonic topological boundary. For $\C^4/\Z_2$ and $\C^4/Q_8$ the charge groups have orders $8$ and $128$, which are not squares, so no subgroup with $L=L^\perp$ exists, in K-theory or in cohomology. For $\C^4/\Z_4$ the order $64$ allows such a subgroup, but every refinement at these pairings has odd central charge (\cref{app:refinement-enumeration}), while a bosonic boundary needs $c_-\equiv0\pmod8$. A spin boundary does exist for $\C^4/\Z_4$, in both descriptions.

On a spin boundary a charge $a$ with $q(a)=1/2$ ends together with the local fermion, as the line $a\psi$. With a section $s$, the lines that end are
\begin{equation}
 \widehat L=\{\,s(a)\psi^{2q(a)}:a\in L\,\},
 \qquad q=\widehat q\circ s.
 \label{eq:spin-boundary-lift}
\end{equation}
Since $\lambda|_L=0$, the restriction of $q$ to $L$ is additive, so these lines close under fusion. They have trivial spin and braid trivially with each other. What remains after condensing them is the local lines $\{1,\psi\}$, together with the invertible factor of \cref{sec:spin-conventions}.

For $n=4$, in cohomology the subgroup
$L_H=2\Z_4^3$ has order eight and $L_H=L_H^\perp$. In the
orthogonal K-theory generators $b_1,b_2,b_3$ of \cref{app:spectral-check},
\[
 L_K=\langle4b_1,\,b_2+b_3\rangle\cong\Z_4\oplus\Z_2,
 \qquad |L_K|=8,
 \qquad L_K=L_K^\perp.
\]
For the displayed refinement,
$q_K(4b_1)=q_K(b_2+b_3)=1/2$, and all values on either $L_H$ or $L_K$
lie in $\{0,1/2\}$, so both give spin boundaries. This is not the same as choosing another section in which $q|_L=0$: every order-two character of $A_K$ vanishes on $4b_1$, although $q_K(4b_1)=1/2$. Subgroups with $q|_H=0$ that are smaller than Lagrangian give partial condensations, listed in \cref{app:refinement-enumeration}.

For the six-dimensional $(2,0)$ theories the same test applies to the seven-dimensional Wu Chern--Simons theory. There K-theory and cohomology give the same defect group $D_\Gamma$ and pairing, and an absolute completion that depends only on the ADE data is a subgroup $L\subset D_\Gamma$ with $L=L^\perp$.

These tests concern the finite theories computed here. To determine absolute
completions of the full orbifold theory, they must be combined with the contributions of fermions and localized degrees of freedom.

\section{Comparison with the probe-quiver method}
\label{sec:quiver}

The finite RR charge group at an orbifold singularity can also be extracted from the graded fractional-brane spectrum of a probe. We develop that method, following \cite{DHMMZ22,BCHH24,BCHH25}, and identify its integral Euler presentation with the K-theory of the link. We also prove that the discriminant form of the integral Euler lattice is isometric to the $\eta$-pairing $\lambda_K$ of \cref{sec:gilkey-main}. Under the physical inputs of \cref{ass:RR-reduction}, the same integral
lattice determines the reduced spin action of
\cref{sec:K-quadratic-reduction}.

\subsection{The quiver method}
\label{sec:5.1}

Let a finite group $\Gamma$ act linearly on $V=\C^k$. A probe brane at the origin
carries one gauge node for each irreducible representation $\rho_i$ of $\Gamma$
\cite{DM96}. This construction is due to Douglas and Moore. For $\C^2/\Gamma$ the resulting quiver is the affine Dynkin diagram of $\Gamma$. Node $i$ is a stack of $N_i$ fractional branes, with gauge group $U(N_i)$.

The probe theory is not the theory engineered by the singularity. The probe breaks half of its supersymmetry: $16\to8$ in six dimensions, $8\to4$ in four and $4\to2$ in two. We use the quiver only for the brane charges at the singularity and their screening. These are properties of the background and do not depend on the probe's supersymmetry.

Before the projection, the branes on $\C^k$ carry fields that are matrices in the
Chan--Paton indices. The group $\Gamma$ acts on such a field in two ways. It rotates the
transverse space, and it acts on the Chan--Paton indices through
$\bigoplus_i\rho_i\otimes\C^{N_i}$. The projection keeps the invariant part.

Take a field whose transverse index is in a representation $\mathcal R$ of $\Gamma$.
The Chan--Paton indices split it into blocks, one for each pair of nodes. The block from
node $i$ to node $j$ keeps $A^{\mathcal R}_{ij}$ invariant components, where
\[
\mathcal R\otimes\rho_j=\bigoplus_i A^{\mathcal R}_{ij}\,\rho_i.
\]
Each invariant component is one field of the quiver theory, an $N_j\times N_i$ matrix
drawn as an arrow from node $i$ to node $j$. So $A^{\mathcal R}_{ij}$ is a number. It
counts the arrows. For $\C^4/\Z_2$, the chiral multiplets give four arrows each way
between the two nodes.

The matrix $A^{\mathcal R}$ is multiplication by $\mathcal R$ on the
representation ring $R(\Gamma)$, in the basis of irreducibles. The conjugate
representation gives the transpose.

The defect group is the torsion of the cokernel of the quiver pairing. This goes back to \cite{CC19}, and was derived from the RR fluxes at infinity for Argyres--Douglas theories in \cite{DGEH20}, which also explains its relation to the K-theory of the boundary \cite[Sec.~2.3]{DGEH20}. For orbifolds of $\C^3$ the pairing is $K$, the antisymmetrized fermionic adjacency matrix \cite{BCHH24,BCHH25}. We implement this boundary-charge interpretation in the equivariant disk--sphere model below.

In complex dimension four the probe is a D1-brane and the worldvolume theory is a 2d $(0,2)$ quiver \cite{FLS16}. Its chiral multiplets come from degree-one Ext groups, its physical Fermis from the self-dual degree-two sector, and its gauginos are left-moving. Fermi fields and their Serre-dual descriptions are counted once in the physical spectrum \cite{CGS18}. Let $A^{(k)}$ be the matrix of multiplication by $\Lambda^kV^{*}$:
\begin{equation}
  \Lambda^kV^{*}\otimes\rho_j=\sum_i A^{(k)}_{ij}\rho_i.
\end{equation}
The complete graded index, including the degree-zero and degree-four terms, is the integer Euler operator
\begin{equation}
  M=2I-A^{(1)}-(A^{(1)})^{\top}+A^{(2)}=\sum_{k=0}^{4}(-1)^kA^{(k)},\qquad M^{\top}=M,
  \label{eq:Msym}
\end{equation}
using $\det V=1$. This is the Euler matrix $E$ of \eqref{eq:cap-indices}; we call it the Euler operator when we view it as a map on $R(\Gamma)$.

The three graded quivers below make the integral charge map
visible. We write $C=A^{(1)}$ and $F=A^{(2)}$ for the
degree-one and degree-two adjacency matrices. In the displayed
arrow convention, an arrow $i\to j$ contributes to $C_{ij}$.
A dashed edge of weight $f$ between distinct nodes contributes
$F_{ij}=F_{ji}=f$, whereas a dashed loop of weight $f$ contributes
$F_{ii}=f$. Serre duality determines degree three from degree one;
degrees zero and four each give the identity. Thus every figure
determines the complete Euler operator
\[
 M=2I-C-C^{\mathsf T}+F.
\]

The same operator organizes the non-Abelian anomaly-cancellation condition $M\mathbf N=0$, where $\mathbf N=(N_i)$ is the vector of ranks. It is satisfied by the regular dimension vector $\mathbf N=r$, with $r_i=\dim\rho_i$. For a cyclic orbifold with all $N_i=1$, normalize fundamental charges to one and let $q_i$ denote the charge under node $i$. Directly summing the physical fermions gives the Abelian gauge-anomaly coefficient
\begin{equation}
  k_{ij}=\sum_{\rm right}q_iq_j-\sum_{\rm left}q_iq_j=M_{ij},
  \label{eq:quiver-anomaly-euler}
\end{equation}
 This coefficient measures the response of the fermion determinant to a gauge transformation. When it is nonzero, gauging the node symmetries requires an anomaly-cancelling sector. Section~\ref{sec:quiver-flux-screening} first constructs such a completion by three-dimensional Chern--Simons inflow and then explains its Green--Schwarz realization in the probe construction.

\subsection{Defect group via quiver}
\label{sec:quiver-defect-group}
We recover the defect group from the integral quiver charge map.

\subsubsection{The Euler operator is the K-theory Euler class}
\label{sec:5.2}

Both constructions use multiplication by a single class in the representation ring, up to an invertible factor in dimension three. In dimension four, \eqref{eq:Msym} writes $M$ as an alternating sum of the matrices $A^{(k)}$. Each $A^{(k)}$ is multiplication by the class $\Lambda^kV^{*}$ of the $k$-th exterior power of the dual representation $V^{*}$. So $M$ is multiplication on $R(\Gamma)$ by
\begin{equation}
  e=\lambda_{-1}(V^{*})=\sum_{k=0}^{4}(-1)^k\Lambda^kV^{*},
  \label{eq:euler}
\end{equation}
where $\lambda_{-1}$ denotes this alternating sum of exterior powers. The class $e$ is the K-theory Euler class of $V$. Its character at $g\in\Gamma$ is $\det_V(1-g^{-1})$, which vanishes only when $g$ fixes a nonzero vector of $V$.

In complex dimension three the same holds up to an invertible factor. The Dirac pairing $K$ is multiplication by $u\cdot\lambda_{-1}(W^{*})$, with $W=\C^3$ and $u$ a one-dimensional representation, which does not change the cokernel.

\subsubsection{K-theory from quiver}
\label{sec:5.3}

\begin{proposition}[The quiver computes equivariant K-theory]\label{prop:euler}
Let $\Gamma\subset U(k)$ be finite and act linearly on $V=\C^k$ and let $M$ be multiplication by $\lambda_{-1}(V^{*})$ on the representation ring $R=R(\Gamma)$. Then
\begin{equation}
  \coker M\cong K^0_\Gamma\big(S(V)\big),\qquad \ker M\cong K^1_\Gamma\big(S(V)\big),
  \label{eq:cokerK}
\end{equation}
where $S(V)=S^{2k-1}$. If $\Gamma$ acts freely on $S(V)$, then $K^0_\Gamma(S(V))=K^0(Y)$ for $Y=S(V)/\Gamma$\footnote{\label{rem:fixed}Freeness is used only to pass from $K^0_\Gamma(S(V))$ to $K^0(Y)$. For a non-free action the Euler presentation still computes $K^0_\Gamma(S(V))$, whose complexified character decomposition contains the fixed-point sectors \cite{AS89}. Singular cohomology of the coarse quotient omits these sectors; the orbifold refinement of \cite{BCHH25} retains their contribution. We checked that $R/(e)$ reproduces the quiver results of \cite{BCHH25} for $\Z_3(1,1,1,0)$, $\Z_5(1,1,1,-3)$, $\Z_6(1,0,1,4)$ and $\Z_9(5,7,1,5)$ in their spinor-weight notation, torsion and free parts alike; the last two are non-supersymmetric with fixed points.}, the free part of $\coker M$ is $\Z$, and $A_M:=\Tor\coker M\cong\Tor\widetilde K^0(Y)=:A_K$.
\end{proposition}

\begin{proof}
Let $D(V)$ and $S(V)$ be the unit disk and unit sphere of $V$. The pair $(D(V),S(V))$ and the equivariant Thom isomorphism $K^{*}_\Gamma(D(V),S(V))\cong K^{*}_\Gamma(\mathrm{pt})$ give the exact sequence \cite{Segal68}
\begin{equation}
  0=K^1_\Gamma(\mathrm{pt})\to K^1_\Gamma(S(V))\to R\xrightarrow{\ \times e\ }R\to K^0_\Gamma(S(V))\to K^1_\Gamma(\mathrm{pt})=0,
  \label{eq:thom}
\end{equation}
the middle map being multiplication by the Euler class because the Thom class restricted to the zero section is the Koszul complex of $V$. This proves \eqref{eq:cokerK}. For a free action $K^{*}_\Gamma(S(V))=K^{*}(Y)$ and $K^0(Y)\otimes\Q=H^{\mathrm{even}}(Y;\Q)=\Q$. Moreover, $\chi_e$ vanishes only at the identity, so $\ker M_{\Q}=\Q r$, where $r$ is the regular representation. Since $r$ has coefficient one on the trivial representation, $\ker M=\Z r$. For $I=\ker(\dim:R\to\Z)$, the finite group $I/MR$ is $A_K$.
\end{proof}

Equation \eqref{eq:thom} realizes the boundary-charge interpretation of \cite{BCHH24} in equivariant K-theory of the disk and its boundary. The $K^1$ term and the kernel $\Z r$ must be kept. The source lattice is $L=R/\Z r$, whose dual under the character pairing is $L^*=I$, not $I$ used again as the source (for $\Gamma=\Z_2$, $M(t)=8(t-1)$ but $M(t-1)=16(t-1)$, so restricting the source to $I$ would give $\Z_{16}$ instead of $\Z_8$). The target copy of $R$ restricts representation bundles to the associated flat bundles on the link; a brane supported at the origin is not itself restricted to the boundary.




\subsection{Screening by Euler matrix}
\label{sec:quiver-flux-screening}
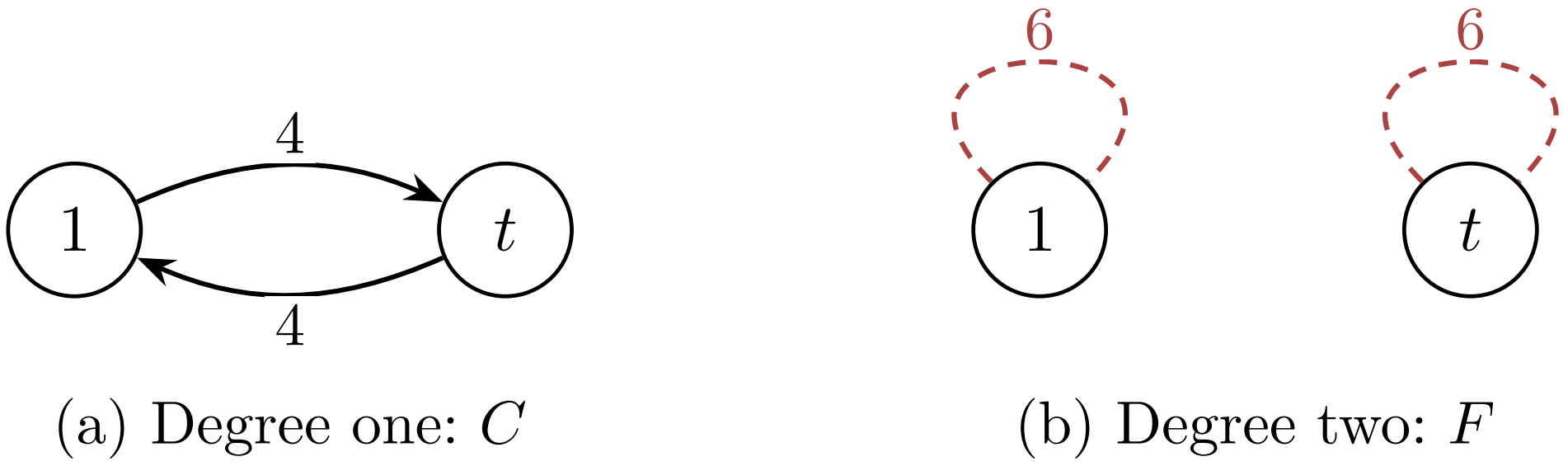
\begin{figure}[tbp]
\centering
\resizebox{.88\linewidth}{!}{%
\begin{tikzpicture}[x=1cm,y=1cm]
  \path[use as bounding box] (-2.1,-1.4) rectangle (7.7,1.7);
  \begin{scope}
    \node[qnode] (a) at (-1.25,0) {$1$};
    \node[qnode] (b) at (1.25,0) {$t$};
    \draw[qchiral] (a) to[bend left=24] node[qlabel,above] {$4$} (b);
    \draw[qchiral] (b) to[bend left=24] node[qlabel,below] {$4$} (a);
    \node[qpanel] at (0,-1.15) {(a) Degree one: $C$};
  \end{scope}
  \begin{scope}[xshift=5.6cm]
    \node[qnode] (c) at (-1.25,0) {$1$};
    \node[qnode] (d) at (1.25,0) {$t$};
    \draw[qmiddle] (c) to[out=135,in=45,looseness=6.0]
      node[qlabel,above,text=quiverfermi] {$6$} (c);
    \draw[qmiddle] (d) to[out=135,in=45,looseness=6.0]
      node[qlabel,above,text=quiverfermi] {$6$} (d);
    \node[qpanel] at (0,-1.15) {(b) Degree two: $F$};
  \end{scope}
\end{tikzpicture}
}
\caption{The graded McKay quiver of $\C^4/\Z_2$, with $V=t^{\oplus4}$ and
$t^2=1$. Solid directed edges encode $C=A^{(1)}$; a label $4$
denotes four chiral arrows. Dashed red loops encode the full
degree-two multiplicity $F=A^{(2)}$, so each loop has weight $6$.
The two panels show the same two nodes. In the physical $(0,2)$
quiver this degree-two sector admits three complex adjoint Fermi
multiplets per node, as in \cite[Fig.~1]{CGS18}; the displayed
weight $6$ includes their Serre-dual descriptions. The omitted
degrees three, zero and four contribute $-C^{\mathsf T}$ and $2I$
to the Euler matrix.}
\label{fig:quiver-z2}
\end{figure}

The Euler matrix has a direct meaning in the two-dimensional quiver theory. Inserting a flux $m$ moves charge through the zero modes of the charged fermions. The total charge transferred is $Em$, where $E$ is the gauge-anomaly matrix, which for balanced rank-one quivers is the Euler matrix $M$. In the three-dimensional Chern--Simons completion that cancels this anomaly, a monopole of flux $m$ must have Wilson lines of total charge $Em$ ending on it. The charges of bulk lines are therefore defined modulo $Em$, and the group of unscreened charges is $\Tor\coker E$. The same zero modes carry fermion parity $m^{\mathsf T}Em$ modulo two, so a screened charge is the local fermion $\psi$ when this number is odd. For $\C^4/\Z_2$, shown in \cref{fig:quiver-z2}, a unit flux absorbs eight units of charge, which gives $\Z_8$. The derivation is in \cref{app:screening}.

\subsection{Pairing and quadratic refinement via quiver}
\label{sec:quiver-pairing-refinement}
The defect group determines fusion but does not yet determine braiding or
framing phases.

\subsubsection{The quiver also reproduces the pairing}
\label{sec:5.5}

\begin{proposition}[Agreement of finite bilinear data]\label{prop:iso}
Assume $\Gamma\subset SU(4)$ acts freely on $S^7$. For $x,y\in I$ choose $z\in R\otimes\Q$ with $Mz=x$ and set $\lambda_M([x],[y])=\langle z,y\rangle_R\bmod\Z$, where $\langle x,y\rangle_R=\dim\operatorname{Hom}_\Gamma(x,y)$ is the character pairing. This is a well-defined, symmetric, nondegenerate pairing on $A_M$, and under Proposition~\ref{prop:euler}
\begin{equation}
  (A_M,\lambda_M)\cong(A_K,\lambda_K),
  \label{eq:iso}
\end{equation}
with $\lambda_K$ the pairing \eqref{eq:Gilkey-general}.
\end{proposition}

\begin{proof}
The regular ambiguity in $z$ pairs trivially with $I$. Changing either representative by an element of $MR$ changes the result by an integer, since $M$ is self-adjoint. The induced integral form $G:L\to L^*=I$ is nondegenerate over $\Q$; hence its discriminant pairing is nondegenerate. Character orthogonality gives
\begin{equation}
  \langle z,y\rangle_R=\frac{1}{|\Gamma|}\sum_{g\in\Gamma}\chi_z(g)\chi_y(g^{-1})
  =\frac{1}{|\Gamma|}\sum_{g\neq1}\frac{\chi_x(g)\chi_y(g^{-1})}{\det_V(1-g^{-1})},
  \label{eq:charorth}
\end{equation}
the identity term vanishing because $\dim y=0$ and $ez=x$ giving the others. The right-hand side is the Gilkey--Donnelly formula for $\bar\eta(D_Y\otimes E_{xy^{*}})\bmod\Z$, with $E_{xy^{*}}$ the flat bundle on $Y$ associated with $x\otimes y^{*}$, \eqref{eq:Gilkey-general} \cite{Gil76}.
\end{proof}

In practice one deletes the row and column of the trivial representation $\rho_0$ from $M$ to get a matrix $G$ on $L$, with dual target basis $\rho_i-(\dim\rho_i)\rho_0$ in $I$. Then $A_M\cong\Z^{s}/G\Z^{s}$ and $\lambda_M([u],[v])=u^{\top}G^{-1}v\bmod\Z$.

\subsubsection{Examples}
\label{sec:5.6}

For $\Gamma=\Z_n$ with weights $a_\mu$, $\sum_\mu a_\mu\equiv0$, one has $M=\prod_{\mu=1}^{4}(1-P^{a_\mu})$ with $P$ multiplication by $t$ on $\Z[t]/(t^n-1)$. Taking the complete graded index of the $(0,2)$ quiver gives the same matrix. For free actions:
\begin{center}
\begin{tabular}{llll}
\toprule
$n$ & weights & $\Tor\coker M$ (quiver) $=A_K$ & $\bigoplus_{j=1}^{3}H^{2j}_{\rm tor}(Y;\Z)$\\
\midrule
2 & $(1,1,1,1)$ & $\Z_8$ & $\Z_2^3$\\
4 & $(1,1,1,1)$ & $\Z_{16}\oplus\Z_2^2$ & $\Z_4^3$\\
\bottomrule
\end{tabular}
\end{center}
Wherever cohomology and K-theory differ in the table, the Euler presentation retains the K-theory extension. For $\Z_2$, $M_2=\big(\begin{smallmatrix}8&-8\\-8&8\end{smallmatrix}\big)$ and $M(t)=8\eta$, with $\eta=t-1$. Thus $MR=8\Z\eta\subset I=\Z\eta$, and the class of $\eta$ has order eight. The source generator is $t\bmod\Z r$; using $\eta$ instead doubles that generator and gives $M(\eta)=16\eta$.

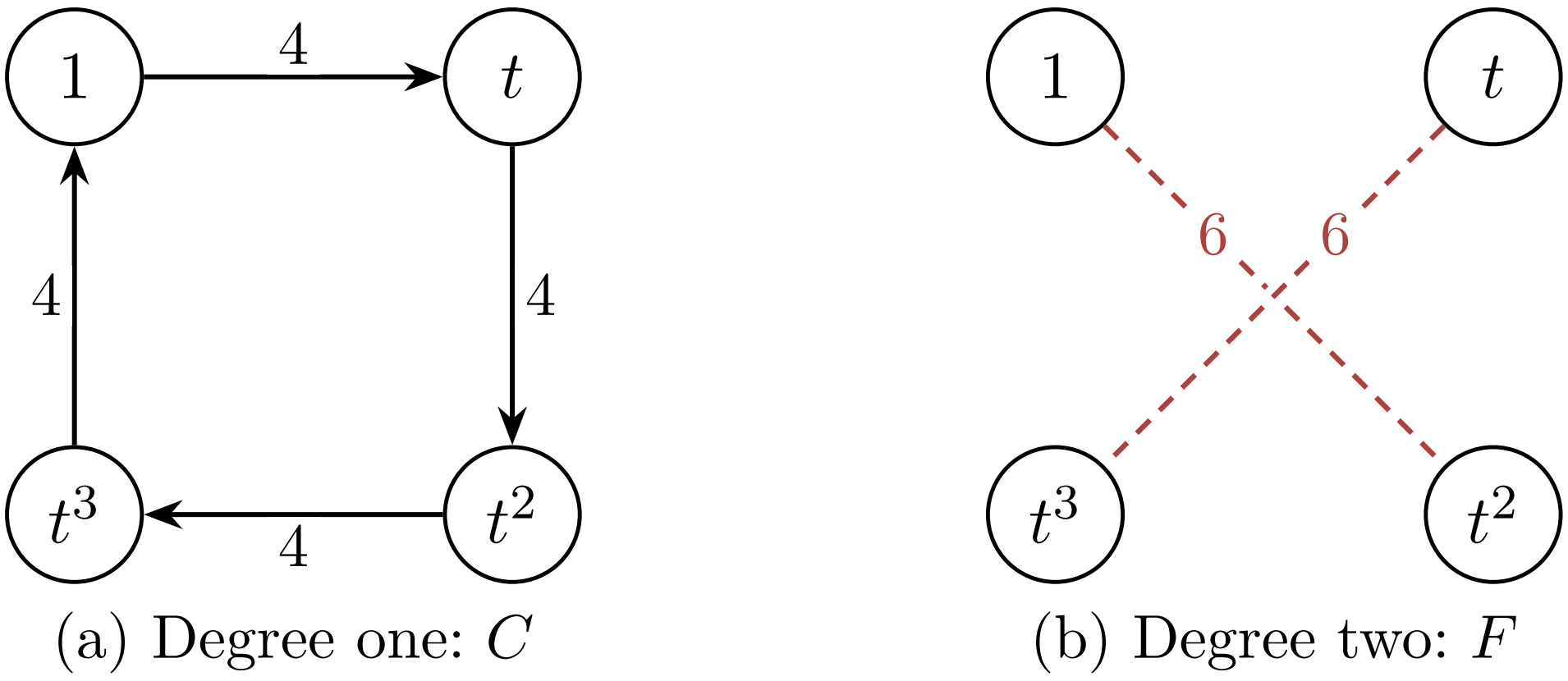
\begin{figure}[tbp]
\centering
\resizebox{.88\linewidth}{!}{%
\begin{tikzpicture}[x=1cm,y=1cm]
  \path[use as bounding box] (-2.0,-2.15) rectangle (7.6,1.95);
  \begin{scope}
    \node[qnode] (a) at (-1.25,1.25) {$1$};
    \node[qnode] (b) at (1.25,1.25) {$t$};
    \node[qnode] (c) at (1.25,-1.25) {$t^2$};
    \node[qnode] (d) at (-1.25,-1.25) {$t^3$};
    \draw[qchiral] (a)--node[qlabel,above] {$4$}(b);
    \draw[qchiral] (b)--node[qlabel,right] {$4$}(c);
    \draw[qchiral] (c)--node[qlabel,below] {$4$}(d);
    \draw[qchiral] (d)--node[qlabel,left] {$4$}(a);
    \node[qpanel] at (0,-1.98) {(a) Degree one: $C$};
  \end{scope}
  \begin{scope}[xshift=5.6cm]
    \node[qnode] (e) at (-1.25,1.25) {$1$};
    \node[qnode] (f) at (1.25,1.25) {$t$};
    \node[qnode] (g) at (1.25,-1.25) {$t^2$};
    \node[qnode] (h) at (-1.25,-1.25) {$t^3$};
    \draw[qmiddle] (e)--node[qlabel,pos=.32,text=quiverfermi] {$6$}(g);
    \draw[qmiddle,preaction={draw=white,line width=3.5pt}]
      (f)--node[qlabel,pos=.32,text=quiverfermi] {$6$}(h);
    \node[qpanel] at (0,-1.98) {(b) Degree two: $F$};
  \end{scope}
\end{tikzpicture}
}
\caption{The graded McKay quiver of the scalar orbifold $\C^4/\Z_4$, with
$V=t^{\oplus4}$ and $t^4=1$. Solid arrows have multiplicity four
and form one oriented cycle. Each dashed red edge between opposite
nodes represents $F_{ij}=F_{ji}=6$; it contributes six to each of
the two symmetric matrix entries, not twelve to either entry.
Both panels use the node order $(1,t,t^2,t^3)$. This is the
orbifold phase, corresponding to theory (I) in
\cite[Fig.~3]{CGS18}; the two panels separate the degree-one and
degree-two data. The crossing of dashed edges is not a node.}
\label{fig:quiver-z4}
\end{figure}

For $n=4$, Figure~\ref{fig:quiver-z4} gives four chiral arrows on
each edge of the oriented cycle and degree-two multiplicity six
between opposite nodes. Consequently $-C-C^{\mathsf T}$ contributes
$-4$ to nearest-neighbour entries, $F$ contributes $6$ to opposite
entries, and $2I$ gives the diagonal:
\begin{equation}
  M_4=\begin{pmatrix}2&-4&6&-4\\-4&2&-4&6\\6&-4&2&-4\\-4&6&-4&2\end{pmatrix},
\end{equation}
with Smith form $\mathrm{diag}(2,2,16,0)$. The pairings also match. For $\Z_2$, write $t$ for the sign representation and $\eta=t-1$. On the lattice side, deleting the trivial representation from $M_2$ leaves $G_2=(8)$, so $A_M=\Z_8$ and $\lambda_M(\eta,\eta)=1\cdot8^{-1}\cdot1=1/8$. On the geometric side, the Gilkey formula \eqref{eq:Gilkey-general} has a single term, from the only nonidentity element $g=-1$. There $\chi_\eta(g)=\chi_t(g)-1=-2$ and $\det_V(1-g^{-1})=(1-(-1))^4=16$, so $\lambda_K(\eta,\eta)=\frac{1}{2}\cdot\frac{(-2)(-2)}{16}=\frac{1}{8}$. The two sides agree. For $n=4$ the matrix $T^{\top}G_4^{-1}T$, with $T$ the change of basis from $(t-1,t^2-1,t^3-1)$ to $(\eta,\eta^2,\eta^3)$, equals $\Lambda^{(4)}_K$ of \eqref{eq:Lambda4} entry by entry as rational matrices.

We now check that the quiver gives the Euler matrix of the $Q_8$ example of \cref{sec:K-C4-examples}, with $V=S\oplus S$.

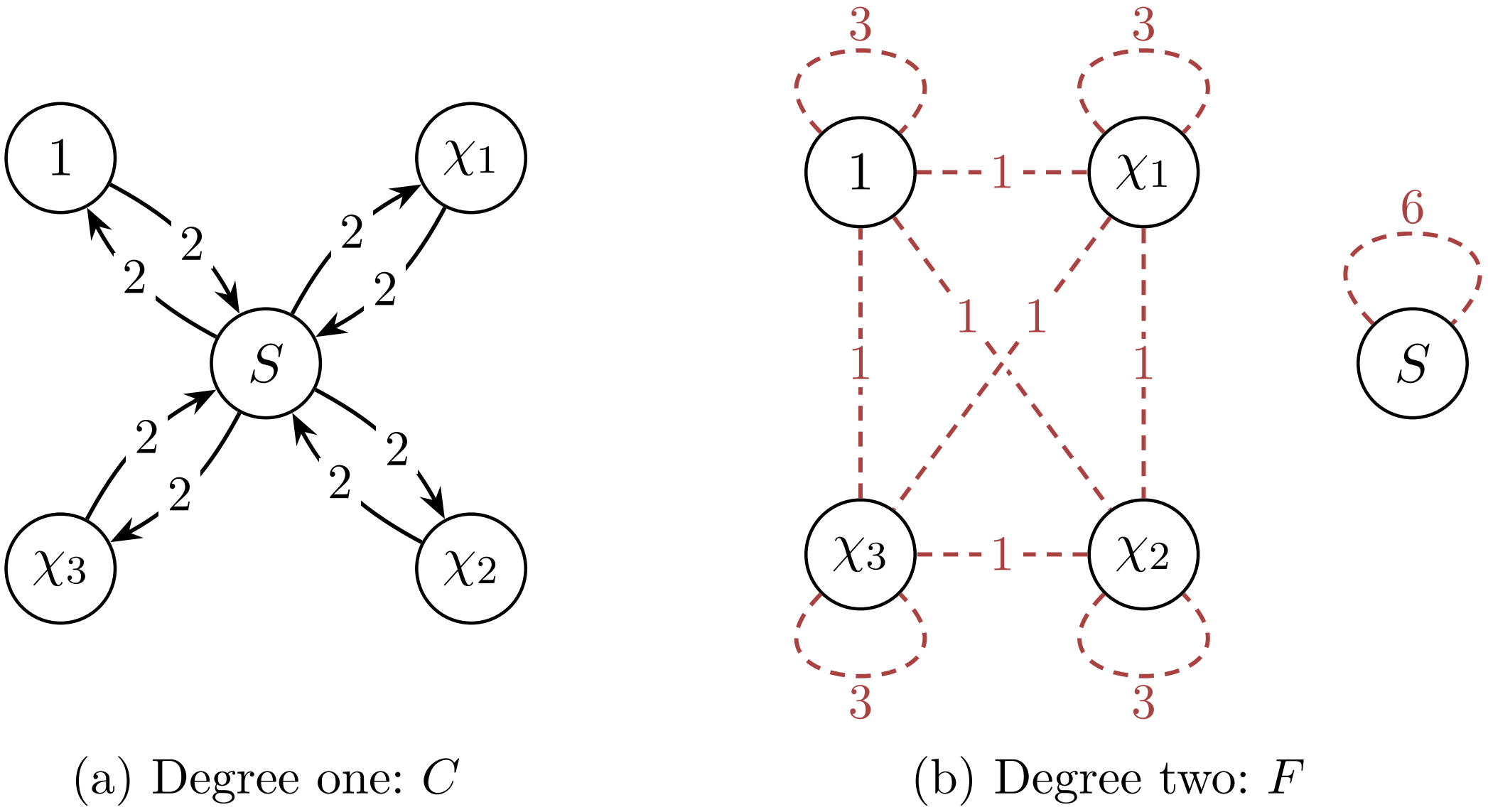
\begin{figure}[tbp]
\centering
\resizebox{.94\linewidth}{!}{%
\begin{tikzpicture}[x=1cm,y=1cm]
  \path[use as bounding box] (-2.3,-3.2) rectangle (8.7,2.5);
  \begin{scope}
    \node[qnode] (s) at (0,0) {$S$};
    \node[qnode] (a) at (-1.45,1.45) {$1$};
    \node[qnode] (b) at (1.45,1.45) {$\chi_1$};
    \node[qnode] (c) at (1.45,-1.45) {$\chi_2$};
    \node[qnode] (d) at (-1.45,-1.45) {$\chi_3$};
    \foreach \n in {a,b,c,d}{
      \draw[qchiral] (s) to[bend left=17] node[qlabel,pos=.55] {$2$} (\n);
      \draw[qchiral] (\n) to[bend left=17] node[qlabel,pos=.55] {$2$} (s);
    }
    \node[qpanel] at (0,-2.95) {(a) Degree one: $C$};
  \end{scope}
  \begin{scope}[xshift=5.2cm]
    \node[qnode] (e) at (-1.0,1.35) {$1$};
    \node[qnode] (f) at (1.0,1.35) {$\chi_1$};
    \node[qnode] (g) at (1.0,-1.35) {$\chi_2$};
    \node[qnode] (h) at (-1.0,-1.35) {$\chi_3$};
    \node[qnode] (i) at (2.9,0) {$S$};
    \draw[qmiddle] (e)--node[qlabel,text=quiverfermi] {$1$}(f);
    \draw[qmiddle] (f)--node[qlabel,text=quiverfermi] {$1$}(g);
    \draw[qmiddle] (g)--node[qlabel,text=quiverfermi] {$1$}(h);
    \draw[qmiddle] (h)--node[qlabel,text=quiverfermi] {$1$}(e);
    \draw[qmiddle] (e)--node[qlabel,pos=.34,text=quiverfermi] {$1$}(g);
    \draw[qmiddle,preaction={draw=white,line width=3.5pt}]
      (f)--node[qlabel,pos=.34,text=quiverfermi] {$1$}(h);
    \foreach \n in {e,f}{
      \draw[qmiddle] (\n) to[out=135,in=45,looseness=5]
        node[qlabel,above,text=quiverfermi] {$3$}(\n);
    }
    \foreach \n in {g,h}{
      \draw[qmiddle] (\n) to[out=225,in=315,looseness=5]
        node[qlabel,below,text=quiverfermi] {$3$}(\n);
    }
    \draw[qmiddle] (i) to[out=135,in=45,looseness=5.5]
      node[qlabel,above,text=quiverfermi] {$6$}(i);
    \node[qpanel] at (.75,-2.95) {(b) Degree two: $F$};
  \end{scope}
\end{tikzpicture}
}
\caption{The graded McKay quiver of $\C^4/Q_8$ for $V=S\oplus S$.
The four one-dimensional representations are
$1,\chi_1,\chi_2,\chi_3$, and $S$ has dimension two.
Solid arrows have multiplicity two in each direction between
$S$ and every one-dimensional node. The dashed panel encodes the
full degree-two matrix: weight three on each one-dimensional
loop, weight one between every distinct pair of such nodes, and
weight six on the $S$ loop. The isolated position of $S$ in the
right panel means that its degree-two couplings to the other
nodes vanish; it is the same $S$ node as in the left panel.
The dashed labels are Ext multiplicities, not counts obtained by
halving them into complex Fermi multiplets.}
\label{fig:quiver-q8}
\end{figure}

Figure~\ref{fig:quiver-q8} displays the same graded representation data.
Its arrows give $C_{iS}=C_{Si}=2$ for each one-dimensional node.
The degree-two loops have multiplicities three at those nodes and six
at $S$, while each pair of distinct one-dimensional nodes has
multiplicity one. Thus $2I+F$ gives diagonal entries five and eight,
and $-C-C^{\mathsf T}$ gives the entries $-4$ joining $S$ to the other
nodes. This is the Euler matrix $E_{Q_8}$ of \eqref{eq:q8-euler}, so the quiver reproduces the Euler matrix. The local fermion and the spins then follow from the reduction of \cref{sec:K-quadratic-reduction}.

\subsubsection{Refinement and its physical interpretation}
\label{sec:5.7}

For any finite $\Gamma\subset SU(4)$, the Euler form is symmetric, but
it need not be even. Its diagonal parity is that of
$\dim\mathrm{Hom}_{\Gamma}(\rho_i,\rho_i\otimes\Lambda^2V^*)$,
since the degree-zero and degree-four terms contribute $2$ and the
degree-one and degree-three terms contribute an even integer. When
$\Gamma$ is abelian, $V$ splits into four characters of product one
and every $\rho_i$ is one-dimensional. Each invariant exterior monomial
is paired with its distinct complementary monomial; their degrees have
the same parity. The Euler diagonal is consequently even for every
finite abelian $SU(4)$ action, including all the cyclic examples above.
For a nonabelian group this argument does not apply, and
\eqref{eq:q8-euler} gives an odd lattice.

Both parities are governed by
\eqref{eq:fermion-complete-group}--\eqref{eq:fermion-complete-q}.
The fusion group $\widehat A_M$ retains the transparent local fermion,
and $\widehat q_M$ gives the framing twist of every such line. The
physical reduction and source prescriptions of
\cref{ass:RR-reduction} identify this model with the reduced IIB sector:
\begin{equation}
 (\widehat A_K,\widehat q_K)
       \cong(\widehat A_M,\widehat q_M),
 \qquad
 (A_K,\lambda_K)\cong(A_M,\lambda_M).
 \label{eq:quiver-quadratic-iso}
\end{equation}
 For even $G$ there is a
natural section with no fermion attached, and its pullback is
$q_M([u])=\tfrac12u^{\top}G^{-1}u\bmod\Z$.
The rational lattice expression descends because a change
$u\mapsto u+Gv$ shifts it by
$v^{\top}u+\tfrac12v^{\top}Gv\in\Z$.
For this choice of section, \eqref{eq:quiver-quadratic-iso} reads
$q_K(x)=q_M(\phi(x))$, where $\phi:A_K\to A_M$ is the isomorphism of \cref{prop:euler}. In particular, in the coordinates $v=a\eta+b\eta^2+c\eta^3$ of \eqref{eq:qK4},
\begin{equation}
 q^{(2)}_M(m\eta)=\frac{m^2}{16},\qquad
 q^{(4)}_M(a,b,c)=-\frac{3a^2}{32}+\frac{ab}{8}
                 +\frac{ac}{4}-\frac{b^2}{8}\bmod\Z,
 \label{eq:qexamples}
\end{equation}
recovering \eqref{eq:qK2} and \eqref{eq:qK4}. Their Gauss phases are
$e^{\pi i/4}$ and $e^{-\pi i/4}$, respectively, by Milgram's identity
and $\mathrm{sig}(G_2)=1$, $\mathrm{sig}(G_4)=-1$ \cite{Nik80}.

For an odd form, a characteristic section gives $q_w$ on $A_M$ while
$\widehat q_M$ remains intrinsic to the specified spin lattice model.
Changing section binds a local fermion to selected charge lines:
\[
 a\longmapsto a\psi^{2\mu(a)},\qquad
 q_w(a)\longmapsto q_w(a)+\mu(a),\qquad
 \mu\in\mathrm{Hom}(A_M,\tfrac12\Z/\Z).
\]
The homomorphism condition preserves fusion, and transparency preserves
braiding. This also describes the order-two shifts of the even examples
when their local fermion is retained.

The same construction checks the normalization in six dimensions, where
the physical refinement is known independently. For
$\Gamma\subset SU(2)$ the Euler class $e(V)=2-V$ gives the affine
Cartan matrix (\cref{sec:ADE-example}). Its reduced form is the even
finite Cartan matrix $C_\Gamma$, so
$q_M(\bar u)=\tfrac12u^{\top}C_\Gamma^{-1}u$, with $\bar u$ the class of $u$, is the root-lattice
discriminant form. For $A_{N-1}$ it is $k(N-k)/(2N)$ on the $k$th
fundamental weight. This is $-q_\Gamma$ of \eqref{eq:ADE-metric},
with the orientation-reversal sign already appearing in
\eqref{eq:AN-linking-K}.

Finally, $A_M$ is the RR charge group at infinity. Its realization as
the defect group of a specified fixed-rank D1 theory requires the heavy
defects and screening completion of Section~\ref{sec:quiver-flux-screening};
arbitrary rank changes are not screening processes within one theory.
The NS sector sits alongside it: F1 and NS5 charges are cohomological,
and an NS background twists the RR sector as in \cite{FrancoYu24}.
Throughout we assume trivial NS twist, including discrete torsion
$\alpha\in H^2(\Gamma;U(1))$.

\section{Conclusions and discussion}
When the RR torsion charges at an orbifold have non-trivial extensions, they have to be counted in K-theory, not one form degree at a time. The simplest place where this changes the answer is $\C^4/\Z_2$, with $\Z_8$ instead of $\Z_2^3$.

We obtained the SymTFT of the two-dimensional theories at $\C^4/\Gamma$ from the eleven-dimensional action of Type IIB in differential K-theory. The defect group is the torsion K-group of the link: $\Z_8$ for $\C^4/\Z_2$, $\Z_{16}\oplus\Z_2^2$ for $\C^4/\Z_4$, and $\Z_4^2\oplus\Z_8$ for $\C^4/Q_8$, against $\Z_n^3$ in cohomology. The linking pairing is the $\eta$-invariant pairing of Gilkey's formula. The spins of the lines need more than the pairing, and we obtained them by reducing the action on the cone. At $n=2$ they have denominator $16$, which no theory on $\Z_2^3$ can produce.

The probe quiver computes the same group and pairing, because its Euler operator is multiplication by the K-theory Euler class. In particular the quiver sees the extensions that cohomology misses.

The SymTFT is in general a spin theory. \new{The defect group $\Tor\eK^0(Y)$ is its group of charges. The lines form an extension of it by the local fermion, and the quadratic refinement is defined on the lines, not on the charges.} A fractional brane at the tip can be a fermion, and screening by it leaves a local fermion $\psi$. The action fixes the spin of every line up to attaching $\psi$, and the brane decides which of the two lines it is. The chiral central charge of the full spin theory is the signature of $G$, independent of this choice. For the cyclic examples the lattice is even, and the branes form a bosonic theory with this central charge. For $\C^4/Q_8$ the lattice is odd, and no bosonic factor carries the full central charge: every section gives $c_{\rm bos}=-1$, with an invertible factor contributing $5$ modulo $8$. For the two cyclic examples the spins are minus half the exact $\eta$-invariants of the round link.

None of the examples admits a bosonic topological boundary. For $\C^4/\Z_4$ a spin boundary removes all non-local lines, but the invertible factor remains and must still be accounted for before the theory can be called absolute.

Several questions remain. Other CY$_4$ geometries require an integral
presentation of the finite sector and control of the radical, and nonisolated fixed loci may contribute
additional sectors. NS flux, discrete torsion and non-zero RR
backgrounds change the reduction. \new{Our computation does not use supersymmetry. For $\Gamma\not\subset SU(4)$ acting freely, with a spin lift, the Euler matrix is no longer symmetric, $M^{\mathsf T}=(\det V)^{-1}M$, but $M(\det V)^{-1/2}$ is, where the choice of square root is the spin structure on the link. For cyclic $\Gamma$ the defect group depends only on $|\Gamma|$, and only the pairing changes. These backgrounds have closed-string tachyons localized at the tip, and the relation to the scale-dependent symmetries found in \cite{BCHH24} is left for future work.} Finally, the complete IIB anomaly includes gravitational terms, fermions and localized modes beyond the finite sector, and matching the full gravitational response requires them \cite[Section 6]{HTY22}.

\new{\section*{Acknowledgments}
We thank I\~naki Garc\'ia Etxebarria and Yuji Tachikawa for discussions and comments on the draft. We thank Jiakang Bao, Michele Del Zotto, Jonathan Heckman, Max H\"{u}bner and Yi-Nan Wang for discussions. The work of SSH is partially supported by the VR project grant No. 2023-05590 and the VR Centre for Geometry and Physics (VR grant No. 2022-06593. SSH also acknowledges support by the European Union (ERC, HIGH, 101171852). Views and opinions expressed are, however, those of the author(s) only and do not necessarily reflect those of the European Union or the European Research Council. Neither the European Union nor the granting authority can be held responsible for them. HYZ acknowledges support from a start-up grant at BIMSA. Part of this work was done while both of the authors were at Kavli IPMU, the University of Tokyo, supported by the WPI Initiative, MEXT, Japan.

Large language models were used to perform computations, to help edit the text for readability, and to search the literature. All computational results were independently verified by the authors. The authors take full responsibility for all statements and results presented in this work.}

\appendix
\section{Eta invariants and the Gilkey formula}
\label{app:gilkey-derivation}
We derive \eqref{eq:Gilkey-general}--\eqref{eq:Gilkey-lens} from the odd-dimensional
differential K-theory pushforward. The spherical spectrum fixes the available eigenvalues; passage to a quotient changes their multiplicities. Equivariant averaging gives the numerator, while the Gysin self-intersection formula gives the inverse K-theory Euler class in the denominator.

\subsection{Odd-dimensional pushforward}

\Cref{sec:diffK-classes} introduced the odd-dimensional pushforward $p_!$. A differential K-class can be represented by a virtual bundle with connection together with a differential-form correction. We use the same rescaled form $C$ as in \eqref{eq:HS-cocycle}; the analytic index theorem then gives
\begin{equation}
p_!(\check E-\check F)
=\etabar(D_E)-\etabar(D_F)
+\int_Y\sqrt{\Ahat(TY)}\wedge(C_E-C_F)
\pmod1.
\label{eq:app-diffK-pushforward}
\end{equation}
For a rank-zero virtual flat representation bundle with its canonical connection and zero form correction, the local terms vanish. Therefore
\begin{equation}
p_!(E-F)=\etabar(D_E)-\etabar(D_F)\pmod1.
\label{eq:app-flat-pushforward}
\end{equation}
This is the precise sense in which the reduced $\eta$-invariant computes the pushforward needed in the torsion reduction. For two torsion K-classes $v,w$, multiplication is performed before the pushforward:
\begin{equation}
\lambda_K(v,w)=p_!(vw^*)
=\etabar(D_Y\otimes V_{v,w})\pmod1,
\label{eq:gilkey-K-pairing-app}
\end{equation}
where $V_{v,w}$ is a rank-zero virtual flat bundle representing $vw^*$.

\subsection{The spherical spectrum and its quotients}
Let $D_{S^n}$ be the Dirac operator on the unit round sphere. In polar coordinates on $\R^{n+1}\setminus\{0\}$, the Euclidean Dirac operator separates into a radial derivative and the intrinsic spherical Dirac operator. Applying this separation to homogeneous spinor-valued polynomials of degree $r$ gives the two eigenvalue branches
\begin{equation}
\lambda_r^\pm=\pm\left(r+\frac{n}{2}\right),
\qquad r=0,1,2,\ldots.
\label{eq:sphere-dirac-spectrum}
\end{equation}
The multiplicity can be obtained from the Fischer decomposition of spinor-valued polynomials. The space of degree-$r$ polynomials splits into monogenic polynomials, annihilated by the Euclidean Dirac operator, and Clifford multiplication by the position vector applied to degree-$(r-1)$ polynomials. Taking dimensions gives
\begin{equation}
\operatorname{mult}(\lambda_r^\pm)
=2^{\lfloor n/2\rfloor}\binom{r+n-1}{r}.
\label{eq:sphere-multiplicity}
\end{equation}
For $S^3$ this becomes
\[
\lambda_r^\pm=\pm\left(r+\frac{3}{2}\right),
\qquad
\operatorname{mult}(\lambda_r^\pm)=(r+1)(r+2).
\]
Equivalently, using $\operatorname{Spin}(4)\cong SU(2)_L\times SU(2)_R$ and denoting by $V_j$ the $(j+1)$-dimensional irreducible representation of $SU(2)$,
\begin{equation}
E_r^+\cong V_{r+1}\boxtimes V_r,
\qquad
E_r^-\cong V_r\boxtimes V_{r+1}.
\label{eq:S3-eigenspaces}
\end{equation}
The positive and negative multiplicities are equal at every level, so $\eta_{S^n}=0$; positive scalar curvature also implies $\ker D=0$.

Now let a finite group $\Gamma$ act freely and isometrically on the sphere. The quotient map is a local isometry, so the local differential equation defining a Dirac eigenspinor is unchanged. The space of globally defined eigenspinors, however, does change. Each spherical eigenspace is replaced by the subspace satisfying the quotient equivariance condition. The positive and negative eigenspaces carry different group representations, so their retained dimensions need not remain equal. This difference in multiplicities is what gives a nonzero $\eta$-invariant on the quotient.

\subsection{Flat twists and equivariant averaging}
Choose a lift of the $\Gamma$ action to the spin bundle. Let $U_\gamma$ denote the resulting action on spherical spinors. Since $D$ commutes with $U_\gamma$, every eigenspace $E_\lambda$ is a finite-dimensional representation of $\Gamma$.

The spectrum on $Y$ is never computed directly. One computes on the sphere, where
everything is explicit, and then keeps only the modes that are still well-defined
after the quotient. A spinor on $Y$ is the same thing as a spinor on $S^{2k-1}$ that is
invariant under the combined action of $\Gamma$ on the sphere, on the spin bundle, and
on the twisting bundle. So each spherical eigenspace gets cut down to its invariant
subspace, and counting the survivors is a character computation. That is the only
reason an average over $\Gamma$ appears in the final formula.

This is also the entire source of the $\eta$-invariant. On the sphere the positive
and the negative eigenvalues come with equal multiplicities, so the eta series cancels
term by term. The group action does not respect that symmetry: the positive and the
negative eigenspaces are different representations of $\Gamma$, so the two sides lose
different numbers of modes when the invariants are taken. What is left over is an
asymmetry between the positive and the negative part of the spectrum of $D_Y$. That
asymmetry is $\eta$.

For any finite-dimensional representation $E$, define the averaging, or Reynolds, operator
\begin{equation}
P_\Gamma=\frac{1}{|\Gamma|}\sum_{\gamma\in\Gamma}U_\gamma.
\label{eq:Reynolds}
\end{equation}
Left multiplication by a fixed group element permutes the terms in the sum, so the image of $P_\Gamma$ is invariant. Conversely, $P_\Gamma$ acts as the identity on every invariant vector. Hence it is the projection onto $E^\Gamma$, and
\begin{equation}
\dim E^\Gamma=\Tr P_\Gamma
=\frac{1}{|\Gamma|}\sum_{\gamma\in\Gamma}\chi_E(\gamma).
\label{eq:invariant-dimension-average}
\end{equation}

A unitary representation $\rho:\Gamma\to U(W)$ defines the flat bundle
\begin{equation}
E_\rho=(S^{2m-1}\times W)/\Gamma,
\qquad
\gamma\cdot(x,w)=(\gamma x,\rho(\gamma)w).
\label{eq:flat-associated-bundle-app}
\end{equation}
A section of the twisted spinor bundle is therefore a spinor on the sphere satisfying a diagonal equivariance condition. The multiplicity of $\lambda$ in the twisted spectrum is
\begin{equation}
\operatorname{mult}_{D_\rho}(\lambda)
=\dim(E_\lambda\otimes W)^\Gamma
=\frac{1}{|\Gamma|}\sum_{\gamma\in\Gamma}
\chi_{E_\lambda}(\gamma)\chi_\rho(\gamma).
\label{eq:twisted-multiplicity}
\end{equation}
For $\Gamma=\Z_n=\langle a\rangle$, the one-dimensional representation $\rho_l(a)=e^{2\pi il/n}$ is the holonomy of a flat $U(1)$ connection around the generating loop. It is a discrete Wilson line: the curvature vanishes, but the phase cannot be removed globally because the loop is not contractible.

Define the equivariant eta function on the sphere by
\begin{equation}
\eta_\gamma(D,s)=
\sum_{\lambda\ne0}
\operatorname{sign}(\lambda)|\lambda|^{-s}
\Tr(U_\gamma|E_\lambda).
\label{eq:equivariant-eta}
\end{equation}
Substituting \eqref{eq:twisted-multiplicity} into the eta series gives
\begin{equation}
\eta(D_\rho,s)=
\frac{1}{|\Gamma|}\sum_{\gamma\in\Gamma}
\chi_\rho(\gamma)\eta_\gamma(D,s).
\label{eq:eta-average}
\end{equation}
Thus the factor $|\Gamma|^{-1}\sum_\gamma$ and the twisting character in the Gilkey numerator are direct consequences of the projection to globally allowed modes. For a product of virtual classes $v,w$, the twisting character is $\chi_v(\gamma)\chi_w(\gamma^{-1})$.

\subsection{The Gysin map and the inverse Euler class}
\label{app:gysin}
It remains to compute the nonidentity equivariant $\eta$-invariants. Regard the sphere as the boundary of the unit disk $X=D^{2k}\subset\C^k$. For $\gamma\ne1$, freeness on the boundary implies that the fixed-point set in the disk is the origin. Let
\[
i:F=X^\gamma=\{0\}\hookrightarrow X
\]
be the inclusion, and let $N$ be its complex normal representation; here $N\cong\C^k$ with the given action of $\gamma$.

The equivariant K-theory Gysin map \cite{AS68,AB67}
\[
i_!:K_\Gamma(F)\longrightarrow K_\Gamma(X)
\]
is constructed from the Thom class of $N$. Pulling a pushed-forward class back to the zero section gives the self-intersection formula
\begin{equation}
i^*i_!(a)=a\,e_K(N),
\qquad
e_K(N)=\lambda_{-1}(N^*)
:=\sum_{r=0}^{k}(-1)^r\Lambda^rN^*.
\label{eq:self-intersection-K}
\end{equation}
The factor $e_K(N)$ appears because the Thom class restricted to the zero section is the Koszul complex of the normal coordinates. Its alternating exterior powers are precisely $\lambda_{-1}(N^*)$, the K-theory Euler class.

After localizing the representation ring at the conjugacy class of $\gamma$, restriction to the fixed-point set is invertible. Solving \eqref{eq:self-intersection-K} for the class supported at the fixed point gives
\begin{equation}
\alpha=i_!\left(\frac{i^*\alpha}{e_K(N)}\right).
\label{eq:K-localization}
\end{equation}
This is why every fixed-point formula divides by the normal Euler class: pushing from the fixed set and then restricting back has already multiplied by that class, so its inverse is required to recover the original fixed-point coefficient.

Suppose $N$ splits into complex weight lines $N=L_1\oplus\cdots\oplus L_k$, and $\gamma$ acts on $L_j$ by $\lambda_j$. Since
\[
e_K(L_j)=1-L_j^*,
\]
evaluating the character at $\gamma$ gives
\begin{equation}
\Tr_\gamma e_K(N)
=\prod_{j=1}^k(1-\lambda_j^{-1})
=\det_{\C^k}(1-\gamma^{-1}).
\label{eq:fixed-point-denominator}
\end{equation}
The inverse K-theory Euler class has therefore become the Lefschetz weight
\[
\det_{\C^k}(1-\gamma^{-1})^{-1}.
\]
Analytically, the same factor is the Jacobian of the linearized fixed-point equation $x-\gamma x=0$; the Gysin calculation explains why this Jacobian is the character of an inverse K-theory Euler class.

The equivariant APS theorem \cite{APS75,Donnelly78,Gil76} gives, in our boundary and spin$^c$ conventions,
\begin{equation}
\bar\eta_\gamma(D)=\frac{1}{\det_{\C^k}(1-\gamma^{-1})}
-\operatorname{Ind}_\gamma(D_{\mathrm{APS}}),\qquad\gamma\ne1.
\label{eq:equivariant-fixed-point}
\end{equation}
The index term is a virtual character, not an integer at each $\gamma$. Multiplying by the twisting character and averaging over the full group gives the integer invariant index, which vanishes modulo one. An exact real evaluation requires its integer contribution as well; the round filling used in the spectral check has vanishing equivariant index.

Combining \eqref{eq:eta-average} and \eqref{eq:equivariant-fixed-point}, and applying the result to the rank-zero product $vw^*$, gives
\begin{equation}
\lambda_K(v,w)=
\frac{1}{|\Gamma|}
\sum_{\gamma\ne1}
\frac{\chi_v(\gamma)\chi_w(\gamma^{-1})}{\det_{\C^k}(1-\gamma^{-1})}
\pmod1.
\label{eq:Gilkey-derived-app}
\end{equation}
The identity term is absent because a rank-zero virtual representation has character zero at the identity. Equation \eqref{eq:Gilkey-derived-app} is the K-theory linking form on the subgroup generated by flat bundles.

The equivariant K-theory self-intersection formula, the inverse Euler class,
and Donnelly's boundary term may be compared with
\cite[Appendix A]{Zhang26Orb}. For ADE weights $(1,-1)$, put
$\gamma=(e^{i\theta},e^{-i\theta})$. At zero curvature,
\eqref{eq:fixed-point-denominator} gives
\[
\frac{1}{\det_{\C^2}(1-\gamma^{-1})}
=\frac{1}{(1-e^{-i\theta})(1-e^{i\theta})}
=\frac{1}{4\sin^2(\theta/2)}.
\]
This agrees with Eqs. (A.48)--(A.49) of that paper. Its appendix uses the
curvature-dependent fixed-point density to compute perturbative anomaly
polynomials; here the corresponding zero-curvature spectral phase yields an
$\R/\Z$-valued torsion linking form. Spin-lift and orientation conventions
must still be fixed separately for other weights or nonzero curvature.

For the lens space $L^{2k-1}(n;a_1,\ldots,a_k)$, the element $a^m$ has weights $\zeta^{ma_j}$. If $v=f_v(t)$ and $w=f_w(t)$, substitution gives \eqref{eq:Gilkey-lens}. The average and characters come from quotient equivariance, while the determinant is the inverse Euler class of the fixed-point normal representation.

\subsection{$S^3/\Z_2=\mathbb{RP}^3$}
\label{app:RP3}
For the antipodal action, the non-trivial group element is $a=-1$. Choose one of the two lifts to $\operatorname{Spin}(4)$. Using \eqref{eq:S3-eigenspaces}, the traces on the positive and negative eigenspaces are opposite:
\[
\Tr(a|E_r^+)=(-1)^r(r+1)(r+2),
\qquad
\Tr(a|E_r^-)=-(-1)^r(r+1)(r+2).
\]
The projection formula therefore gives
\begin{align*}
m_r^+&=\frac{(r+1)(r+2)}{2}\bigl(1+(-1)^r\bigr),\\
m_r^-&=\frac{(r+1)(r+2)}{2}\bigl(1-(-1)^r\bigr).
\end{align*}
The numerical eigenvalues remain $\pm(r+3/2)$, as on $S^3$, but the quotient retains the two signs with different multiplicities. The spectrum is therefore no longer symmetric.

The resulting eta series is
\begin{equation}
\eta(s)=\sum_{r=0}^{\infty}(-1)^r(r+1)(r+2)
\left(r+\frac{3}{2}\right)^{-s}.
\label{eq:RP3-eta-series}
\end{equation}
Writing $(r+1)(r+2)=(r+3/2)^2-1/4$ and using the alternating Hurwitz zeta function gives
\begin{equation}
\eta_D(0)=\pm\frac{1}{4},
\qquad
\bar\eta(D)=\pm\frac{1}{8}.
\label{eq:RP3-eta}
\end{equation}
The sign is reversed by the other spin lift. The fixed-point formula gives the same result immediately: the normal representation is $\C^2$ with both weights equal to $-1$, so
\[
\det_\C(1-a)=2^2=4,
\]
and the group average contributes $1/2$. The two one-dimensional characters of $\Z_2$ give $\bar\eta=\pm1/8$.

\subsection{Lens-space sums in three and seven dimensions}
\label{app:arithmetic}
The three-dimensional $S^3/\Z_2$ sum in \eqref{eq:RP3-eta} gives
$\bar\eta(D)=\pm1/8$. We now evaluate the seven-dimensional sums. Let
\[
Y_n=L^7(n;1,1,1,1),
\qquad \zeta=e^{2\pi i/n},
\qquad \eta=t-1.
\]
If $v=f_v(t)$ and $w=f_w(t)$ are rank-zero virtual representations, then
\begin{equation}
\lambda_K(v,w)=
\frac{1}n\sum_{m=1}^{n-1}
\frac{f_v(\zeta^m)f_w(\zeta^{-m})}{(1-\zeta^{-m})^4}
\pmod1.
\label{eq:app-lens7-sum}
\end{equation}

\subsubsection{$n=2$}
Here $\zeta=-1$ and only $m=1$ contributes. For $f_\eta(t)=t-1$,
\[
\lambda_K(\eta,\eta)
=\frac{1}{2}\frac{(-2)(-2)}{(1-(-1))^4}
=\frac{1}{8}.
\]
Since $\eta$ has order eight, the displayed refinement gives
\[
\lambda_K(r\eta,s\eta)=\frac{rs}{8},
\qquad
q_K(r\eta)=\frac{r^2}{16}\pmod1.
\]

\subsubsection{$n=4$}
Now $\zeta=i$, and
\[
(1+i)^4=-4,
\qquad
(1-i)^4=-4,
\qquad
(1-(-1))^4=16.
\]
First compute $\lambda_K(\eta,\eta)$. The three twisted sectors give
\begin{align*}
m=1:&\quad
\frac{(i-1)(-i-1)}{(1+i)^4}=-\frac{1}{2},\\
m=2:&\quad
\frac{(-2)^2}{16}=\frac{1}{4},\\
m=3:&\quad
\frac{(-i-1)(i-1)}{(1-i)^4}=-\frac{1}{2}.
\end{align*}
The sum is $-3/4$, and multiplication by $1/4$ gives
\[
\lambda_K(\eta,\eta)=-\frac{3}{16}.
\]
Similarly,
\begin{align}
\lambda_K(\eta,\eta^2)&=\frac{1}{8},
&\lambda_K(\eta,\eta^3)&=\frac{1}{4},
\notag\\
\lambda_K(\eta^2,\eta^2)&=-\frac{1}{4},
&\lambda_K(\eta^2,\eta^3)&=0,
&\lambda_K(\eta^3,\eta^3)&=0.
\label{eq:app-n4-pairings}
\end{align}
These are the entries of \eqref{eq:Lambda4} and determine the polarization of the displayed quadratic function \eqref{eq:qK4}.

To check that the quadratic function descends to the presentation quotient, use the relations
\[
r_1=4\eta+6\eta^2+4\eta^3,
\quad
r_2=4\eta^2+6\eta^3,
\quad
r_3=4\eta^3.
\]
Equation \eqref{eq:app-n4-pairings} gives
\[
\lambda_K(r_i,\eta^j)\in\Z,
\qquad
q_K(r_1)=1,
\quad q_K(r_2)=-2,
\quad q_K(r_3)=0.
\]
Thus $q_K$ is independent of the representative in $\Z^3/R_4^{\mathsf T}\Z^3$ and is well-defined on $\Z_{16}\oplus\Z_2\oplus\Z_2$.

\section{Finite refinements and partial condensates}
\label{app:refinement-enumeration}
This appendix collects the finite enumerations used in
Section~\ref{sec:K-comparison}. They separate a change of bosonic section at a fixed pairing from a change of fusion group. All central charges
below are understood modulo eight.

\subsection{Homogeneous refinements at the fixed pairings}
A homogeneous refinement obeys $q(-a)=q(a)$. This condition is sometimes
called evenness of the quadratic function and does not require an even
presentation lattice. At a fixed nondegenerate pairing, the homogeneous
refinements differ by characters $\mu:A\to\{0,1/2\}$. The displayed
refinements and the values attained by all such shifts are

\begin{center}
\begin{tabular}{l|cc}
\toprule
&$n=2$&$n=4$\\
\midrule
$c_{-,H}$, displayed $q_H$&$-1$&$-1$\\
$c_{-,K}$, displayed $q_K$&$+1$&$-1$\\
\midrule
$c_{-,H}$, all homogeneous $q_H$&$\{-1,1,3,5\}$&$\{-1,3\}$\\
$c_{-,K}$, all homogeneous $q_K$&$\{1\}$&$\{-1,3,5\}$\\
\bottomrule
\end{tabular}
\end{center}

The lower rows enumerate bosonic sections after retaining the transparent
fermion. They are not distinct full spin theories. To reproduce the enumeration, write
$\mu(a)=\lambda(a,t)$ with $t\in A[2]$. Completing the square gives
\[
 \mathcal G(A,q+\mu)=e^{-2\pi i q(t)}\mathcal G(A,q),
 \qquad \Delta c_-=-8q(t)\pmod8.
\]
The relevant values of $q$ on the order-two subgroup are
$\{0,\tfrac14,\tfrac12,\tfrac34\}$ and $\{0,\tfrac12\}$ in cohomology
at $n=2$ and $n=4$, and $\{0\}$ and
$\{0,\tfrac14,\tfrac12\}$ in K-theory. The K-theory Gauss phase is
therefore unchanged by these shifts at $n=2$, but can change at $n=4$.

The fixed-lattice compensation by the invertible spin factor is explained
in Section~\ref{sec:central-charge-comparison}.

The cohomological formula also gives a controlled statement for general
even $n$. The middle-layer quadratic function is well-defined on $\Z_n$
when $n$ is even, and the quadratic Gauss-sum identity gives
\begin{equation}
\frac{1}{\sqrt n}\sum_{b=0}^{n-1}e^{-\pi i b^2/n}
=e^{-\pi i/4},\qquad n\in2\Z_{>0}.
\label{eq:general-even-n-Gauss}
\end{equation}
Thus $c_{-,H}=-1\pmod8$ for this degree-split refinement at every even
$n$. This value uses the RR involution and middle-layer sign
of \cref{sec:coh-C4}. A comparator with the same $x$--$x^3$ term but middle
coefficient $+1/n$ instead has $c_{-,H}=+1\pmod8$ for $n=2,4$. At $n=2$
the two bilinear forms coincide modulo one and their quadratic
refinements differ by an order-two linear character. At $n=4$ they are
different bilinear forms, so fermion attachment cannot relate them.
For weights $(1,1,1,1)$, preservation of the chosen holomorphic
Calabi--Yau structure and its $SU(4)$-induced lift requires $n\mid4$.
The non-trivial even cases are $n=2,4$. Other Calabi--Yau examples in this
complex structure use weights satisfying
$a_1+a_2+a_3+a_4\equiv0\pmod n$.

\subsection{Partial bosonic condensation}
Partial bosonic condensation is described by a subgroup $H$ with
$q|_H=0$, leaving finite quadratic data $(H^\perp/H,\bar q)$.
At $n=2$, K-theory has exactly one non-trivial such subgroup,
$\langle4\eta\rangle$, for either homogeneous refinement. Cohomology
has two for six of its eight refinements and none for the other two.
Whenever a non-trivial subgroup exists at $n=2$, its order is two.
At $n=4$, cohomology has eight non-trivial bosonically condensable
subgroups for every compatible homogeneous refinement, compared with
two or four in K-theory. Their largest order is four in both
descriptions. These are counts of embedded subgroups with $q|_H=0$
in the bosonic sections. They are not invariants of all
possible fermionic condensations. Classifying inequivalent condensed
bosonic theories further requires comparison of
$(H^\perp/H,\bar q)$ and of the relevant automorphisms.

The complete boundary tests are stated in Section~\ref{sec:polarizations}.
In particular, the counts above impose $q|_H=0$ within the selected
bosonic section. Allowing a condensate to bind the local fermion is a
different boundary operation and is governed by
\eqref{eq:spin-boundary-lift}. It can eliminate the nonlocal finite
sector even when the selected bosonic factor has non-trivial Gauss phase.

\section{Details of the quadratic reduction}
\label{app:quad-details}
This appendix collects the derivations behind \cref{sec:K-quadratic-reduction}.

\subsection{Relative boundary data}
\label{app:quad-inputs}
The cone $X$ enters as a filling of $Y$. The spaces $N_4\times Y$ and $M_3\times X$ are two faces of $N_4\times X$, meeting at $M_3\times Y$. On $M_3\times X$ the field $\check a$ is trivialized on $M_3\times Y$, so it is a compactly supported class and restricts to zero on $Y$. The torsion charges on $Y$ therefore do not appear as fields on $X$. They arise through the exact sequence of the pair $(X,Y)$, as screening. The norm action and the brane determinants are motivated by RR/D-brane anomaly cancellation \cite{FH00,HTZ25}.

\subsection{The real norm}
\label{app:quad-norm}
Write the real structure implicit in \eqref{eq:Q-definition} as
\begin{equation}
 N(x)=\|x\|_{KO}^{2},\qquad
 Q_{11}(\check a)=\chi_{\R,W_{11}}\!\left(N(\check a)\right).
 \label{eq:real-norm-action}
\end{equation}
For a Hermitian bundle $E$, $N(E)=\operatorname{HermEnd}(E)$ is the
real bundle of Hermitian endomorphisms. For virtual bundles,
$N(E-F)=N(E)+N(F)-r(EF^*)$. Here $r:K\to KO$ forgets the complex
structure and $c:KO\to K$ is complexification. The identity
$c\,r(x)=x+x^*$ makes $r$ a vector-bundle version of taking an
unnormalized real part. The notation $\|x\|_{KO}^{2}$ denotes a
quadratic operation, not a positive real-valued norm. Its differential
refinement satisfies \cite[Sec.~4.1]{HTZ25}
\begin{equation}
 \begin{aligned}
 cN(x)&=xx^*, & N(-x)&=N(x),\\
 N(x+y)&=N(x)+N(y)+r(xy^*),&
 N(x\boxtimes y)&=N(x)\boxtimes N(y).
 \end{aligned}
 \label{eq:norm-polarization}
\end{equation}

\subsection{Derivation of the reduced theory}
\label{app:quad-proof}
Write the expansion of \cref{sec:K-quadratic-reduction} as
\begin{equation}
 \Phi_X(\check a)=\sum_i\check a_i\boxtimes\check v_i
 \in\widehat K_c^0(M_3\times X).
 \label{eq:compact-field-map}
\end{equation}
Polarize the norm \emph{before} applying the pushforward:
\[
 N(\Phi_X(\check a))=
 \sum_iN(\check a_i)\boxtimes N(\check v_i)
 +\sum_{i<j}r\!\left(
 \check a_i\check a_j^*\boxtimes\check v_i\check v_j^*\right).
\]
The projection formula, compatibility of realification with the spin
pushforward, and \eqref{eq:cap-indices} give
\eqref{eq:cap-quadratic},
where $Q_3(a)=\chi_{\R,M_3}N(a)$ and
$(a,b)_3=\chi_{\C,M_3}(ab^*)$. In the rank-zero one-form sector this
is the global spin Chern--Simons functional \cite[Sec.~4.5]{HTY22}.
When $E_{ii}$ is odd, no halving of a quantity known only modulo one is needed: $Q_3$ is already defined by the spin structure, and $E_{ii}$ multiplies it.
With our compensating boundary-action convention
$e^{2\pi iQ_X}=e^{-iS_G}$, its local expression is
$S_G=(4\pi)^{-1}\int_{M_3}G_{ij}A_i\,dA_j$.
On a closed spin four-manifold we have $\tfrac12\int G_{ij}c_i c_j\in\Z$, since diagonal squares are even by the
spin Wu formula and mixed terms occur twice. So the extension is unambiguous, and any integral symmetric
$G$ defines the action. An even $G$ also allows a bosonic definition after reduction \cite{BM05}.

To probe braiding, we couple $A_i$ to an external two-form current $J_i$. Take standard Wilson sources $W_\ell(C)=\exp(i\oint_C\ell_iA_i)$
and positive oriented linking. With $J_i$ dual to
the charged curves, the exponent is $-iS_G+i\int A_iJ_i$.
The field equation $G_{ij}dA_j=2\pi J_i$ gives the on-shell exponent
$i\pi\int J_i(G^{-1})_{ij}d^{-1}J_j$. Mutual linking measures
$\ell^{\mathsf T}G^{-1}\ell'$, and a unit framing twist measures
$\tfrac12\ell^{\mathsf T}G^{-1}\ell$ on the integral charge lattice.
A local monopole changes the Wilson charge by $Gv$. Its twist is
$\exp(\pi i v^{\mathsf T}Gv)=(-1)^{p(v)}$ and its braiding is trivial.
It is therefore identified with $\mathbf1$ if $p(v)=0$ and with the local
fermion if $p(v)=1$. This is exactly the relation
$[Gv,0]=\psi^{p(v)}$ in \eqref{eq:fermion-complete-group}.

The parity $p$ is additive because the cross term in $p(v+w)$ is even.
Under $(\ell,\epsilon)\mapsto(\ell+Gv,\epsilon+p(v))$, the change of
$\widehat q$ is, modulo integers,
\[
 v^{\mathsf T}\ell+\frac{1}{2}\bigl(v^{\mathsf T}Gv+p(v)\bigr)\in\Z.
\]
Thus \eqref{eq:fermion-complete-q} is well-defined for both odd and even
lattices. Nondegeneracy of $G$ shows that $\psi$ is a nonzero order-two
element and is the entire radical of the braiding. For even $G$, $p=0$
and the canonical splitting has
$\widehat q([\ell,\epsilon])=q_E([\ell])+\epsilon/2$. In this case
\begin{equation}
 q_E(\ell+Gv)-q_E(\ell)
 =v^{\mathsf T}\ell+\frac{1}{2}v^{\mathsf T}Gv\in\Z.
 \label{eq:q-descent-check}
\end{equation}
This completes the line data of the spin Chern--Simons theory. Here we used input (iii) to identify the Wilson lines, with their fermion labels, with the corresponding wrapped RR objects of the eleven-dimensional theory. The connection to the K-theory of the link is \cref{prop:euler,prop:iso}.


\subsection{Characteristic vectors}
\label{app:quad-char}
A characteristic vector $w$, with $Gw\equiv\operatorname{diag}G\pmod2$, always exists. Over $\mathbb F_2$, every $v\in\ker G$ satisfies
$v\cdot\operatorname{diag}G=v^{\mathsf T}Gv=0$, so
$\operatorname{diag}G\in(\ker G)^\perp=\im G$. Under $\ell\mapsto\ell+Gv$, the change of $q_w$ is
$v^{\mathsf T}\ell+\tfrac12(v^{\mathsf T}Gv-v^{\mathsf T}Gw)\in\Z$. So the section is well-defined because
$v^{\mathsf T}Gw=p(v)\pmod2$.

\subsection{Closed-link evaluation and mod $2$ information}
\label{app:quad-closed}
For comparison, substitute the flat external-product expansion directly
on $N_4\times Y$. With
$\check u_i=(\pi_Y)^{KO}_!N(\check e_i)$ and
$\check\lambda_{ij}=(\pi_Y)^K_!(\check e_i\check e_j^*)$, the same
norm identity gives
\begin{equation}
 (p_Y)^{KO}_!N\!\left(\sum_i\check\alpha_i\boxtimes\check e_i\right)
 =\sum_iN(\check\alpha_i)\check u_i
 +\sum_{i<j}r\!\left(
 \check\alpha_i\check\alpha_j^*\check\lambda_{ij}\right).
 \label{eq:quadratic-link-pushforward}
\end{equation}
Point coefficients are pulled back to $N_4$. Complexification on the
flat point group $\widehat{KO}^{-7}(\mathrm{pt})\cong\R/\Z$ is
induced by degree eight and has no factor of two, hence
$u_i=\lambda_{ii}$. The factor of two enters instead through
$KO^{-4}(\mathrm{pt})\to K^{-4}(\mathrm{pt})$. For closed spin
$N_4$, $\alpha_i=L_i-1$, and $c_i=c_1(L_i)$, the resulting value is
\begin{equation}
 Q_Y^{\mathrm{closed}}=
 -\sum_i\lambda_{ii}\frac{1}{2}\int_{N_4}c_i^2
 -\sum_{i<j}\lambda_{ij}\int_{N_4}c_ic_j\pmod1.
 \label{eq:qK-eta}
\end{equation}
Here $\frac{1}{2}\int c_i^2\in\Z$ by the spin Wu formula. This
expression evaluates the integrally liftable external-product sector.
General finite backgrounds retain their differential cocycle and
Bockstein data.

For the alternatives \eqref{eq:qK-two-torsion}, writing
$\mu_Y=\epsilon/2$, their closed spin four-dimensional responses differ
by $(-1)^{\int z^2}=1$, where $z=\epsilon_*(B)$, by the Wu formula.
This insensitivity is consistent with fermion binding. It does not mean
that the full linking pairing is known only modulo $1/2$, or that the
global action \eqref{eq:cap-quadratic} is undetermined. A nonzero affine
RR background is a separate change of physical input and can add the
character in \eqref{eq:Q-background-linear}.

For a chosen bosonic section, the corresponding finite-background
response is
\begin{equation}
 Z_4(N_4,B)=\exp\!\left(2\pi i\int_{N_4}\mathcal P_{q_K}(B)\right),
 \qquad B\in Z^2(N_4;A_K),
 \label{eq:reduced-invertible-theory}
\end{equation}
where $B$ is held fixed and $\mathcal P_{q_K}$ is the quadratic
cohomology operation of the metric group. Its sign is the one-form
anomaly convention. The compensating inflow has the opposite sign, as
in \eqref{eq:qK-eta}. This expression describes the charged bosonic
factor. The spin theory also retains its local fermion and invertible
gravitational factor, with the same relative boundary prescription.

\section{Screening by the Euler matrix}
\label{app:screening}
We derive the Euler charge map from
two-dimensional fermion zero modes and explain the screening relation it
defines in a three-dimensional anomaly completion. Begin with a rank-one
Abelian $(0,2)$ quiver with $n$ nodes and bifundamental matter. Fix the
global torus $T=U(1)^n/U(1)_{\rm diag}$, whose cocharacter and character
lattices are
\[
 L=\Z^n/\Z\mathbf r,\qquad
 L^*=I=\{x\in\Z^n:\textstyle\sum_i x_i=0\},\qquad
 \mathbf r=(1,\ldots,1).
\]
Fluxes lie in $L$, while electric charges lie in $I$.
For the cyclic orbifold quivers considered here, the integral Euler
matrix $E$ is the operator $M$ of the preceding quiver presentation.

\paragraph{Electric screening and flux-induced charge transfer}
Ordinary electric screening uses the charges of individual dynamical
fields. For charges $Q_a\in I$, its lattice is $\sum_a\Z Q_a$.
At this charge-lattice level, a single species of charge $q$ in a
$U(1)$ theory leaves the quotient $\Z/q\Z$; several species generate
their joint charge lattice. Flux
insertion instead creates a collective process involving the zero modes
of every charged fermion.

To determine the charge transferred by a common flux, we first count the
net fermion zero modes of each species in that background, and then
multiply by the electric charge of each mode. Let $m\in L$ be an
integral flux through a closed spin surface $\Sigma$. A complex Weyl
fermion of charge $Q_a$ couples to a line bundle $\mathcal L_{Q_a}$
of degree $d_a=\langle Q_a,m\rangle$. Its spin Dirac index is
\[
 \operatorname{ind}D_{Q_a,+}=d_a=\langle Q_a,m\rangle.
\]
There is no additional curvature term in this index.\footnote{On a
genus-$g$ surface the spinor bundle is
$K_\Sigma^{1/2}\otimes\mathcal L_{Q_a}$. Riemann--Roch gives
$\operatorname{ind}D_{Q_a,+}
=\deg(K_\Sigma^{1/2}\otimes\mathcal L_{Q_a})+1-g
=(g-1+d_a)+1-g=d_a$; the spin-bundle contribution cancels the
Euler-characteristic term.}
With opposite spacetime chirality, the signed index changes sign.
Equivalently, in Hamiltonian language, flux insertion moves this signed
number of charged levels across zero energy. Write
\[
 \nu_a=\sigma_a\langle Q_a,m\rangle,\qquad
 \sigma_a=+1\ \text{for right movers},\quad
 \sigma_a=-1\ \text{for left movers}.
\]
 Multiplying this
signed number by the charge carried by each mode gives
\begin{equation}
 \Delta Q(m)=\sum_a\sigma_a Q_a\langle Q_a,m\rangle=k\,m,
 \qquad k_{ij}=\sum_a\sigma_a Q_{a,i}Q_{a,j}.
 \label{eq:quiver-flux-transfer}
\end{equation}
The two factors of charge have different origins. $Q_a\cdot m$ in the bracket
counts the net number of modes after chirality cancellation, and $Q_a$ is the electric charge carried by each net chiral mode. A right-moving fermion of charge $q$ therefore
transports $q^2m$, not $qm$. A left mover contributes $-q^2m$.
In the Euclidean description, integration over unsaturated Grassmann
zero modes makes the correlator vanish. Appropriate fermion or conjugate
insertions saturate them and have the net charge in
\eqref{eq:quiver-flux-transfer}, up to the orientation convention.

All species couple to the same $m$. Their signed multiplicities
$\nu_a=\sigma_a Q_a\cdot m$ are consequently fixed together.
For $(0,2)$ multiplets the contributions are
\[
\begin{array}{c|c|c}
 \text{multiplet}&\text{charged Weyl fermion}&\text{contribution to }k\\\hline
 \text{chiral }(\phi,\psi_+)&\text{right moving}&+Q_aQ_a^{\mathsf T}\\
 \text{Fermi }(\lambda_-,G)&\text{left moving}&-Q_aQ_a^{\mathsf T}
\end{array}
\]
The complex scalar $\phi$ has no chiral gauge anomaly, and the
auxiliary field $G$ has no propagating modes. Abelian gauginos and
Abelian adjoint matter are neutral. Gauge-invariant Yukawa couplings
and $(0,2)$ $\mathcal E$- and $J$-terms can change how the zero modes
are saturated or pair modes of opposite index. They cannot change
the net gauge charge fixed by the index. Here $\mathcal E$ denotes
the Fermi interaction, not the Euler matrix $E$.

\paragraph{Why the charge-transfer matrix is the Euler matrix}
We now compute $k$ from the quiver. Let $C_{ij}$ count chiral arrows
from $i$ to $j$. For $i\ne j$, let $F_{ij}=F_{ji}$ count independent
Fermi multiplets between those nodes, and set $F_{ii}=2n_i^F$, where
$n_i^F$ counts adjoint Fermis. Consider balanced graded quivers satisfying
\[
 \sum_j(C_{ij}+C_{ji}-F_{ij})=2.
\]
This is the equal-rank non-Abelian anomaly-cancellation condition,
imposed here as a combinatorial condition on the rank-one spectrum.
Since a bifundamental has charge $e_i-e_j$, with $e_i$ the $i$th basis vector of $\Z^n$, it sees the flux difference
$m_i-m_j$. Summing the signed transport at node $i$ gives
\begin{equation}
 (\Delta Q(m))_i=\sum_{j\ne i}
 (C_{ij}+C_{ji}-F_{ij})(m_i-m_j).
 \label{eq:screening-node-flow}
\end{equation}
Thus direct counting gives
$k_{ij}=-C_{ij}-C_{ji}+F_{ij}$ for $i\ne j$ and
$k_{ii}=\sum_{j\ne i}(C_{ij}+C_{ji}-F_{ij})$. Balance yields
\begin{equation}
 k=E=2\mathbf 1-C-C^{\mathsf T}+F,
 \qquad E\mathbf r=0.
 \label{eq:screening-Euler-index}
\end{equation}
This is the Euler matrix of the graded quiver. Neutral Abelian
adjoints and gauginos were not counted as charged modes; balance
rewrites the diagonal in Euler form. The anomaly polynomial is
$I_4^{\rm gauge}=\tfrac12 E_{ij}f_i f_j$, with $f_i=F_i/(2\pi)$ and $F_i$ the field strength of node $i$.

The index calculation measures covariant charge transport. The local
consistent anomaly obtained by descent from $I_4^{\rm gauge}$ has
coefficient $E/(4\pi)$; the covariant current includes the
Bardeen--Zumino contribution associated with inflow and has coefficient
$E/(2\pi)$ \cite[Sec.~2.2]{AC24}. Its integrated spectral flow is
therefore $Em$, not $Em/2$. This normalization will also follow
directly from the bulk Gauss law below.

\paragraph{The four-node example, one species at a time}
For a concrete four-node cyclic quiver, take four chiral arrows from
$i$ to $i+1$ and six physical Fermi multiplets between each opposite
pair. Insert $m=[e_0]\in L$. The four chirals between nodes $0,1$
contribute $4(e_0-e_1)$ to \eqref{eq:quiver-flux-transfer}. The four
between $3,0$ contribute $4(e_0-e_3)$: reversing the arrow reverses
both its charge and its index, leaving their product unchanged.
The six Fermis between $0,2$ contribute $-6(e_0-e_2)$ because their
chirality is opposite. All other fields have zero index for this flux.
Choose the Fermi charge to be $e_0-e_2$.
The relevant zero-mode insertions have the schematic charge content
\[
 \left(\prod_{a=1}^{4}\psi_{01,+}^{a}\right)
 \left(\prod_{a=1}^{4}\overline{\psi}_{30,+}^{a}\right)
 \left(\prod_{b=1}^{6}\overline{\lambda}_{02,-}^{b}\right).
\]

Adding the contributions gives
\[
 \Delta Q(e_0)=4(e_0-e_1)+4(e_0-e_3)-6(e_0-e_2)
 =(2,-4,6,-4)^{\mathsf T}=Ee_0.
\]

\paragraph{From charge transfer to endpoints of lines}
For nonzero $E$, the quiver cannot be gauged as a standalone
two-dimensional theory. An explicit field-theoretic completion places
it on the boundary of a three-manifold with a compact $T$ connection
$A$ and compensating action
\begin{equation}
 S_{\rm comp}=-\frac{1}{4\pi}\int E_{ij}A_i\,dA_j.
 \label{eq:quiver-minimal-completion}
\end{equation}
To see the cancellation, descent from
$I_4^{\rm gauge}=\tfrac12E_{ij}f_i f_j$ gives the consistent variation
\[
 \delta_\alpha\log Z_{\rm quiver}
 =\frac{i}{4\pi}\int_{\partial M_3}E_{ij}\alpha_i\,dA_j,
 \qquad
 \delta_\alpha(iS_{\rm comp})
 =-\frac{i}{4\pi}\int_{\partial M_3}E_{ij}\alpha_i\,dA_j.
\]
The product $Z_{\rm quiver}\exp(iS_{\rm comp})$ is therefore gauge
invariant in these orientation conventions. As a functional of
background connections it specifies inflow. Integrating over compact $A$ instead defines a
dynamical Chern--Simons completion \cite[Sec.~4.5]{HTY22}. We choose
this minimal completion with the full flux lattice $L$, standard
Wilson operators, and no extra bulk charged matter.

Assume $\ker E=\Z\mathbf r$, so the induced map $E:L\to I$ is
nondegenerate. For the cyclic orbifold examples its diagonal is even, so
this charged Chern--Simons sector has a bosonic definition. For a general
integral anomaly matrix the same completion is defined on spin
manifolds, retaining the local screening parity described below. A Wilson source of charge $\ell\in I$ couples
as $\int\ell_i A_i$. The source action can be written
$S_{\rm source}=\int A_i\wedge J_i$, where $J_i$ is the two-form
current supported on the oriented lines. In the interior,
\[
 \delta(S_{\rm comp}+S_{\rm source})
 =\int\delta A_i\wedge
 \left(-\frac{E_{ij}}{2\pi}dA_j+J_i\right),
 \qquad \frac{E_{ij}}{2\pi}dA_j=J_i.
\]
The factor two comes from varying both gauge fields in the symmetric
Chern--Simons action. A local magnetic insertion
has $\int_{S^2}dA/(2\pi)=m$ on a surrounding sphere. Integrating the
Gauss law therefore fixes the total oriented charge of lines ending
at it to
\begin{equation}
 \ell_{\rm end}=\int_{S^2}J
 =E\int_{S^2}\frac{dA}{2\pi}=Em.
 \label{eq:screening-endpoint-charge}
\end{equation}
Equivalently, the bare monopole transforms with electric charge $Em$,
up to endpoint orientation, and the matching Wilson ends cancel this
gauge variation \cite[Sec.~3.1]{KS11}.
The insertion is a gauge-invariant dressed monopole
when accompanied by these Wilson endpoints. Thus the chosen bulk
operator spectrum has relations
\begin{equation}
 \ell\sim\ell+Em,\qquad
 A_{\rm bulk}=I/EL=\operatorname{Tor}\operatorname{coker}E.
 \label{eq:RR-flux-screening}
\end{equation}

For the four-node example, $E$ has Smith form
$\operatorname{diag}(2,2,16,0)$, hence
$A_{\rm bulk}=\Z_{16}\oplus\Z_2\oplus\Z_2$.

\paragraph{A unit flux absorbs eight units of charge}
The two-node quiver in Figure~\ref{fig:quiver-z2} makes the endpoint
relation concrete.
There are four chiral arrows in each direction and three adjoint Fermi
multiplets per node. For the relative connection $a=A_0-A_1$, the eight
right-moving fermions have charges $+1$ or $-1$, whereas the adjoint
Fermis are neutral. Each charged fermion contributes $+1$ to the
anomaly coefficient: reversing the arrow reverses both its charge and
its spectral flow. Thus, with $d=(1,-1)^{\mathsf T}$,
\[
 E=8\begin{pmatrix}1&-1\\-1&1\end{pmatrix},\qquad
 m=[e_0]\in\Z^2/\Z(1,1),\qquad Em=8d.
\]
The representative $m=(1,0)$ is one unit of relative flux. The vector $(1,-1)$
would be two units. Its eight units of charge
transfer follow from the eight charged fermions in that common
background.

In the chosen compact three-dimensional completion, the corresponding
local monopole has $\int_{S^2}da/(2\pi)=1$. Gauss law requires eight
units of Wilson charge to end there. Writing $W_d$ for the unit-charge
line, the intrinsic bulk fusion rules are therefore
\[
 W_d^8\cong\mathbf 1,\qquad
 W_d^2\not\cong\mathbf 1,\qquad W_d^4\not\cong\mathbf 1,
 \qquad A_{\rm bulk}=\Z d/8\Z d\cong\Z_8.
\]
Ordinary two-dimensional electric screening instead gives
$\Z d/\langle Q_a\rangle=0$, because the boundary matter already
has unit charge.
Its mutual linking phase for two unit lines is
$\exp(\pm2\pi i/8)$, with sign set by orientation. This distinguishes
it from any theory with fusion group $\Z_2^3$, whose bilinear linking
phases can only be $\pm1$.

\paragraph{Local screening parity and the scope of the field-theory argument}
The same zero modes determine a parity as well as a charge. For integral
weights and fluxes, the relative fermion parity transported by the flux,
measured by the required fermion insertions, is
\begin{equation}
 P(m)=\sum_a\sigma_a\langle Q_a,m\rangle
 \equiv\sum_a\sigma_a\langle Q_a,m\rangle^2
 =m^{\mathsf T}k m\pmod2.
 \label{eq:screening-zero-mode-parity}
\end{equation}
The congruence uses $d^2=d\pmod2$. Conjugate insertions have the same
fermion parity, and paired extra zero modes contribute an even number.
 When $k=E$, the monopole relation on charges becomes
$[Em]=\psi^{m^{\mathsf T}Em}$ if local fermions are kept. Thus the
spin completion retains the parity that would be lost by
calling every screened line the bosonic identity. This is a field-theory
explanation of the odd-lattice relation in
\eqref{eq:fermion-complete-group}.

For a general quiver, the signed weight sum
\eqref{eq:quiver-flux-transfer} applies on the actual cocharacter
lattice. Identifying it with a particular Euler presentation requires
the full matter spectrum and global gauge group. In particular the
$Q_8$ dimension vector is $(1,1,1,1,2)$, rather than the all-ones
vector used above.
$\Lambda^2(S\oplus S)=3\cdot1+\chi_1+\chi_2+\chi_3$ has
odd self-dual middle-degree multiplicities. The complete graded Euler
index retains these real structures; it cannot be read using the
rank-one convention $F_{ii}=2n_i^F$ for independent complex Fermi
multiplets without further analysis.

\paragraph{String theory interpretation}
For these cyclic D1-brane orbifold quivers, the completion above is identified
with the relative RR realization of Section~4, with compatible boundary
orientations. The fractional brane $S_j=i_*\rho_j$, with $i$ the inclusion of the origin, has a Koszul
resolution, so forgetting compact support gives
\begin{equation}
 [S_j]_{\rm amb}=\sum_{p=0}^4(-1)^p
 \Lambda^pV^*\otimes\rho_j=e\,\rho_j,
 \label{eq:screening-Koszul-charge}
\end{equation}
with $e$ the K-theory Euler class \eqref{eq:euler}.
The Thom sequence identifies $E$ with the compact-brane charge map,
and hence $A_{\rm bulk}=A_K\cong\operatorname{Tor}
\widetilde K^0(S^7/\Gamma)$. This fixes the integer lattices that the
anomaly polynomial alone does not determine. In the string construction, Green--Schwarz cancellation implements the
same local anomaly cancellation through closed-string RR fields and
brane Wess--Zumino couplings: their gauge variation cancels that of the
chiral open-string fermion determinant \cite{Mohri97,CGS18}. Mohri's matrix $C_S$ obeys $E=2C_S$ because his
polynomial is $f^{\mathsf T}C_Sf$. For $\C^4/\Z_2$, the
cohomological $\Z_2^3$ is the associated graded of the $\Z_8$ K-group,
as reviewed in \cref{sec:K-comparison}.

\section{The reduced refinement as an exact $\eta$-invariant}
\label{app:spectral-check}
For the two scalar quotients the spins of \cref{sec:K-quadratic-reduction} equal minus half the $\eta$-invariant of the round link, taken as a real number and not modulo one. This is not an independent check of the reduction. The exact value comes from an equivariant APS computation on the disk, which is the same cone filling, and \eqref{eq:exact-spectral-Euler} below is \cref{prop:iso} read over $\Q$ instead of modulo $\Z$. What it gives is a formula for the spins that refers only to $Y$ with its round metric. The real number is tied to this metric: unlike its reduction modulo one, it can jump by integers when the metric is varied, and it is constant as long as the scalar curvature stays positive. Write
$\xi=(\eta_{\rm APS}(0)+\dim\ker D)/2$ for the reduced invariant in
the conventions of \cite[Appendix~D.2]{HTY22}. Their equivariant APS
calculation on the round scalar lens space gives the exact real number
\begin{equation}
 \xi(D_s)=-\frac{1}n\sum_{j=1}^{n-1}
 \frac{e^{-2\pi i js/n}}{(2\sin(\pi j/n))^4}.
 \label{eq:HTY-exact-lens}
\end{equation}
The hemisphere with a product collar has vanishing equivariant APS
index, by the Dirac-kernel vanishing argument in that appendix. This
fixes the integer part as well as the value modulo one. The
$SU(4)$-induced lift corresponds to $s=0$ at $n=2$ and $s=2$ at
$n=4$: at $n=4$ it differs from the simultaneous-rotation lift by
the character $(-1)^j$. If $a$ generates
$\Z_n$, let $\chi_t(a)=e^{2\pi i/n}$ be the character of $t$. The table labels the flat twists
by the corresponding characters $t^j$; their values are
\begin{equation}
 \begin{array}{c|rrrr}
 &1&t&t^2&t^3\\\hline
 Y_2&-1/32&1/32&&\\
 Y_4&7/64&1/64&-9/64&1/64
 \end{array}.
 \label{eq:exact-flat-eta-table}
\end{equation}
These spectral conventions have the opposite sign to our linking
orientation. For either of these two scalar quotients and a rank-zero
representation $x$, character
orthogonality and the inverse Euler operator give the exact identity
\begin{equation}
 -\xi\bigl(N(x)_{\C}\bigr)
 =\frac{1}{|\Gamma|}\sum_{g\ne1}
   \frac{\chi_x(g)\chi_x(g^{-1})}{\det_V(1-g^{-1})}
 =\ell_x^{\mathsf T}G^{-1}\ell_x,
 \qquad N(x)_{\C}=xx^*.
 \label{eq:exact-spectral-Euler}
\end{equation}
Here $\ell_x\in L^*$ is the charge functional induced by the
representation inner product, as in Section~\ref{sec:5.5}. Consequently the
quadratic function derived in \cref{sec:K-quadratic-reduction} also has
the exact spectral expression
\begin{equation}
 q_K([x])=-\frac{1}{2}\xi\bigl(N(x)_{\C}\bigr)
        =\frac{1}{2}\ell_x^{\mathsf T}G^{-1}\ell_x\pmod1.
 \label{eq:spectral-q}
\end{equation}
This expression descends to the K-group: replacing $x$ by $x+ea$,
where $a\in R(\Gamma)$,
changes its value by
$\langle a,x\rangle_\Gamma+\tfrac12\langle ea,a\rangle_\Gamma\in\Z$,
because the Euler lattices here are even. Equivalently the exact
spectral value changes by an even integer. This establishes the parity
condition needed to take the half.

For $b_1=\eta=t-1$, $N(b_1)_{\C}=2-t-t^{-1}$, so the table gives
$\xi(N(b_1)_{\C})=-1/8$ on $Y_2$ and $3/16$ on $Y_4$.
Thus $q_K^{(2)}(b_1)=1/16$ and $q_K^{(4)}(b_1)=-3/32$, in agreement
with \eqref{eq:qK2} and \eqref{eq:qK4}. On $Y_4$ choose
\[
 b_1=\eta,\qquad b_2=\eta^2-10\eta,\qquad
 b_3=\eta^2+\eta^3-14\eta.
\]
Their orders are $16,2,2$ and their pairing is
$\operatorname{diag}(-3/16,1/2,1/2)$ modulo one. Evaluating the
same table on their norms gives
$\xi(N(b_2)_{\C})=43/2$ and $\xi(N(b_3)_{\C})=95/2$; hence
\begin{equation}
 q_K(mb_1+ub_2+vb_3)=-\frac{3m^2}{32}+\frac{u^2+v^2}{4}\pmod1,
 \quad m\in\Z_{16},\quad u,v\in\{0,1\}.
 \label{eq:spectral-q-marked}
\end{equation}
Together with the common pairing, these three generator values fix
the marked refinement. So the cone prescription of \cref{sec:K-quadratic-reduction} equals $-\tfrac12\xi$ of the round metric, including the parity information.


\begin{thebibliography}{99}
\bibitem{GKSW15} D. Gaiotto, A. Kapustin, N. Seiberg, and B. Willett, \emph{Generalized global symmetries}, JHEP 02 (2015) 172, arXiv:1412.5148.

\bibitem{AST13}
O. Aharony, N. Seiberg, and Y. Tachikawa, \emph{Reading between the lines of four-dimensional gauge theories}, JHEP 08 (2013) 115, arXiv:1305.0318.

\bibitem{ABGE23}
F. Apruzzi, F. Bonetti, I. Garc\'ia Etxebarria, S. S. Hosseini, and S. Sch\"afer-Nameki,
\emph{Symmetry TFTs from string theory}, Commun. Math. Phys. 402 (2023) 895--949, arXiv:2112.02092.

\bibitem{FT14}
D. S. Freed and C. Teleman,
\emph{Relative quantum field theory}, Commun. Math. Phys. 326 (2014) 459--476, arXiv:1212.1692.

\bibitem{GaiottoKulp20}
D. Gaiotto and J. Kulp, \emph{Orbifold groupoids}, JHEP 02 (2021) 132, arXiv:2008.05960.

\bibitem{FMT22}
D. S. Freed, G. W. Moore, and C. Teleman, \emph{Topological symmetry in quantum field theory}, arXiv:2209.07471.

\bibitem{KOZ22}
J. Kaidi, K. Ohmori, and Y. Zheng, \emph{Symmetry TFTs for non-invertible defects}, Commun. Math. Phys. 404 (2023) 1021--1124, arXiv:2209.11062.

\bibitem{DZGE22}
M. Del Zotto and I. Garc\'ia Etxebarria, \emph{Global structures from the infrared}, JHEP 11 (2023) 058, arXiv:2204.06495.

\bibitem{Witten98}
E. Witten, \emph{AdS/CFT correspondence and topological field theory}, JHEP 12 (1998) 012, arXiv:hep-th/9812012.

\bibitem{Tachikawa13}
Y. Tachikawa, \emph{On the 6d origin of discrete additional data of 4d gauge theories}, JHEP 05 (2014) 020, arXiv:1309.0697.

\bibitem{GHR19}
I. Garc\'ia Etxebarria, B. Heidenreich, and D. Regalado,
\emph{IIB flux non-commutativity and the global structure of field theories},
JHEP 08 (2019) 169, arXiv:1908.08027.

\bibitem{FMS07}
D. S. Freed, G. W. Moore, and G. Segal,
\emph{Heisenberg groups and noncommutative fluxes}, Annals Phys. 322 (2007) 236--285, arXiv:hep-th/0605200.

\bibitem{BM06}
D. M. Belov and G. W. Moore,
\emph{Type II actions from 11-dimensional Chern--Simons theories}, arXiv:hep-th/0611020.

\bibitem{MW00}
G. W. Moore and E. Witten,
\emph{Self-duality, Ramond--Ramond fields, and K-theory}, JHEP 05 (2000) 032, arXiv:hep-th/9912279.

\bibitem{HTY22}
C.-T. Hsieh, Y. Tachikawa, and K. Yonekura,
\emph{Anomaly inflow and $p$-form gauge theories}, Commun. Math. Phys. 391 (2022) 495--608, arXiv:2003.11550.

\bibitem{HTZ25}
S. S. Hosseini, Y. Tachikawa, and H. Y. Zhang,
\emph{Type I anomaly cancellation revisited}, arXiv:2505.07933.

\bibitem{GEH24}
I. Garc\'ia Etxebarria and S. S. Hosseini,
\emph{Some aspects of symmetry descent}, JHEP 12 (2024) 223, arXiv:2404.16028.

\bibitem{MM97}
R. Minasian and G. W. Moore,
\emph{K-theory and Ramond--Ramond charge}, JHEP 11 (1997) 002, arXiv:hep-th/9710230.

\bibitem{Wit98}
E. Witten,
\emph{D-branes and K-theory}, JHEP 12 (1998) 019, arXiv:hep-th/9810188.

\bibitem{FH00}
D. S. Freed and M. J. Hopkins,
\emph{On Ramond--Ramond fields and K-theory}, JHEP 05 (2000) 044, arXiv:hep-th/0002027.

\bibitem{DGEH20} M. Del Zotto, I. Garc\'ia Etxebarria, and S. S. Hosseini, \emph{Higher form symmetries of Argyres--Douglas theories}, JHEP 10 (2020) 056, arXiv:2007.15603.

\bibitem{Zhang24}
H. Y. Zhang,
\emph{Generalized symmetries in string-constructed QFTs via K-theory},
JHEP 05 (2026) 118, arXiv:2404.16097.

\bibitem{DHMMZ22}
M. Del Zotto, J. J. Heckman, S. N. Meynet, R. Moscrop, and H. Y. Zhang,
\emph{Higher symmetries of 5d orbifold SCFTs}, Phys. Rev. D 106 (2022) 046010, arXiv:2201.08372.

\bibitem{BCHH24}
N. Braeger, V. Chakrabhavi, J. J. Heckman, and M. H\"ubner,
\emph{Generalized symmetries of non-supersymmetric orbifolds}, arXiv:2404.17639.

\bibitem{BCHH25}
N. Braeger, V. Chakrabhavi, J. J. Heckman, and M. H\"ubner,
\emph{Generalized symmetries of non-SUSY and discrete torsion string backgrounds}, arXiv:2504.10484.

\bibitem{CCHM26} V. Chakrabhavi, M. Cveti\v{c}, J. J. Heckman, and S. Meynet,
\emph{Quiver approach to symmetry theories}, arXiv:2605.30354.
\bibitem{CC19}
M. Caorsi and S. Cecotti, \emph{Homological classification of 4d $\mathcal N=2$ QFT. Rank-1 revisited}, JHEP 10 (2019) 013, arXiv:1906.03912.

\bibitem{DZHP15}
M. Del Zotto, J. J. Heckman, D. S. Park, and T. Rudelius,
\emph{On the defect group of a 6D SCFT}, Lett. Math. Phys. 106 (2016) 765--786, arXiv:1503.04806.

\bibitem{Segal68}
G. Segal,
\emph{Equivariant K-theory}, Publ. Math. IHES 34 (1968) 129--151.

\bibitem{HsinShao20}
P.-S. Hsin and S.-H. Shao,
\emph{Lorentz symmetry fractionalization and dualities in (2+1)d},
SciPost Phys. 8 (2020) 018, arXiv:1909.07383.

\bibitem{ChengEtAl25}
M. Cheng, S. Musser, A. Raz, N. Seiberg, and T. Senthil,
\emph{Ordering the topological order in the fractional quantum Hall effect},
Phys. Rev. B 113 (2026) 115103, arXiv:2505.14767.

\bibitem{GHP21}
S. Gukov, P.-S. Hsin, and D. Pei,
\emph{Generalized global symmetries of $T[M]$ theories. I},
JHEP 04 (2021) 232, arXiv:2010.15890.

\bibitem{Nik80}
V. V. Nikulin,
\emph{Integral symmetric bilinear forms and some of their applications}, Math. USSR Izv. 14 (1980) 103--167.

\bibitem{Kaidi21}
J. Kaidi, Z. Komargodski, K. Ohmori, H. Seifnashri, and S.-H. Shao,
\emph{Higher central charges and topological boundaries}, SciPost Phys. 13 (2022) 067, arXiv:2107.13091.

\bibitem{Witten89}
E. Witten,
\emph{Quantum field theory and the Jones polynomial},
Commun. Math. Phys. 121 (1989) 351--399.

\bibitem{CS85}
J. Cheeger and J. Simons,
\emph{Differential characters and geometric invariants}, Lecture Notes in Math. 1167 (1985) 50--80.

\bibitem{HS05}
M. J. Hopkins and I. M. Singer,
\emph{Quadratic functions in geometry, topology, and M-theory}, J. Differential Geom. 70 (2005) 329--452, arXiv:math/0211216.

\bibitem{Freed00}
D. S. Freed,
\emph{Dirac charge quantization and generalized differential cohomology}, arXiv:hep-th/0011220.

\bibitem{McKay80}
J. McKay, \emph{Graphs, singularities, and finite groups}, Proc. Symp. Pure Math. 37 (1980) 183--186.

\bibitem{FrancoYu24}
S. Franco and X. Yu,
\emph{Generalized symmetries in 2D from string theory: SymTFTs, intrinsic relativeness, and
anomalies of non-invertible symmetries}, arXiv:2404.19761.

\bibitem{FreedLott10}
D. S. Freed and J. Lott,
\emph{An index theorem in differential K-theory}, Geom. Topol. 14 (2010) 903--966, arXiv:0907.3508.

\bibitem{APS75}
M. F. Atiyah, V. K. Patodi, and I. M. Singer,
\emph{Spectral asymmetry and Riemannian geometry I}, Math. Proc. Cambridge Philos. Soc. 77 (1975) 43--69.

\bibitem{Gilkey87}
P. B. Gilkey,
\emph{The eta invariant and real K-theory of lens spaces},
Math. Z. 194 (1987) 309--320.

\bibitem{Witten96} E. Witten, \emph{On flux quantization in M-theory and the effective action}, J. Geom. Phys. 22 (1997) 1--13, arXiv:hep-th/9609122.

\bibitem{BobevBomans22}
N. Bobev and P. Bomans,
\emph{Spin structures and $AdS_4$ holography}, JHEP 02 (2022) 052, arXiv:2112.10532.

\bibitem{Atiyah62}
M. F. Atiyah,
\emph{Vector bundles and the K\"unneth formula}, Topology 1 (1962) 245--248.

\bibitem{GilkeyBook}
P. B. Gilkey,
\emph{The Geometry of Spherical Space Form Groups}, Series in Pure Mathematics 7,
World Scientific, Singapore, 1989.

\bibitem{SS00}
A. Yu. Savin and B. Yu. Sternin,
\emph{Eta invariant and K-theory}, arXiv:math/0006046.

\bibitem{Donnelly78}
H. Donnelly,
\emph{Eta invariants for G-spaces}, Indiana Univ. Math. J. 27 (1978) 889--918.

\bibitem{Gil76}
P. B. Gilkey,
\emph{The $\eta$-invariant and the K-theory of odd dimensional spherical space forms}, Invent. Math. 76 (1984) 421--453.

\bibitem{MSW20}
D. R. Morrison, S. Sch\"afer-Nameki, and B. Willett, \emph{Higher-form symmetries in 5d}, JHEP 09 (2020) 024, arXiv:2005.12296.

\bibitem{ADGH20}
F. Albertini, M. Del Zotto, I. Garc\'ia Etxebarria, and S. S. Hosseini, \emph{Higher form symmetries and M-theory}, JHEP 12 (2020) 203, arXiv:2005.12831.

\bibitem{BunkeSchick07}
U. Bunke and T. Schick,
\emph{Smooth K-theory}, Ast\'erisque 328 (2009) 45--135,
arXiv:0707.0046.

\bibitem{DM96}
M. R. Douglas and G. W. Moore,
\emph{D-branes, quivers, and ALE instantons}, arXiv:hep-th/9603167.

\bibitem{DGM97}
M. R. Douglas, B. R. Greene, and D. R. Morrison, \emph{Orbifold resolution by D-branes}, Nucl. Phys. B 506 (1997) 84--106, arXiv:hep-th/9704151.

\bibitem{DDG97}
D.-E. Diaconescu, M. R. Douglas, and J. Gomis, \emph{Fractional branes and wrapped branes}, JHEP 02 (1998) 013, arXiv:hep-th/9712230.

\bibitem{GC99}
H. Garc\'ia-Compe\'an, \emph{D-branes in orbifold singularities and equivariant K-theory}, Nucl. Phys. B 557 (1999) 480--504, arXiv:hep-th/9812226.

\bibitem{SV10}
R. J. Szabo and A. Valentino, \emph{Ramond--Ramond fields, fractional branes and orbifold differential K-theory}, Commun. Math. Phys. 294 (2010) 647--702, arXiv:0710.2773.

\bibitem{BM05}
D. Belov and G. W. Moore,
\emph{Classification of abelian spin Chern--Simons theories},
arXiv:hep-th/0505235.

\bibitem{IN98}
Y. Ito and H. Nakajima, \emph{McKay correspondence and Hilbert schemes in dimension three}, Topology 39 (2000) 1155--1191, arXiv:math/9803120.

\bibitem{Adams69}
J. F. Adams,
\emph{Lectures on generalised cohomology}, Lecture Notes in Math. 99 (1969) 1--138.

\bibitem{MMS01}
J. M. Maldacena, G. W. Moore, and N. Seiberg,
\emph{D-brane instantons and K-theory charges}, JHEP 11 (2001) 062, arXiv:hep-th/0108100.

\bibitem{FLS16}
S. Franco, S. Lee, and R.-K. Seong,
\emph{Brane brick models, toric Calabi--Yau 4-folds and 2d (0,2) quivers}, JHEP 02 (2016) 047, arXiv:1510.01744.

\bibitem{CGS18}
C. Closset, J. Guo, and E. Sharpe, \emph{B-branes and supersymmetric quivers in 2d}, JHEP 02 (2018) 051, arXiv:1711.10195.

\bibitem{AS89}
M. F. Atiyah and G. B. Segal,
\emph{On equivariant Euler characteristics}, J. Geom. Phys. 6 (1989) 671--677.

\bibitem{AS68}
M. F. Atiyah and G. B. Segal,
\emph{The index of elliptic operators II}, Ann. Math. 87 (1968) 531--545.

\bibitem{AB67}
M. F. Atiyah and R. Bott,
\emph{A Lefschetz fixed point formula for elliptic complexes I}, Ann. Math. 86 (1967) 374--407.

\bibitem{Zhang26Orb}
H. Y. Zhang,
\emph{Perturbative anomaly inflow on orbifolds}, arXiv:2608.23326.

\bibitem{AC24}
A. G. Abanov and A. Cappelli,
\emph{Hydrodynamics, anomaly inflow and bosonic effective field theory},
arXiv:2403.12360.

\bibitem{KS11}
A. Kapustin and N. Saulina,
\emph{Topological boundary conditions in abelian Chern--Simons theory},
Nucl. Phys. B 845 (2011) 393--435, arXiv:1008.0654.

\bibitem{Mohri97}
K. Mohri,
\emph{D-branes and quotient singularities of Calabi--Yau fourfolds},
arXiv:hep-th/9707012.

\end{thebibliography}
\end{document}